\pdfoutput=1
\documentclass{article}
\usepackage{arxiv}
\usepackage{txfonts}

\makeatletter
\renewcommand{\footnotesize}{\@setfontsize\footnotesize\@viiipt{9.5}}
\renewcommand{\tiny}{\@setfontsize\tiny\@vpt\@vipt}
\makeatother
\usepackage[utf8]{inputenc}
\usepackage[T1]{fontenc}
\usepackage[numbers,sort&compress]{natbib}
\usepackage{graphicx, booktabs}
\usepackage{amsmath, amssymb, physics}
\usepackage{xcolor}
\usepackage{siunitx, scalerel, bm, bbold}
\usepackage{caption}
\usepackage{import}
\usepackage{pgfplots}
\pgfplotsset{compat=1.18}
\usepgfplotslibrary{groupplots}
\usepackage{tikz}
\usetikzlibrary{calc, decorations.pathreplacing, patterns, patterns.meta, arrows.meta, shapes.geometric, arrows}
\usepackage{standalone}
\usepackage[colorlinks=true, allcolors=blue]{hyperref}
\usepackage{orcidlink}
\newcommand{\bs}[1]{\bm{\mathit{#1}}}
\DeclareMathOperator*{\assembly}{\scalerel*{\mathbb{A}}{\sum}}
\DeclareMathOperator*{\minimize}{minimize}
\definecolor{myred}{HTML}{c1272d}
\definecolor{myblue}{HTML}{0071bc}
\newcommand{\rhoo}{\bs{\rho}}
\newcommand{\rhoP}{\bar{\bs{\rho}}}
\newcommand{\rhoT}{\tilde{\bs{\rho}}}
\newcommand{\uu}{\bs{u}}
\newcommand{\ud}{\dot{\bs{u}}}
\newcommand{\udd}{\ddot{\bs{u}}}
\newcommand{\dt}{\Delta t}
\newcommand{\xii}{\bs{\xi}}
\newcommand{\muu}{\bs{\mu}}
\newcommand{\nuu}{\bs{\nu}}
\newcommand{\M}{\bs{M}}
\newcommand{\Mzero}{\bs{M}_0}
\newcommand{\Mone}{\bs{M}_1}
\newcommand{\C}{\bs{C}}
\newcommand{\Czero}{\bs{C}_0}
\newcommand{\K}{\bs{K}}
\newcommand{\rhok}{\bs{\rho}^k}
\newcommand{\prp}[1]{\pdv{#1}{\bar{\varrho}_j}}
\newcommand{\pri}[1]{\pdv{#1}{\bar{\rho}_i}}
\newcommand{\rbe}{\bar{\rho}_e}
\newcommand{\prb}[1]{\pdv{#1}{\rbe}}
\newcommand{\blockj}{\mathbb{P}_j}
\newcommand{\sumibj}{\sum_{ i \in \blockj }}
\newcommand{\Pp}{\bs{P}}
\newcommand{\Mc}{\M^c}
\newcommand{\Kc}{\K^c}
\newcommand{\Monec}{\Mone^c}
\newcommand{\Mzeroc}{\Mzero^c}
\newcommand{\Czeroc}{\Czero^c}
\newcommand{\uub}{\mathbf{u}}
\newcommand{\udb}{\dot{\mathbf{u}}}
\newcommand{\uddb}{\ddot{\mathbf{u}}}
\newcommand{\Numelem}{\mathcal{N}_{\text{elem}}}
\newcommand{\Numpatch}{\mathcal{N}_{\text{patch}}}
\newcommand{\nfree}{n_f}
\newcommand{\ncoarse}{n_c}
\newcommand{\Ntime}{N_T}
\newcommand{\rhoin}{\hat{\bs{\rho}}}
\newcommand{\uuin}{\hat{\uu}}
\newcommand{\rhooD}{\rhoP_D}
\newcommand{\rhooI}{\rhoP_I}
\newcommand{\rhooE}{\rhoP_E}
\makeatletter
\def\input@path{{./figures/}}
\makeatother
\title{Transient Topology Optimization with First-Order Equivalent Static Loads via Approximate Direct Sensitivity Analysis}
\author{
	Hendrik J.~Algra\,\orcidlink{0009-0001-5955-8856} \\
	\texttt{hendrikalgra@campus.technion.ac.il}
	\And
	Nicol\`o Pollini\,\orcidlink{0000-0001-8504-6005}\thanks{Corresponding author.} \\
	\texttt{nicolo@technion.ac.il}
	\AND
	\mdseries Faculty of Civil and Environmental Engineering\\
	Technion -- Israel Institute of Technology\\
	Haifa, Israel
}
\date{}
\renewcommand{\shorttitle}{Transient Topology Optimization with First-Order Equivalent Static Loads}
\hypersetup{
	pdftitle={Transient Topology Optimization with First-Order Equivalent Static Loads via Approximate Direct Sensitivity Analysis},
	pdfauthor={Hendrik J. Algra, Nicol\`o Pollini},
	pdfkeywords={Topology optimization, Adjoint sensitivity analysis, Direct sensitivity analysis, First-order equivalent static loads, Multigrid methods, Response approximation},
}
\begin{document}
\maketitle

\begin{abstract}
We extend the first-order equivalent static loads (FESL) method to density-based topology optimization (TO) of structures under transient loads. This formulation solves a reference transient optimization problem through a sequence of sub-problems in which the response is approximated to first order. In each sub-problem, the dynamic response is approximated with first-order equivalent static loads. The gradient of these loads is computed by means of direct sensitivity analysis, which marches forward in time alongside the response analysis. In its standard form, direct analysis is prohibitively expensive both in terms of memory and computation. We therefore use an approximate approach that relies on two components: the first is patch-averaged direct sensitivity analysis (PADSA), which groups design densities into patches and thereby reduces the number of sensitivity analyses required. The second component consists of projecting the sensitivity systems onto a coarse-grid subspace (CGS), reducing the size of each solve. The two approximations can be combined freely, and the transient response itself is computed exactly on the reference mesh. We demonstrate that with this approximation, the FESL method can be used to solve transient TO problems. The numerical examples include both 2-D and 3-D optimization problems, where FESL is compared to the conventional adjoint-in-time approach. In all examples, FESL requires five to ten times fewer transient analyses and reaches final designs in similar or shorter computation time.
\end{abstract}


\section{Introduction}\label{sec:introduction}
Topology optimization (TO, \cite{sigmund2004}) is a mature field, starting from the early works of \cite{BendsoeKikuchi1988, Bendsoe1989} up to today. Although the majority of studies on TO consider problems with static loads or steady-state conditions, the response of many practical structures is determined by loads that vary in time. When considering a time-dependent response, one of two modeling approaches is typically chosen. The first is to compute the response in the frequency domain, which is customary when optimizing for vibration-related behavior or for periodic loading (cf.~\cite{pedersen00, MaKikuchiCheng1995, vanderVeen2015, algra25}). The second option is to obtain the response by solving the equations of motion in the time domain. The focus of this work lies on the latter, i.e., problems in which the structural response is obtained from a transient time-history analysis.

In the literature, studies have addressed transient-response optimization problems in a wide range of physical domains. Examples include dynamic structural loading \cite{Min1999, Zhao2016, Shobeiri2020, GiraldoLondonoPaulino2021}, time-varying heat transfer \cite{Gorman2024, Alexandersen2025, Alexandersen26, theulings24}, viscoelastic creep \cite{james15, ivarssonWallinTortorelli18}, unsteady fluid flow \cite{Norgaard16}, dynamic fracture resistance \cite{wu22}, transient wave propagation in photonic crystals \cite{Matzen2010} and acoustic lenses \cite{Hyun2021}, and piezoelectric energy harvesting \cite{Salas2018}. In all of the aforementioned works, the design is updated iteratively using design sensitivities, most commonly by the Method of Moving Asymptotes \cite{svanberg87}. Gradient-based approaches are consistently preferred \cite{Sigmund2011}, due to the large number of design variables inherent to TO problems.

For all gradient-based optimization studies, the sensitivity of the objective function and constraints with respect to each design variable must be evaluated. In the majority of studies, this is done by means of the adjoint method \cite{michaleris94}, as its computational cost scales well with the number of design variables. In the context of transient problems, the response of the system is obtained by solving the governing equations \textit{forward in time}, i.e., from the initial conditions to the final state. Once the solution has been obtained, the adjoint problem---which has a similar structure to the response analysis---is solved for the adjoint variables. These are used to obtain the sensitivity of the objective function. Importantly, the adjoint problem is solved \textit{backward in time}, i.e., from the final to the initial state.

The standard procedure for solving transient TO problems is complicated for several reasons. First of all, the forward-backward structure of the response and adjoint analyses can present a considerable storage requirement. This is because the forward response vectors at every time step must be stored in memory, as the sensitivity is accumulated backward in time from products of the adjoint variables and the forward response. Furthermore, the computational cost of solving the state and adjoint equations for every time step can be substantial, especially when fine meshes and many time steps are involved. In addition to this, the sensitivity of dynamic problems to hyperparameters and continuation schemes can pose significant challenges to the efficient and robust solution of transient TO problems. In order to address these challenges, various strategies have been developed to reduce the computational requirements of transient TO.

Several approaches have been proposed to circumvent the storage demand of the system response used in the adjoint sensitivity analysis. Among the popular ones, an approach appropriately named `checkpointing' \cite{Griewank92,Griewank00} stores the transient response only at selected time steps during the forward-in-time analysis. When the adjoint problem is solved, the structural response is re-computed over each interval between stored solutions. This approach trades memory for computation, as the forward response must be computed twice.
An alternative approach named `local-in-time' \cite{yamelev10} evaluates the response only once, considering local intervals while moving forward in time. After evaluating the response on a given interval, the adjoint variables on the same interval are approximated immediately. The backward-in-time procedure on each local interval is started using the stored solution from the previous iteration. As a result, only the adjoint variables for the final interval are computed exactly. The idea behind this approach is that the inexactly evaluated adjoint variables converge to the exact solution as the design stabilizes. However, in certain cases the inexact sensitivities can steer the optimizer to local optima with worse objective values~\cite{theulings24}. Further developments on this topic include the parallel-local-in-time approach by Theulings et al.~\cite{theulings24}, which speeds up the solution process further by decomposing the time domain.

Alternative strategies have looked into ways in which the cost of the response evaluation itself can be reduced. One approach is the one-shot method \cite{Amir2024}, which was used in combination with a parallel-in-time method by Appel and Alexandersen \cite{Alexandersen2025} to optimize transient heat flow problems. This approach prematurely terminates the iterative solver used to solve the equations. The design is then updated based on the sensitivities associated with an inexact response. Another approach is the use of reduced-order models (ROMs), which approximate the response in a low-dimensional subspace by a Galerkin projection. For transient problems, different bases have been used, e.g., vibration modes \cite{Zhao2016, Hooijkamp2018}, second-order Krylov vectors \cite{BaiSu2005, Long2021, Kristiansen2022}, or snapshots of the transient response \cite{Xiao2024}. ROMs are more widely used for problems in the frequency domain (see \cite{Li2021rom} for a review) than for transient problems \cite{Xiao2024}.

An interesting approach that removes the forward-backward marching altogether is the work by Alexandersen and Appel \cite{Alexandersen26}, who treat time as an additional spatial dimension. They discretize a transient conduction problem with space-time finite elements, such that the entire time history forms one algebraic system that is solved in a single pass. The adjoint problem then reduces to one linear solve with the transposed system matrix, and both solves are parallel in space and in time. This recent work does not focus on reducing the computational cost, but rather on reducing the time-to-solution through parallel computing. However, the associated memory and computation requirements can set a high entry barrier.

A historically commonly used approach, which also avoids the forward-backward structure, is the equivalent static loads (ESL) method by Choi and Park \cite{choi2002}. This approach solves the transient optimization problem indirectly, by instead solving a series of static-response sub-problems in which the transient behavior is approximated by a set of ESLs. These loads are computed based on the transient response as $\bs{f}^{ESL}_t = \bs{K} \uu_t$, where $\bs{K}$ denotes the linear-elastic stiffness matrix of the structure and $\uu_t$ the transient response vector at time step $t$. A sub-problem is then solved considering the linear-static response of the structure loaded by $\bs{f}^{ESL}_t$. The solution to the sub-problem is used to update the design. This workflow made the approach attractive for industrial application, as external commercial software could be used to analyze the dynamic (or nonlinear-static) response \cite{jeong08, Jeong10, Yu2025}, from which the set of ESLs could be easily computed. The sensitivity analysis within the sub-problems is straightforward, as it involves linear-static behavior. This approach has been applied to optimize structures with nonlinear properties \cite{shin07,kim10}, as well as TO problems \cite{Jang2012, lee12, triller22}. Recently, Cao et al.~\cite{Cao2025} used these ESLs to approximate both the transient response and the adjoint variables, and passed the resulting approximate adjoint sensitivity directly to the optimizer (without solving sub-problems).

All of the aforementioned variants of the ESL method share a fundamental shortcoming: the equivalent loads are in fact a zeroth-order approximation of the response \cite{stolpe14, Stolpe2018, Stolpe2023DiESL}. As a result, the sub-problems are not first-order approximations of the reference transient problem. This may prevent them from identifying optimal solutions to the reference problem, or even steer the optimization away from the globally optimal design when starting from it \cite{Stolpe2018}.

Based on these observations, Stolpe and Pollini \cite{stolpe23} developed the first-order equivalent static loads (FESL) method. This adds a design-dependent term to the equivalent loads, based on the sensitivity of the transient response itself. This ensures that each sub-problem becomes a first-order approximation of the reference problem. FESL has been demonstrated in several works, starting with the sizing optimization of trusses with finite displacements by Stolpe and Pollini \cite{stolpe23}. It was then studied for the optimization of truss and frame structures subject to transient loads by Buzaglo and Pollini \cite{BuzagloPollini2026}. Subsequently, Algra and Pollini \cite{algra26} applied the same concept to optimize structures with a nonlinear (elasto-plastic) material model, analyzed using displacement control. The latter involved the formulation of first-order equivalent static displacements instead of loads. All of these works consider truss and frame structures, for which the number of design variables is relatively low.

To our knowledge, FESL has not been applied to density-based TO problems. The main challenge in this extension is the problem scale. The number of design variables and degrees of freedom in TO is much higher than in previous studies. This is a problem for the FESL formulation, which depends on the sensitivity of the transient response. This sensitivity cannot be obtained with the adjoint method, which provides only the sensitivity of scalar functions of the response. It is instead obtained by direct sensitivity analysis (DSA), which is solved forward in time alongside the response and requires one linear system per design variable at every time step. Direct methods are therefore considered unattractive for problems with many design variables, which are inherent to TO.

Given the foreseen challenges and limitations of directly implementing the FESL approach as known from the literature, we herein propose a novel FESL formulation for transient TO problems. In order to address the cost of the DSA procedure for computing the response gradients (which is central to the first-order definition of FESL), we present an approximate DSA procedure with two components. The first is patch-averaged DSA (PADSA), which analyzes the response sensitivity for patches (groups) of elements, rather than for each individual element. The second component uses a Galerkin projection to project DSA equations onto a coarse-grid subspace (CGS) spanned by the prolongation operators of geometric multigrid methods \cite{Trottenberg2001Multigrid}. In contrast to the ROM approaches mentioned above, the projection is applied to the sensitivity equations only, so that the response remains exact. The combination of PADSA and CGS essentially trades accuracy for computation time and memory requirements, resulting in a low-cost approximate DSA.

The remainder of this work is organized as follows.
The standard density-based TO formulation is discussed in Section~\ref{sec:transient_to}, with the associated adjoint sensitivity analysis procedure outlined in Section~\ref{sec:adjoint}. This is followed by the standard FESL formulation in Section~\ref{sec:subproblem}, with the associated direct sensitivity analysis procedure in Section~\ref{sec:direct_sensitivity}. We then present and discuss both PADSA and CGS in detail in Section~\ref{sec:approx_dsa}, and study the effect that each measure has on the sensitivity field independently. We then apply the proposed FESL approach to optimize both 2-D and 3-D problems in Section~\ref{sec:examples}, and compare the results to the standard adjoint-in-time approach. We conclude this work with a discussion of our observations in Section~\ref{sec:discussion}.

\subsection{Summary of contributions}
The main purpose of this work is to extend the FESL method to solve transient TO problems, and to assess its performance on a series of reproducible 2-D and 3-D examples. The main contributions of this work are summarized as:
\begin{enumerate}
	\item This is the first work that applies FESL to solve transient TO problems, with problem scales much larger than those of prior works on FESL.
	\item We present an approximate DSA procedure with two components (PADSA and CGS) to compute the first-order gradient of the equivalent loads. The significant reduction in computational cost makes DSA possible for the problems considered in this work, at the cost of accuracy.
    \item Numerical examples considering both 2-D and 3-D problems are included, comparing FESL to the baseline approach that uses adjoint sensitivity analysis in time. The largest example (in 3-D) considers a problem with more than two million elements.
\end{enumerate}

\section{Transient topology optimization}\label{sec:transient_to}
The problem type considered in this study involves determining the optimal material placement for a linear-elastic structure subject to transient external loads. We start by describing the theoretical (continuum) formulation of this problem in Section~\ref{sec:to_model}. As the continuum version of the inverse-design problem cannot be solved numerically, we first discretize both the equations of motion (Section~\ref{sec:discretization}) and the structural design (Section~\ref{sec:dens_model}). Based on this, we present a discretized problem formulation in Section~\ref{sec:problem_formulation}. The latter is extended to include the ``robust formulation'' in Section~\ref{sec:robust}, which describes the actual problem that we attempt to solve in this work.

\subsection{Continuum problem formulation}\label{sec:to_model}
We consider a linear-elastic body that occupies a domain $\Omega$ and is subjected to time-dependent loads. The boundary of the domain consists of a part $\Gamma_d$, on which displacements are prescribed, and a part $\Gamma_n$, on which tractions are prescribed. The two parts are mutually exclusive and together form the boundary, i.e., $\Gamma_d \cap \Gamma_n = \varnothing$ and $\Gamma_d \cup \Gamma_n = \partial\Omega$, where $\varnothing$ denotes the empty set. The motion of the body is governed by the following initial boundary value problem:
\begin{equation}\label{eq:ibvp}
	\begin{aligned}
		\bs{\nabla} \cdot \bs{\sigma} + \bs{b} &= \rho_m \uddb + c\, \udb \quad && \text{in } \Omega \times \left[0,T\right],\\
		\uub &= \bar{\uub}  && \text{on } \Gamma_d \times \left[0,T\right],\\
		\bs{\sigma} \cdot \hat{\bs{n}} &= \bar{\bs{t}} && \text{on } \Gamma_n \times \left[0,T\right],\\
		\uub(\bs{x},0) &= \uub_0 && \text{in } \Omega,\\
		\udb(\bs{x},0) &= \udb_0 && \text{in } \Omega,
	\end{aligned}
\end{equation}
where $\bs{\nabla}\cdot$ denotes the divergence operator, $\bs{\sigma}$ is Cauchy's stress tensor, $\bs{b}$ is the body force field, $\rho_m$ is the mass density, $c$ is a damping coefficient that models energy dissipation, and $\uub$, $\udb$, and $\uddb$ denote the displacement, velocity, and acceleration fields, respectively. The fields $\bar{\uub}$ and $\bar{\bs{t}}$ contain the prescribed boundary displacements and tractions, where the latter enter through Cauchy's traction formula with $\hat{\bs{n}}$ the outward unit normal to $\Gamma_n$. Finally, $\uub_0$ and $\udb_0$ are the given initial displacement and velocity fields, and $T$ denotes the duration of the dynamic response considered. We assume small displacements and linear-elastic material behavior, such that the stress follows from the infinitesimal strain tensor $\bs{\varepsilon} = \frac{1}{2} ( \bs{\nabla}\uub + \left(\bs{\nabla}\uub\right)^\intercal )$ as $\bs{\sigma} = \mathbb{C} : \bs{\varepsilon}$, where $\mathbb{C}$ denotes the fourth-order elasticity tensor.

\begin{figure}[h]
	\centering
	\input{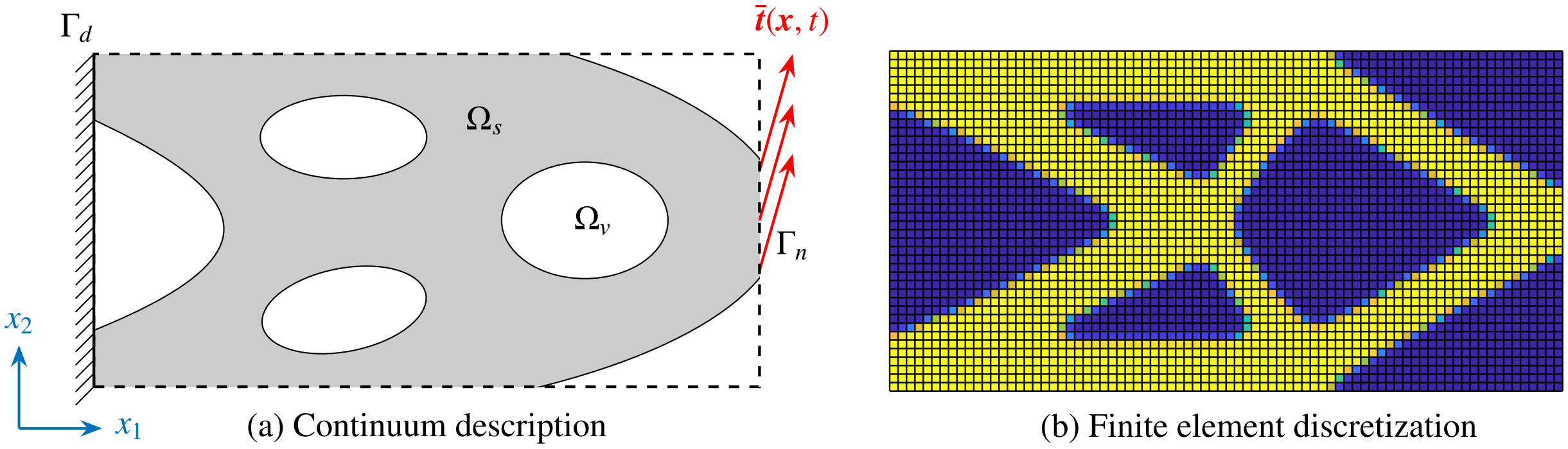}
	\caption{Two-dimensional illustration of the problem under study. (a) Continuum formulation: the design domain $\Omega$ is supported along $\Gamma_d$ and loaded by a time-dependent traction $\bar{\bs{t}}(\bs{x},t)$ along $\Gamma_n$; the structure occupies the solid subdomain $\Omega_s$, and $\Omega_v$ denotes void. (b) Discretized formulation: the domain is partitioned into a structured grid of quadrilateral elements, and the material layout is described by element-wise design densities, shown here for an optimized design (yellow: solid, blue: void).}
	\label{fig:problem_formulation}
\end{figure}

In this work, $\Omega$ serves as the design domain shown in Figure~\ref{fig:problem_formulation}a: it is supported along $\Gamma_d$ and loaded by a time-dependent traction along $\Gamma_n$. The structure occupies a fraction of this domain.\footnote{Although the illustration shows a two-dimensional domain, the formulation presented here also holds for three-dimensional problems. Both are considered in our numerical examples.} We denote the part that contains material as the solid subdomain $\Omega_s$, and the remainder as the void subdomain $\Omega_v$, such that $\Omega = \overline{\Omega_s \cup \Omega_v}$ and $\Omega_s \cap \Omega_v = \varnothing$. This binary material layout is described by the indicator function
\begin{equation}\label{eq:indicator}
	\chi(\bs{x}) =
	\begin{cases}
		1, & \bs{x} \in \Omega_s,\\
		0, & \bs{x} \in \Omega_v,
	\end{cases}
\end{equation}
which scales the local material properties as $\mathbb{C} = \chi\, \mathbb{C}_s$ and $\rho_m = \chi\, \rho_s$, where $\mathbb{C}_s$ and $\rho_s$ denote the elasticity tensor and the mass density of the solid material, respectively.

The goal of the optimization is to find the material layout $\chi$ that minimizes a given objective function, subject to a set of constraints and to the governing equations \eqref{eq:ibvp}. We can express the continuum problem formulation as
\begin{equation}
	\begin{alignedat}{3}
		&  \chi^\star = && \minimize \quad &&  g_0 (\chi, \uub) \\
		&       && \ \text{subject to} \quad  && g_i (\chi,\uub) \leq 0 , \quad i=1\dots N_g,\\
		&       &&   \  \text{with}           &&  \text{\eqref{eq:ibvp}}.
	\end{alignedat}\tag{$P_{\text{cont.}}$}\label{p:continuum}
\end{equation}
Here, $g_0$ denotes the objective to be minimized, which can be a function of both $\chi$ and $\uub$. We note that in principle it can also depend on $\udb$ and $\uddb$. Furthermore, $g_i$ denotes the $i$-th constraint.

Solving the design problem in the form stated above is not possible for two reasons. First, the response of a candidate design cannot be obtained in closed form for arbitrary domains and load histories, so the governing equations must be solved numerically. This is done by discretizing the solution using the finite element method (FEM). Second, the set of admissible material layouts is infinite. We therefore discretize the design using a density-based topology optimization model \cite{sigmund2004}. Both topics are discussed in the following sub-sections.

\subsection{Discretization of the structural response}\label{sec:discretization}
In order to find a solution that satisfies the equilibrium equations at a given time, we divide $\Omega$ into a structured grid of $\Numelem$ elements, as illustrated in Figure~\ref{fig:problem_formulation}b. We define the vectors $\uu$, $\ud$, and $\udd$, which collect the \textit{nodal} displacements, velocities, and accelerations. These are interpolated over each element using bilinear (in 2-D) or trilinear (in 3-D) shape functions, following the standard Galerkin FEM procedure \cite{batheFEA}. This approximation transforms the initial boundary value problem \eqref{eq:ibvp} into the semi-discrete equations of motion
\begin{equation}\label{eq:semidiscrete}
	\M \udd(t) + \C \ud(t) + \K \uu(t) = \bs{f}(t),
\end{equation}
where $\M$, $\C$, and $\K$ denote the mass, damping, and stiffness matrices, respectively. $\M$ and $\K$ are obtained by finite element assembly of the element-level mass and stiffness matrices, scaled respectively by the mass and stiffness interpolation functions of \eqref{eq:massinterp} and \eqref{eq:ramp}. The assembly is stated explicitly in \eqref{eq:assembly}. The damping matrix $\C$ is modeled as Rayleigh damping, $\C = a_R\M + b_R\K$, see \eqref{eq:rayleigh}. The load vector $\bs{f}$ contains the contributions of the prescribed tractions. The prescribed displacements on $\Gamma_d$ are imposed by eliminating the corresponding degrees of freedom (DOF) from \eqref{eq:semidiscrete}. The system in \eqref{eq:semidiscrete} is integrated in time through the HHT-$\alpha$ scheme of Hilber et al.~\cite{hilber77}. This is discussed below. We refer to the work by Giraldo-Londo\~no and Paulino~\cite{GiraldoLondonoPaulino2021} for a detailed discussion of the analysis used, and adopt the same notation in the present work.

The transient response is discretized in time into $\Ntime$ time steps of size $\Delta t$, defined as $\dt \equiv T/\Ntime$. From here on, a subscript denotes a quantity evaluated at a specific time step, i.e.,~$\uu_t = \uu(t_t)$ with $t_t = t\dt$. The HHT-$\alpha$ time integration scheme generalizes the Newmark-$\beta$ method with a parameter $\alpha$ that introduces numerical dissipation of spurious high-frequency modes (i.e., modes that stem from the spatial discretization rather than from the physics of the structure). This dissipation is obtained while retaining unconditional stability and second-order accuracy, provided that the parameters are chosen within a certain range (cf.~\eqref{eq:stability}). With this scheme, the expression \eqref{eq:semidiscrete} becomes
\begin{equation}\label{eq:EOM}
	\bs{M} \udd_t + \left(1-\alpha\right)\bs{C}\ud_t +\alpha \bs{C}\ud_{t-1} + \left(1-\alpha\right)\bs{K}\uu_t +\alpha \bs{K}\uu_{t-1} = \left(1-\alpha\right)\bs{f}_t + \alpha\bs{f}_{t-1}.
\end{equation}
In addition to \eqref{eq:EOM}, we present the Newmark-$\beta$ updates for the displacement and velocity. These read
\begin{align}\label{eq:NMupdate}
	\begin{split}
		\uu_t &= \uu_{t-1} + \dt \ud_{t-1} + \dt^2 \left[ \left(\frac{1}{2}-\beta\right)\udd_{t-1} + \beta \udd_t \right] , \\
		\ud_t &= \ud_{t-1} + \dt \left[ \left(1-\gamma\right)\udd_{t-1} + \gamma \udd_t \right].
	\end{split}
\end{align}
The HHT-$\alpha$ scheme is unconditionally stable if the parameters are chosen as
\begin{equation}\label{eq:stability}
	0\leq\alpha\leq \frac{1}{3} \ , \quad
	\beta = \frac{\left(1+\alpha\right)^2}{4} \ , \quad
	\gamma =  \frac{1+2\alpha}{2}.
\end{equation}
Note that, by setting $\alpha=0$, the numerical dissipation is removed from \eqref{eq:EOM}, and we obtain $\beta=\frac{1}{4}$, $\gamma =\frac{1}{2}$ in \eqref{eq:stability} (this corresponds to the average constant acceleration Newmark-$\beta$ scheme). In this work, we use a value of $\alpha=0.05$ unless stated otherwise.

The solution procedure starts at $t=0$. We assume that the initial (nodal) displacement $\uu_0$ and velocity $\ud_0$ are design-independent and known a priori. The initial acceleration is obtained by evaluating the equilibrium equation \eqref{eq:semidiscrete} at $t=0$, which gives the residual
\begin{equation}\label{eq:resR0}
	\bs{R}_0=\M\udd_0 + \C\ud_0 + \K\uu_0 - \bs{f}_0 = \bs{0}.
\end{equation}
After obtaining $\udd_0$ from \eqref{eq:resR0}, we march forward in time for $t=1\dots\Ntime$. Inserting \eqref{eq:NMupdate} into \eqref{eq:EOM} results in a residual to be solved for $\udd_t$, namely
\begin{equation}\label{eq:resR}
	\bs{R}_t = \Mone \udd_t + \Mzero \udd_{t-1} + \Czero \ud_{t-1} + \K\uu_{t-1} - \left(1-\alpha \right)\bs{f}_t -\alpha \bs{f}_{t-1} = \bs{0},
\end{equation}
with
\begin{align}\label{eq:matrices}
	\begin{split}
		\Mone &= \M+(1-\alpha)\gamma\dt\C +\left(1-\alpha\right)\beta\dt^2 \K,\\
		\Mzero &= (1-\alpha)(1-\gamma)\dt\C + (1-\alpha)\left(\frac{1}{2}-\beta\right)\dt^2\K,\\
		\Czero & = \C+ (1-\alpha)\dt\K.
	\end{split}
\end{align}
At each time step we first solve for $\udd_t$ from \eqref{eq:resR}. After this, we compute $\uu_t$ and $\ud_t$ from \eqref{eq:NMupdate}. This is repeated for all time steps $t=1\dots \Ntime$. Solving \eqref{eq:NMupdate} for $\uu_t$ and $\ud_t$ is akin to satisfying the residuals
\begin{align}
	\bs{P}_t &= -\uu_t + \uu_{t-1} + \dt \ud_{t-1} + \dt^2 \left[ \left(\frac{1}{2}-\beta\right)\udd_{t-1} + \beta \udd_t \right] = \bs{0}, \label{eq:resP}
	\\
	\bs{Q}_t &= -\ud_t + \ud_{t-1} + \dt \left[ \left(1-\gamma\right)\udd_{t-1} + \gamma \udd_t \right] = \bs{0}. \label{eq:resQ}
\end{align}
These residuals are referenced later on in the optimization problem formulation and sensitivity analyses.

\subsection{Density-based topology optimization approach}\label{sec:dens_model}
To state the optimization problem in a computable form, the design must be discretized as well. We describe the material layout on the same finite element grid that is used to evaluate the structural response: each element $e$ is assigned a design density $\rho_e$. This approximates $\chi$ in \eqref{eq:indicator} as an element-wise constant. Retaining the binary character of $\chi$ would then result in an integer program with $\Numelem$ variables, which is intractable for fine meshes and prevents the use of gradient-based optimizers. Following the density-based approach to TO \cite{sigmund2004}, we therefore relax the design variables to continuous values $0 \leq \rho_e \leq 1$, where the upper bound denotes solid material and the lower bound indicates void. The design densities are collected in the vector $\rhoo \in \mathbb{R}^{\Numelem}$. The relaxation admits elements with intermediate densities, which have no direct physical interpretation in this context. In the remainder of this section we describe how each element's $\rho_e$ controls the local material properties, and how intermediate values are penalized such that the optimizer is steered towards near-binary designs.

We start by applying a filtering operation to the design vector, to obtain the filtered density $\tilde{\rhoo}$. This is done for several reasons, the first of which is to prevent the emergence of checkerboard patterns (i.e., alternating solid-void element structures). It also imposes a controllable length scale on the design, and results in a gradual transition between solid and void regions. We express the general operation as
\begin{equation}\label{eq:filter_general}
	\tilde{\rhoo} = \mathcal{F}(\rhoo),
\end{equation}
where $\mathcal{F} : \mathbb{R}^{\Numelem} \rightarrow \mathbb{R}^{\Numelem}$ denotes a filtering operator. We implement two options for $\mathcal{F}$, selected according to the spatial dimension of the problem under consideration. For 2-D problems we use the weighted-distance filter \cite{bruns01, Bourdin2001}, which obtains the filtered density as
\begin{equation}\label{eq:HATfilter}
	\tilde{\rho}_e = \frac{\sum_{i \in \mathcal{N}_r} \left(r_f - \lVert \bs{x}_e - \bs{x}_i \rVert\right) \rho_i}{\sum_{i \in \mathcal{N}_r} \left(r_f - \lVert \bs{x}_e - \bs{x}_i \rVert\right)}.
\end{equation}
Here the set $\mathcal{N}_r$ contains all elements whose centroid lies within a circle of radius $r_f$, centered at the centroid $\bs{x}_e$ of the considered element (including the element itself). The weights $\left(r_f - \lVert \bs{x}_e - \bs{x}_i \rVert\right)$ are always positive. The filtering operator \eqref{eq:HATfilter} reads $\mathcal{F} = \bs{D}^{-1}\bs{W}\rhoo$, where we define $\bs{W}$ as the (sparse) matrix of these weights, and $\bs{D}$ as a diagonal matrix in which each diagonal entry contains the corresponding row sum of $\bs{W}$. Both $\bs{W}$ and $\bs{D}$ depend only on element geometry and are therefore assembled once.

For 3-D problems we use the Helmholtz-type PDE filter of Lazarov and Sigmund \cite{LazarovSigmund2011}. This is done because the number of elements within the distance $r_f$ grows cubically in 3-D, making $\bs{W}$ from \eqref{eq:HATfilter} much less sparse (and therefore costly to store and apply). The PDE filter obtains the filtered density by solving the equation
\begin{equation}\label{eq:PDEfilter}
	-r^2 \nabla^2 \tilde\rho + \tilde\rho = \rho \quad \text{in } \Omega, \qquad \pdv{\tilde\rho}{n} = 0 \quad \text{on } \partial\Omega.
\end{equation}
Here $r = r_f/(2\sqrt{3})$ is the Helmholtz length scale corresponding to the filter radius $r_f$ of \eqref{eq:HATfilter}. Discretizing \eqref{eq:PDEfilter} on the same finite element grid as the analysis results in $\mathcal{F} = v_e \bs{T}^\intercal \bs{K}_F^{-1} \bs{T} \rhoo$, where $\bs{K}_F$ denotes the nodal Helmholtz operator, $\bs{T}$ maps element quantities to nodal (averaged) quantities, and $v_e$ is the element volume. We note that $\bs{K}_F$ and $\bs{T}$ depend only on the element geometry and on $r_f$, so they are assembled once. Notably, $\bs{K}_F$ is generally sparser than $\bs{W}$, and its sparsity pattern does not depend on $r_f$. This is why PDE filtering is commonly used for 3-D problems (cf.~\cite{Kristiansen2022, Wang25matrixfree}).

After the filtered density vector is obtained, a projection $\mathcal{P}: \mathbb{R} \rightarrow \mathbb{R}$ \cite{Guest2004, WangLazarovSigmund2011} is performed on each individual element's filtered density. This pushes the densities of intermediate elements towards either 0 or 1 as
\begin{equation}\label{eq:projection}
	\bar{\rho}_e = \mathcal{P}\left(\tilde{\rho}_e\right) \equiv \frac{\tanh\left(\beta_p \eta_p\right) + \tanh\left(\beta_p\left(\tilde{\rho}_e - \eta_p\right)\right)}{\tanh\left(\beta_p \eta_p\right) + \tanh\left(\beta_p\left(1 - \eta_p\right)\right)},
\end{equation}
where $\beta_p > 0$ is the projection slope (or steepness) and $\eta_p \in \left(0,1\right)$ denotes the mid-point (i.e., the threshold above which elements are pushed towards 1). Here, the subscript $p$ distinguishes the projection parameters from the time-integration parameters of Section~\ref{sec:discretization}.

The projected density field $\rhoP$ represents the structural design, akin to the role of the indicator function in \eqref{eq:indicator}. The stiffness and mass of each element are obtained by interpolating  $\bar{\rho}_e$. For the stiffness, we use the RAMP scheme of Stolpe and Svanberg \cite{stolpe01},
\begin{equation}\label{eq:ramp}
	\eta_K(\bar{\rho}_e) = \eta_{\min} + \frac{\bar{\rho}_e}{1+q\left(1-\bar{\rho}_e\right)}\left(1-\eta_{\min}\right),
\end{equation}
where $q \geq 0$ is a parameter controlling the interpolation. $\eta_{\min}$ is a small positive lower bound that prevents the stiffness matrix from becoming singular. The element mass is interpolated as
\begin{equation}\label{eq:massinterp}
	\eta_M(\bar{\rho}_e) = \mu_{\min} + \left(1-\mu_{\min}\right)\bar{\rho}_e.
\end{equation}
This combination can be preferred over SIMP-type penalization for dynamic problems, as noted by Giraldo-Londo\~no and Paulino~\cite{GiraldoLondonoPaulino2021}. Moreover, when the stiffness of an element decays faster than its mass as the density approaches zero, low-density regions can exhibit high local accelerations, which can destabilize the analysis. To prevent this, we set $\eta_{\text{min}}=10^{-6}$ and $\mu_{\text{min}} = 10^{-7}$. This ensures that the mass of void elements is low relative to their stiffness, which helps to keep local vibrations at higher frequencies (above those excited by the loads).

The values of \eqref{eq:ramp} and \eqref{eq:massinterp} multiply the corresponding element-level stiffness and mass matrices. The global matrices of \eqref{eq:semidiscrete} are subsequently assembled as
\begin{equation}\label{eq:assembly}
	\K(\rhoP) = \assembly_{e=1}^{\Numelem} \eta_K(\bar{\rho}_e)\, \bs{k}_E, \qquad
	\M(\rhoP) = \assembly_{e=1}^{\Numelem} \eta_M(\bar{\rho}_e)\, \bs{m}_E,
\end{equation}
where $\bs{k}_E$ and $\bs{m}_E$ denote the element stiffness matrix and the consistent element mass matrix of a solid element, respectively. Damping is modeled as Rayleigh damping, cf.~\cite{GiraldoLondonoPaulino2021},
\begin{equation}\label{eq:rayleigh}
	\C(\rhoP) = a_R \M(\rhoP) + b_R \K(\rhoP),
\end{equation}
with mass- and stiffness-proportional coefficients $a_R$ and $b_R$, whose values are listed in Section~\ref{sec:examples}.

For clarity and later reference, we now summarize the topology optimization and analysis procedure. Together, these steps describe how a given design vector $\rhoo$ determines the response $\uu_t$ of a structure. This can be expressed as
\begin{equation}\label{eq:chain}
	\rhoo \;\xrightarrow{\text{filtering: }\mathcal{F}}\; \rhoT \;\xrightarrow{\text{projection: }\mathcal{P}}\; \rhoP \;\xrightarrow{\text{interpolation: }\eta_K, \eta_M}\; \K, \M, \C \;\xrightarrow{\text{time-integration: }\text{HHT-}\alpha}\; \uu_t, \ud_t, \udd_t .
\end{equation}

\subsection{Optimization problem statement}\label{sec:problem_formulation}
Based on the discretization of both the response and the design, we can state the discrete counterpart of the optimization problem of \eqref{p:continuum} as
\begin{equation}
    \begin{alignedat}{3}
		& \rhoo^\star = && \minimize \quad &&  g_0 (\rhoP, \uu_t) \\
		&       && \ \text{subject to} \quad  && g_i (\rhoP, \uu_t) \leq 0 , \quad i=1\dots N_g,\\
		&       &&  \quad                     && \bs{0}\leq\rhoo \leq\bs{1},\\
		&       &&   \  \text{with}           && \bs{R}_0(\rhoP, \udd_0) = \bs{0}, \\
		&       &&                            &&
        \left. \begin{aligned}
            &\bs{R}_t(\rhoP, \udd_t, \udd_{t-1}, \ud_{t-1}, \uu_{t-1}) = \bs{0} \quad  \\
            &\bs{P}_t(\udd_t, \udd_{t-1}, \ud_{t-1}, \uu_{t-1}, \uu_t )  = \bs{0}  \\
            &\bs{Q}_t(\udd_t, \udd_{t-1}, \ud_{t}, \ud_{t-1})  = \bs{0}
        \end{aligned} \right\}
          \quad t=1\dots \Ntime.
	\end{alignedat}\tag{$P_{\text{discrete}}$}\label{p:discrete}
\end{equation}
In the above, we use $g_0$ to denote any generic objective function, which may depend on the design and on the response at any time step. In this work we consider three objectives. The first is
\begin{equation}\label{eq:mdc}
	g_0^{\text{MDC}} = \frac{1}{\Ntime}\sum_{t=1}^{\Ntime} \bs{f}_t^\intercal \uu_t,
\end{equation}
which measures the mean dynamic compliance (MDC). The second is the mean strain energy (MSE),
\begin{equation}\label{eq:mse}
	g_0^{\text{MSE}} = \frac{1}{\Ntime}\sum_{t=1}^{\Ntime} \frac{1}{2}\,\uu_t^\intercal \K \uu_t,
\end{equation}
and the third is the mean displacement of one or more specific DOFs,
\begin{equation}\label{eq:dof}
	g_0^{\text{DOF}} = \frac{1}{\Ntime}\sum_{t=1}^{\Ntime} \bs{l}^\intercal \uu_t.
\end{equation}
Here $\bs{l}$ denotes a vector with non-zero entries that select specific DOFs in $\uu_t$ (all other entries in $\bs{l}$ are zero). All three objectives described here are normalized by the number of time steps.

The functions $g_i$ denote the $N_g$ constraints. In this work, we consider only a single volume constraint, so $N_g=1$ in all cases. The constraint is formulated as
\begin{equation}\label{eq:volume}
	g_1(\bar{\rhoo}) = \frac{\sum_{e=1}^{\Numelem} v_e \bar{\rho}_e}{V_f \sum_{e=1}^{\Numelem} v_e} - 1.
\end{equation}
Here, $v_e$ is the element volume and $0 < V_f \leq 1$ is the fraction of allowed material.

\subsection{Robust problem formulation}\label{sec:robust}
Designs resulting from TO can be very sensitive to small geometric variations. To mitigate this, the robust approach \cite{Sigmund2009, WangLazarovSigmund2011} is used. This considers three realizations of the same design, which are obtained by projecting the filtered density with three slightly different values for $\eta_p$ in \eqref{eq:projection}, e.g., $\eta_p \in \left\{0.4, 0.5, 0.6\right\}$. The realization obtained with $\eta_p=0.5$ is henceforth denoted as $\rhooI$, and is referred to as the ``intermediate'' realization. The realization obtained with the lower mid-point (in the provided example $\eta_p=0.4$) is the ``dilated'' realization $\rhooD$. Conversely, the realization obtained with the higher mid-point (in the provided example $\eta_p=0.6$) is the ``eroded'' realization $\rhooE$.

The robust approach converts the original minimization problem \eqref{p:discrete} into a min-max problem, in which the ``worst-performing'' design is used to guide the optimizer. Mathematically, \eqref{p:discrete} is rewritten as
\begin{equation}
	\begin{alignedat}{3}
		& \rhoo^\star = && \minimize \quad && \max \left\{ g_0 (\rhooE, \uu_{t,E}),\ g_0 (\rhooI, \uu_{t,I}),\ g_0 (\rhooD, \uu_{t,D}) \right\} \\
		&       && \ \text{subject to} \quad  && g_1 (\rhooD) \leq 0 , \\
		&       &&  \quad                     && \bs{0}\leq\rhoo \leq\bs{1},\\
		&       &&   \  \text{with}           && \bs{R}_0(\rhooE,\udd_{0,E}) = \bs{R}_0(\rhooI, \udd_{0,I}) = \bs{R}_0(\rhooD, \udd_{0,D}) =  \bs{0}, \\
		&       &&                            &&
		\left. \begin{aligned}
			&\bs{R}_t(\rhoP_d, \udd_{t,d}, \udd_{t-1,d}, \ud_{t-1,d}, \uu_{t-1,d}) = \bs{0} \quad  \\
			&\bs{P}_t(\udd_{t,d}, \udd_{t-1,d}, \ud_{t-1,d}, \uu_{t-1,d}, \uu_{t,d} )  = \bs{0}  \\
			&\bs{Q}_t(\udd_{t,d}, \udd_{t-1,d}, \ud_{t,d}, \ud_{t-1,d})  = \bs{0}
		\end{aligned} \right\}
		\quad \begin{matrix} t=1\dots \Ntime, \\ d\in\left\{ E,I,D\right\}. \end{matrix}
	\end{alignedat}\tag{$P_{\text{ref.}}$}\label{p:reference}
\end{equation}
This is the reference problem that we optimize in this work. The key difference between \eqref{p:discrete} and \eqref{p:reference} is that solving \eqref{p:reference} requires three response analyses, one for each realization. Moreover, the volume constraint \eqref{eq:volume} is imposed on $\rhooD$ only, as it has the most material by definition.

\section{Adjoint sensitivity analysis}\label{sec:adjoint}
The transient response considered in the topology optimization problem \eqref{p:reference} is coupled in time. This is because the state variables at any given time step ($\udd_t, \ud_t, \uu_t$) depend on those of the previous time step ($\udd_{t-1}, \ud_{t-1}, \uu_{t-1}$). This must be taken into account in the adjoint sensitivity analysis of the objective, which is discussed in this section (cf.~\cite{GiraldoLondonoPaulino2021,pollini2018adjoint}). We follow the notation of Giraldo-Londo\~no and Paulino~\cite{GiraldoLondonoPaulino2021}.

We now consider a generic objective function that depends both on the projected densities ($\rhoP$) and on the response ($\uu_t$), i.e.
\begin{equation}\label{eq:objective_form}
	g_0 = g_0\left(\rhoP, \uu_t\right).
\end{equation}
Differentiating this expression with respect to a single projected density $\bar{\rho}_e \in \rhoP$ results in
\begin{equation}\label{eq:objective_form_diff}
	\frac{dg_0}{d\rbe} = \prb{g_0} + \sum_{t=1}^{\Ntime} \pdv{g_0}{\uu_t}\prb{\uu_t}.
\end{equation}
Here, the explicit and implicit dependencies of $g_0$ on $\rhoP$ are taken into account. We wish to omit the response sensitivity terms ($\prb{\uu_t}$) from \eqref{eq:objective_form_diff}, as these are computationally expensive. To achieve this, we define the augmented functional $\hat{g}_0$ using the adjoint variables $\xii_t$, $\muu_t$, and~$\nuu_t$, multiplied by the residuals at each time step,
\begin{align}\label{eq:augment_func}
	\begin{split}
		\hat{g}_0 = g_0 &+ \xii_0^\intercal \bs{R}_0\left(\rhoP, \udd_0\right) + \sum_{t=1}^{\Ntime} \xii_t^\intercal \bs{R}_t\left(\rhoP , \udd_t, \udd_{t-1}, \ud_{t-1}, \uu_{t-1} \right)  \\& + \sum_{t=1}^{\Ntime} \muu_t^\intercal \bs{P}_t\left(\udd_t , \udd_{t-1}, \ud_{t-1}, \uu_{t-1}, \uu_t \right)
		  +\sum_{t=1}^{\Ntime}\nuu_t^\intercal \bs{Q}_t \left(\udd_t,\udd_{t-1}, \ud_t,\ud_{t-1}\right).
	\end{split}
\end{align}
Importantly, both the value and sensitivity of $\hat{g}_0$ are equal to those of $g_0$ for any choice of the adjoint variables. This is because the residuals are equal to zero at every time step. To obtain expressions for the adjoint variables, we differentiate \eqref{eq:augment_func} and collect all terms that multiply the implicit response derivatives at every time step. By setting these expressions to zero we derive linear problems for the adjoint variables, known as the adjoint problems. These problems are also coupled in time, and must be solved in a backward-in-time manner (i.e., starting from the final state). The full derivation is included in Appendix~\ref{app:adjoint}, and the result is simply stated here.

The adjoint problems are solved for $t=\Ntime\dots 1$. At each time step, they read
\begin{align}\label{eq:adjoint_t}
	\begin{split}
		\muu_{t} & = \left(\pdv{g_0}{\uu_{t}}\right)^\intercal
		+ \K^\intercal \xii_{t+1}
		+\muu_{t+1},\\
		\nuu_{t} &=
		\Czero^\intercal\xii_{t+1} + \dt\muu_{t+1} + \nuu_{t+1} ,\\
		\Mone^\intercal \xii_{t} &= -\Mzero^\intercal\xii_{t+1} - \dt\left[\gamma\nuu_{t} +(1-\gamma)\nuu_{t+1}\right]-\dt^2 \left[\beta \muu_{t} +\left(\frac{1}{2}-\beta\right)\muu_{t+1} \right] .
	\end{split}
\end{align}
The equations are evaluated in the order given: $\muu_t$ and $\nuu_t$ depend only on the adjoint variables of step $t+1$, after which $\xii_t$ follows from a solve with $\Mone^\intercal$. Importantly, all terms carrying the subscript $t+1$ are absent at $t=\Ntime$. Evaluating \eqref{eq:adjoint_t} at $t=\Ntime$ therefore gives $\nuu_{\Ntime} = \bs{0}$ and $\muu_{\Ntime} = \left(\pdv{g_0}{\uu_{\Ntime}}\right)^\intercal$, after which $\xii_{\Ntime}$ follows from the last equation as $\Mone^\intercal\xii_{\Ntime} = -\dt^2\beta\muu_{\Ntime}$. These coincide with the expressions obtained by grouping the $t=\Ntime$ terms of \eqref{eq:augment_func} directly, which is done in the step-by-step derivation included in Appendix~\ref{app:adjoint}.

At $t=0$, a single adjoint equation for $\xii_0$ remains, which reads
\begin{equation}\label{eq:adjoint_t0}
		\M^\intercal \xii_{0} = -\Mzero^\intercal\xii_{1}-\dt^2\left(\frac{1}{2}-\beta\right)\muu_{1}   - \dt(1-\gamma)\nuu_{1} .
\end{equation}
After all adjoint variables have been computed, the derivative of \eqref{eq:augment_func} with respect to $\bar{\rho}_e$ reduces to
\begin{equation}\label{eq:final_sens}
\frac{d\hat{g}_0}{d\rbe} = \prb{g_0} +  \sum_{t=0}^{\Ntime}\xii_t^\intercal \prb{\bs{R}_t} .
\end{equation}
In summary, the adjoint variables are computed backward in time by solving \eqref{eq:adjoint_t} for $t=\Ntime\dots 1$, after which $\xii_0$ follows from \eqref{eq:adjoint_t0}. We then compute the sensitivity by evaluating \eqref{eq:final_sens}. In this evaluation, we require the explicit derivative of \eqref{eq:resR} with respect to $\bar{\rho}_e$,
\begin{equation}\label{eq:Rt_derivative}
	\prb{\bs{R}_t} = \prb{\Mone} \udd_t + \prb{\Mzero} \udd_{t-1} + \prb{\Czero} \ud_{t-1} + \prb{\K}\uu_{t-1}.
\end{equation}
Based on the definitions of the matrices given in \eqref{eq:matrices}, we can rewrite \eqref{eq:Rt_derivative} as
\begin{align}\label{eq:derivativeRt}
	\begin{split}
		\prb{\bs{R}_t} &=     \left[\prb{\M}+(1-\alpha)\gamma\dt\prb{\C} +\left(1-\alpha\right)\beta\dt^2 \prb{\K}  \right] \udd_t
		  +\left[(1-\alpha)(1-\gamma)\dt\prb{\C} + (1-\alpha)\left(\frac{1}{2}-\beta\right)\dt^2\prb{\K}\right]     \udd_{t-1}
		                 \\
		                 & \ \ \  +  \left[\prb{\C}+ (1-\alpha)\dt\prb{\K}\right]    \ud_{t-1} +\prb{\K}  \uu_{t-1} .
	\end{split}
\end{align}
The expression in \eqref{eq:derivativeRt} is valid for all $1\leq t \leq \Ntime$. At $t=0$, the derivative of the residual reduces to
\begin{equation}
		\prb{\bs{R}_0} = \prb{\M}\udd_0 + \prb{\C}\ud_0 + \prb{\K}\uu_0 .
\end{equation}
The sensitivities obtained above are with respect to the projected densities. The sensitivities with respect to the design variables $\bs{\rho}$, which are passed to the optimizer, follow from the chain rule through the projection \eqref{eq:projection} and the filter \eqref{eq:filter_general}. For a generic objective or constraint $g$, this reads
\begin{equation}\label{eq:sens_chain_rule}
	\frac{d g}{d \bs{\rho}} = \frac{d g}{d \rhoP}\,\pdv{\rhoP}{\bs{\rho}} , \qquad \pdv{\rhoP}{\bs{\rho}} = \mathrm{diag}\!\left(\mathcal{P}'(\rhoT)\right) \pdv{\rhoT}{\bs{\rho}} .
\end{equation}
Here, $\mathcal{P}'$ is the derivative of \eqref{eq:projection}, evaluated for each element, and $\pdv{\rhoT}{\bs{\rho}}$ is the filter matrix, i.e., $\bs{D}^{-1}\bs{W}$ for the weighted-distance filter \eqref{eq:HATfilter} and $v_e\bs{T}^\intercal\bs{K}_F^{-1}\bs{T}$ for the PDE filter \eqref{eq:PDEfilter}. In the robust formulation \eqref{p:reference}, this is done separately for each of the three realizations, as each has its own projection mid-point $\eta_p$.

We highlight the following properties of the back-propagation procedure for the adjoint variables.
\begin{itemize}
	\item The procedure is valid for any objective of the form \eqref{eq:objective_form}, i.e., one that depends on the design and/or the displacement at any time step. A modification needs to be made in cases where the objective depends on the velocity or acceleration.

	\item The expressions above assume that the external force is design-independent. Therefore, in the case of ground acceleration the derivation needs to be modified. In that case, the external force becomes a design-dependent inertia force vector (proportional to the mass).

	\item In the evaluation of the objective sensitivity expression \eqref{eq:final_sens}, the adjoint vector $\xii_t$ is multiplied by the response vectors. This implies that the forward-in-time response and the backward-in-time adjoint vectors must be available in memory simultaneously.
\end{itemize}

\section{Optimization with equivalent loads}\label{sec:subproblem}
The adjoint method as described in Section~\ref{sec:adjoint} is very effective for the computation of objective sensitivities. This statement is supported by its ubiquitous application in the literature, e.g., \cite{Zhao2016, Shobeiri2020, GiraldoLondonoPaulino2021, Gorman2024, Alexandersen2025, Alexandersen26, james15, ivarssonWallinTortorelli18, Norgaard16, wu22}. As our baseline we therefore solve \eqref{p:reference} directly using the adjoint sensitivities (cf.~Section~\ref{sec:adjoint}) in combination with a gradient-based optimizer, which we refer to as the ``adjoint-in-time approach''.

Here, we investigate a different solution strategy to solve \eqref{p:reference} using the first-order equivalent static loads (FESL) method. In this approach, the problem is solved \emph{indirectly} through a sequence of sub-problems. In each sub-problem a static approximation of the transient response is considered, which is constructed via equivalent loads. The solution to the sub-problem is used to update the design, and the subsequent sub-problem is constructed based on the new design. This process is repeated until stopping criteria are met. Both the adjoint-in-time and the proposed FESL workflows are depicted in Figure~\ref{fig:workflows}.

Before we discuss the FESL method (which is the focus of this work), we first give a brief overview of the original equivalent static loads (ESL) approach \cite{choi2002,KangParkArora2006}. In the context of transient problems, the ESL method has historically been a popular method. It also continues to receive attention in recent works (cf.~\cite{triller22, Cao2025}). We note that the focus in this work lies on FESL, which we motivate later in this section.

\subsection*{Classical ESL formulation}
The classical ESL approach starts by computing static loads from the transient response. As an example, we consider a structural design described by $\rhok$, where the superscript $k$ denotes the (outer) optimization iteration. Based on the transient response of this structure, we can directly compute an equivalent load at a given time step as
\begin{equation}\label{eq:0esl}
	\bs{f}^{ESL}_t = \bs{K}\left(\rhok \right) \uu_t .
\end{equation}
Here, $\K(\rhok)$ is the linear stiffness matrix assembled for $\rhok$. The transient displacement at the $t$-th time step is denoted as $\uu_t$. If the same structure were to be statically loaded with $\bs{f}^{ESL}_t$, we would trivially obtain $\K\uu = \bs{f}^{ESL}_t \rightarrow \uu = \uu_t$. In other words, the ESL is computed such that the static response of the structure to the ESL results in the same displacement field (at the time step for which the ESL is computed).

The central idea underlying the original ESL approach is that the transient displacement field of a \emph{different design}, e.g.,~$\uuin$ for $\rhoin \neq \rhok$, can be approximated by evaluating the static response to $\bs{f}^{ESL}_t$. Mathematically, the approximation is expressed as
\begin{equation}\label{eq:0esl_eval}
	\uuin_t \approx \bs{K}(\rhoin)^{-1} \bs{f}^{ESL}_t =  \bs{K}(\rhoin)^{-1}\bs{K}\left(\rhok \right) \uu_t .
\end{equation}
The ESL approach works by first computing a set of ESLs from the transient response of a structure. It then constructs a sub-problem (starting from $\rhok$) in which \eqref{eq:0esl_eval} acts as an approximation of the response. The formulation of the corresponding ESL sub-problem reads
\begin{equation}
	\begin{alignedat}{3}
		&  \rhoin^\star = && \minimize \quad &&  g_0 (\rhoin, \uuin_\tau) \\
		&       && \ \text{subject to} \quad  && g_i (\rhoin, \uuin_\tau) \leq 0 , \quad i=1\dots N_g,\\
		&       &&  \quad                     && \bs{0} \leq \rhoin_{\text{min}} \leq\rhoin \leq \rhoin_{\text{max}} \leq \bs{1},\\
		&       &&   \  \text{with}           && \K(\rhoin) \uuin_\tau = \bs{f}^{ESL}_\tau, \quad \tau=1\dots N_L.
	\end{alignedat}\tag{$\hat{P}_{\text{ESL}}$}\label{p:esl}
\end{equation}
Here, $\rhoin$ denotes the inner design vector of the sub-problem, which is associated with the approximate displacement $\uuin_\tau$. The latter is evaluated for $N_L \leq \Ntime$ loads, where $N_L$ denotes the number of loads considered.\footnote{\label{fn:sampling}In the current work we sample the load at equidistant time steps. The time-averaged objectives \eqref{eq:mdc}--\eqref{eq:dof} are therefore replaced by averages of the $N_L$ time steps in the sub-problems.} Furthermore, the vectors $\rhoin_{\text{min}}$ and $\rhoin_{\text{max}}$ are optional move limits that prevent $\rhoin$ from drifting too far from $\rhok$. In the sub-problem, the same objective and constraints as in \eqref{p:reference} are used, but they are evaluated based on the inner design $\rhoin$ and its approximate response $\uuin_\tau$. The solution to \eqref{p:esl}, denoted as $\rhoin^\star$, is then used to update the design (i.e., $\bs{\rho}^{k+1}=\rhoin^\star$).

\subsection*{First-order formulation (FESL)}
A shortcoming of the original ESL approach is that the approximation of the sub-problem response \eqref{eq:0esl_eval} is zeroth order \cite{stolpe14}. This prevents the sub-problems from reaching or even identifying designs that are optimal to the reference problem \cite{Stolpe2018}. In light of this, a modification was proposed, namely the use of \textit{first-order} equivalent static loads (FESL) \cite{stolpe23}. This concept has successfully been applied to sizing optimization problems considering time-dependent and nonlinear-static responses \cite{stolpe23, BuzagloPollini2026, algra26}, as discussed in Section~\ref{sec:introduction}. The FESL approach adds a first-order term to the ESL approximation, which ensures that the approximate response becomes a first-order approximation of the transient response. Mathematically, this is done as a first-order Taylor expansion of the ESL, evaluated at $\rhoo=\rhok$. The resulting formulation reads
\begin{align}
	\begin{split}\label{eq:fesl}
	\bs{f}^{FESL}_t(\rhoin) &= \bs{K}\left(\rhok \right) \uu_t + \left.\pdv{\left[\K\left(\rhoo \right) \uu_t(\rhoo)\right]}{\rhoo}\right|_{\rhoo=\rhok} \left(\rhoin - \rhok\right)\\
	&= \bs{K}\left(\rhok \right) \uu_t + \left[\pdv{\K(\rhok)}{\rhoo}\uu_t + \K(\rhok)\pdv{\uu_t}{\rhoo}\right]\left(\rhoin -\rhok\right) .
	\end{split}
\end{align}
We point out that all terms that contain (derivatives of) $\K$ and $\uu_t$ in \eqref{eq:fesl} are evaluated at $\rhok$. When \eqref{eq:fesl} is used as the response approximation, the updated sub-problem formulation reads
\begin{equation}
	\begin{alignedat}{3}
		&  \rhoin^\star = && \minimize \quad &&  g_0 (\rhoin, \uuin_\tau) \\
		&       && \ \text{subject to} \quad  && g_i (\rhoin, \uuin_\tau) \leq 0 , \quad i=1\dots N_g,\\
		&       &&  \quad                     && \bs{0} \leq \rhoin_{\text{min}} \leq\rhoin \leq \rhoin_{\text{max}} \leq \bs{1},\\
		&       &&   \  \text{with}           && \K(\rhoin) \uuin_\tau = \bs{f}^{FESL}_\tau(\rhoin), \quad \tau=1\dots N_L.
	\end{alignedat}\tag{$\hat{P}_{\text{FESL}}$}\label{p:Fesl}
\end{equation}
The sub-problem \eqref{p:Fesl} is inexpensive to solve, because its response approximation is static. A single evaluation of $\uuin_\tau$ requires the solution of $N_L$ static systems with the same matrix $\K(\rhoin)$, which can be solved in batch. When computing the sensitivities, the standard adjoint approach can be used considering a design-dependent load. For each sub-problem function, this requires $N_L$ adjoint solves with the same matrix, which can again be solved in batch. The adjoint sensitivity of a sub-problem function $g_i$ is expressed as
\begin{equation}\label{eq:fesl_sub_sens}
	\frac{dg_i}{d\rhoin} =\pdv{g_i}{\rhoin} + \sum_{\tau=1}^{N_L} \bs{\lambda}_\tau^\intercal \left[ \pdv{\bs{f}^{FESL}_\tau}{\rhoin} - \pdv{\K(\rhoin)}{\rhoin}\uuin_\tau \right], \qquad \text{with } \K(\rhoin)\,\bs{\lambda}_\tau = \left(\pdv{g_i}{\uuin_\tau}\right)^{\!\intercal} .
\end{equation}
The benefits described above also hold for the classical ESL sub-problem \eqref{p:esl}, in which the load derivative term in \eqref{eq:fesl_sub_sens} vanishes. What distinguishes FESL is that its sub-problem \eqref{p:Fesl} is a first-order approximation of \eqref{p:reference}.\footnote{\label{fn:first_order}Strictly, this holds only if an equivalent load is sampled at every time step ($N_L=\Ntime$) and if a fully accurate DSA is used. In this work we sample at fewer time steps and use an approximate DSA procedure, so the first-order property holds only approximately (cf.~Section~\ref{sec:fesl_approx}).} The zeroth-order property still holds for FESL, because at $\rhoin=\rhok$ the equivalent loads reproduce the transient response as $\K(\rhok)\uuin_t(\rhok) = \bs{f}^{FESL}_t(\rhok) = \K(\rhok)\uu_t$. From this it follows that $\uuin_t(\rhok)=\uu_t$. We prove the first-order property by differentiating the response evaluation in \eqref{p:Fesl} (i.e., \eqref{eq:fesl}) with respect to the inner design variables $\rhoin$. To wit,
\begin{align}
	\begin{split}\label{eq:fesl_proof}
		\pdv{\rhoin} \left(\K(\rhoin) \uuin_t \right)  &= \pdv{\rhoin} \left(\bs{K}\left(\rhok \right) \uu_t + \left.\pdv{\left[\K\left(\rhoo \right) \uu_t(\rhoo)\right]}{\rhoo}\right|_{\rhoo=\rhok} \left(\rhoin - \rhok\right)\right) = \left.\pdv{\left[\K\left(\rhoo \right) \uu_t(\rhoo)\right]}{\rhoo}\right|_{\rhoo=\rhok},
		\\
		\pdv{\K(\rhoin)}{\rhoin}\uuin_t + \K(\rhoin)\pdv{\uuin_t}{\rhoin} &= \pdv{\K(\rhok)}{\rhoo}\uu_t + \K(\rhok)\pdv{\uu_t}{\rhoo}
		\\
		&\quad \rightarrow \text{at $\rhoin = \rhok$ we obtain}  \ \pdv{\uuin_t}{\rhoin} = \pdv{\uu_t}{\rhoo} \ \ \text{(using $\uuin_t(\rhok)=\uu_t$)}.
	\end{split}
\end{align}
We now make two observations on the two components of the first-order term in \eqref{eq:fesl}. The explicit derivative term is $\pdv{\K}{\rhoo}\uu_t$. This can be computed locally at a low computational cost by differentiating the density-based TO model and applying the chain rule to \eqref{eq:chain}, since each projected density $\rbe$ only influences the stiffness of element $e$, so $\prb{\K}$ is sparse. The implicit derivative term is $\K\pdv{\uu_t}{\rhoo}$. This quantity can be computed via direct sensitivity analysis. It is also a global quantity, since every entry of $\uu_t$ can be influenced by every entry of $\rhoo$, so its computation presents a potentially significant storage requirement. The computational cost of the (exact) DSA procedure is further discussed in Section~\ref{sec:dsa_cost}.

In the following sections, we first present the reference (i.e., fully accurate) direct sensitivity analysis procedure in Section~\ref{sec:direct_sensitivity}. We then present two approximations that can be used to significantly reduce the computational cost of this analysis in Section~\ref{sec:approx_dsa}.
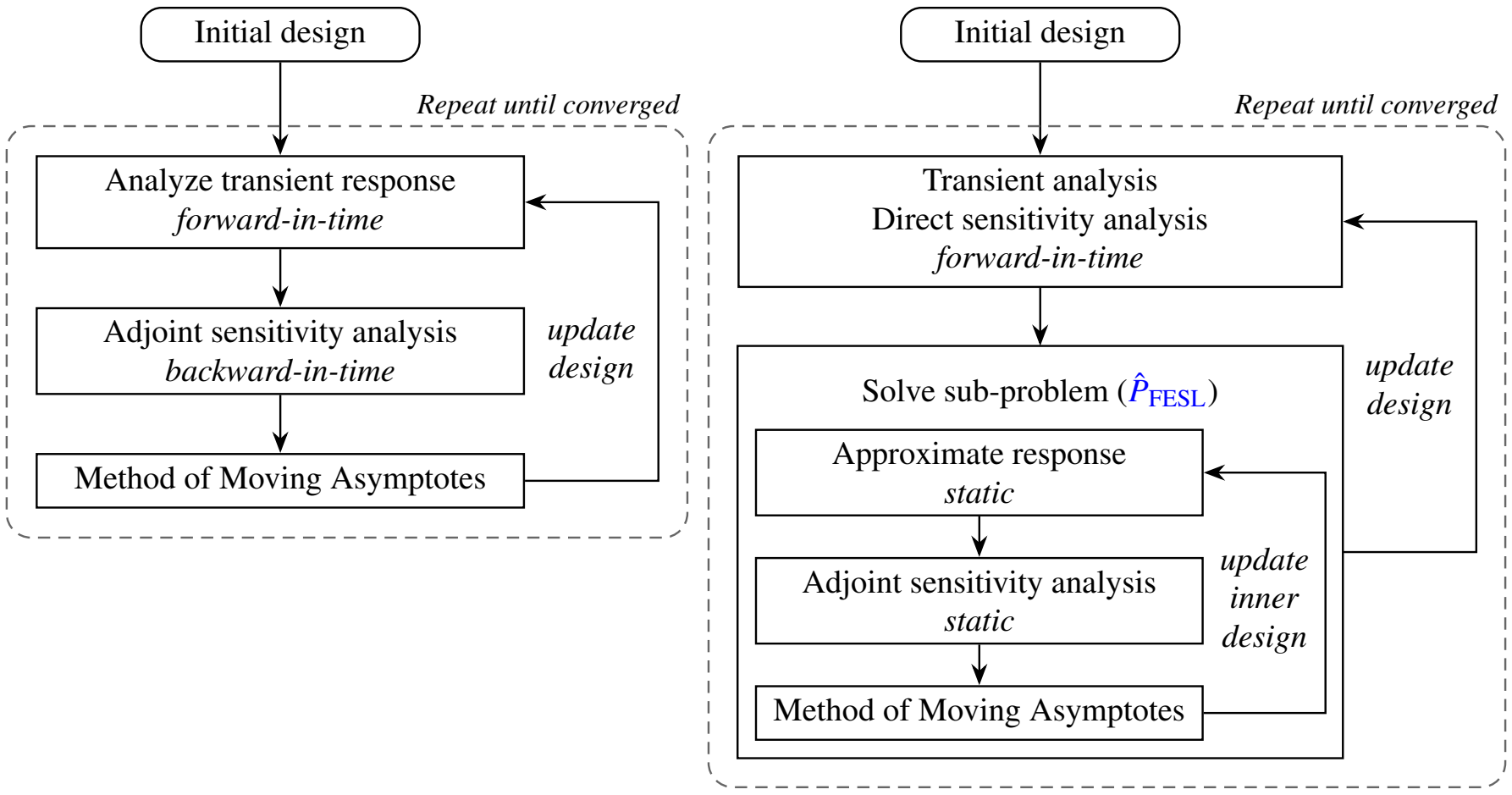
\begin{figure}
	\centering
		\def\figwidthfrac{0.715}
	\def\wfsubproblem#1#2{
		\coordinate (#1-2-tl) at ($(#1-1.south west)+(0,-\gapin)$);
		\node[anchor=north, align=center, inner sep=2pt] (#1-2-title)
			at ($(#1-1.south |- #1-2-tl)+(0,-\inpad)$)
			{Solve sub-problem \eqref{#2}};
		\node[ibox, anchor=north west] (#1-i1)
			at ($(#1-2-tl |- #1-2-title.south)+(\inpad,-\intitle)$)
			{Approximate response\\\textit{static}};
		\node[ibox, anchor=north] (#1-i2) at ($(#1-i1.south)+(0,-\ingapv)$)
			{Adjoint sensitivity analysis\\\textit{static}};
		\node[ibox, anchor=north] (#1-i3) at ($(#1-i2.south)+(0,-\ingapv)$)
			{Method of Moving Asymptotes};
		\coordinate (#1-2-br) at ($(#1-1.south east |- #1-i3.south)+(0,-\inpad)$);
		\draw (#1-2-tl) rectangle (#1-2-br);
		\draw[arr] (#1-i1) -- (#1-i2);
		\draw[arr] (#1-i2) -- (#1-i3);
		\draw[arr] (#1-i3.east) -| ($(#1-i1.east)+(\inloop,0)$) -- (#1-i1.east);
		\node[align=center, inner sep=1.5pt]
			at ($(#1-i2.east)+(0.5*\inloop,0)$)
			{\textit{update}\\\textit{inner}\\\textit{design}};
		\draw[arr] (#1-1.south) -- (#1-1.south |- #1-2-tl);
		\coordinate (#1-2-c) at ($(#1-2-tl)!0.5!(#1-2-br)$);
		\coordinate (#1-2-e) at (#1-2-br |- #1-2-c);
		\draw[arr] (#1-2-e) -| ($(#1-1.east)+(\loopsep,0)$) -- (#1-1.east);
		\node[align=center, inner sep=1.5pt]
			at ($(#1-1.east)!0.5!(#1-2-e)+(0.5*\loopsep,0)$)
			{\textit{update}\\\textit{design}};
		\coordinate (#1-tl) at ($(#1-1.north west)+(-\pad,\padtop)$);
		\coordinate (#1-br) at ($(#1-2-br)+(\loopsep+\pad,-\pad)$);
		\draw[loopbox] (#1-tl) rectangle (#1-br);
		\node[anchor=south east, inner sep=1.5pt, font=\scriptsize]
			at (#1-br |- #1-tl) {\textit{Repeat until converged}};
	}
	\ifstandalone\else\resizebox{\figwidthfrac\linewidth}{!}{\fi
	\begin{tikzpicture}[
			>=Stealth,
			line width=0.5pt,
			every node/.style={font=\footnotesize},
			box/.style={draw, align=center, minimum width=\boxw,
				inner xsep=4pt, inner ysep=3pt},
			ibox/.style={box, minimum width=\inw},
			start/.style={box, rounded corners=5pt, minimum width=\startw},
			arr/.style={->},
			loopbox/.style={draw=black!60, densely dashed, rounded corners=6pt},
			sublabel/.style={anchor=north, font=\small}
		]
		\def\boxw{4.2cm}
		\def\subw{5.2cm}
		\def\startw{2.4cm}
		\def\gap{0.8cm}
		\def\gapin{0.5cm}
		\def\loopsep{1.15cm}
		\def\pad{0.25cm}
		\def\padtop{0.25cm}
		\def\sw{6.55cm}
		\def\lblgap{0.25cm}
		\def\inw{3.85cm}
		\def\inpad{0.15cm}
		\def\intitle{0.1cm}
		\def\ingapv{0.35cm}
		\def\inloop{1.05cm}
		\begin{scope}[xshift={0*\sw}]
			\node[start] (a-init) at (0,0) {Initial design};
			\node[box, anchor=north] (a-1) at ($(a-init.south)+(0,-\gap)$)
				{Analyze transient response\\\textit{forward-in-time}};
			\node[box, anchor=north] (a-2) at ($(a-1.south)+(0,-\gapin)$)
				{Adjoint sensitivity analysis\\\textit{backward-in-time}};
			\node[box, anchor=north] (a-3) at ($(a-2.south)+(0,-\gapin)$)
				{Method of Moving Asymptotes};
			\draw[arr] (a-init) -- (a-1);
			\draw[arr] (a-1) -- (a-2);
			\draw[arr] (a-2) -- (a-3);
			\draw[arr] (a-3.east) -| ($(a-1.east)+(\loopsep,0)$) -- (a-1.east);
			\node[align=center, inner sep=1.5pt]
				at ($(a-2.east)+(0.5*\loopsep,0)$) {\textit{update}\\\textit{design}};
			\draw[loopbox] ($(a-1.north west)+(-\pad,\padtop)$)
				rectangle ($(a-3.south east)+(\loopsep+\pad,-\pad)$);
			\coordinate (a-tl) at ($(a-1.north west)+(-\pad,\padtop)$);
			\coordinate (a-br) at ($(a-3.south east)+(\loopsep+\pad,-\pad)$);
			\node[anchor=south east, inner sep=1.5pt, font=\scriptsize]
				at (a-br |- a-tl) {\textit{Repeat until converged}};
		\end{scope}
		\begin{scope}[xshift={1*\sw}]
			\node[start] (b-init) at (0,0) {Initial design};
			\node[box, minimum width=\subw, anchor=north] (b-1) at ($(b-init.south)+(0,-\gap)$)
				{Transient analysis\\Direct sensitivity analysis\\\textit{forward-in-time}};
			\draw[arr] (b-init) -- (b-1);
			\wfsubproblem{b}{p:Fesl}
		\end{scope}
		\path let \p1=(a-br), \p2=(b-br) in
			coordinate (labelbase) at (0,{min(\y1,\y2)-\lblgap});
		\coordinate (a-mid) at ($(a-tl)!0.5!(a-br)$);
		\coordinate (b-mid) at ($(b-tl)!0.5!(b-br)$);
		\node[sublabel] at (a-mid |- labelbase) {(a) Adjoint-in-time};
		\node[sublabel] at (b-mid |- labelbase) {(b) FESL};
	\end{tikzpicture}
	\ifstandalone\else}\fi
	\caption{Schematic workflows of (a) the adjoint-in-time approach and (b) the FESL approach. In (b), the sub-problem is solved by inner iterations, each of which evaluates the approximate response, computes its adjoint sensitivity and updates the inner design with the Method of Moving Asymptotes. The approximate response is static, so no time marching is performed within the inner iterations.}
	\label{fig:workflows}
\end{figure}

\section{Direct sensitivity analysis}\label{sec:direct_sensitivity}
The FESL sub-problem formulation requires the sensitivity of the response in order to compute the $\K\prb{\uu_t}$ term in \eqref{eq:fesl}. This term can be computed by direct sensitivity analysis. We obtain the equations to be solved by differentiating the residuals of the response analysis. In contrast to the backward-in-time adjoint procedure, the direct method moves forward in time.

We start by differentiating $\bs{R}_0$, i.e., \eqref{eq:resR0}. This results in
\begin{equation}\label{eq:R0derivative}
	\prb{\bs{R}_0} = \prb{\bs{M}}\udd_0 +\bs{M}\prb{\udd_0} + \prb{\C}\ud_0 + \prb{\K}\uu_0 = \bs{0},
\end{equation}
where it is assumed that the initial displacement and velocity, as well as the external forcing vector, are design-independent. We can rearrange \eqref{eq:R0derivative} to arrive at
\begin{equation}\label{eq:u0_sens}
	\bs{M}\prb{\udd_0} = -\left(\prb{\bs{M}}\udd_0 +\prb{\C}\ud_0 + \prb{\K}\uu_0\right),
\end{equation}
which we can solve for $\prb{\udd_0}$. We now differentiate the residual expressions of the forward march, i.e., $\bs{P}_t$, $\bs{Q}_t$ and $\bs{R}_t$ in \eqref{eq:resP}, \eqref{eq:resQ}, and \eqref{eq:resR}. This results in
\begin{align}
	\prb{\bs{P}_t}
	&= -\prb{\uu_t} + \prb{\uu_{t-1}} + \dt \prb{\ud_{t-1}}
	+ \dt^2 \left[ \left(\frac{1}{2}-\beta\right)\prb{\udd_{t-1}} + \beta \prb{\udd_t} \right]
	= \bs{0} \label{eq:Ptderivative} ,\\
	\prb{\bs{Q}_t}
	&= -\prb{\ud_t} + \prb{\ud_{t-1}} + \dt \left[ \left(1-\gamma\right)\prb{\udd_{t-1}} + \gamma \prb{\udd_t} \right]
	= \bs{0} \label{eq:Qtderivative}, \\
	\prb{\bs{R}_t}
	&= \prb{\Mone} \udd_t + \Mone \prb{\udd_t}
	+ \prb{\Mzero} \udd_{t-1} + \Mzero \prb{\udd_{t-1}} + \prb{\Czero}\ud_{t-1} + \Czero \prb{\ud_{t-1}}
	+ \prb{\K}\uu_{t-1} + \K\prb{\uu_{t-1}}
	= \bs{0} \label{eq:Rtderivative}.
\end{align}
Rearranging \eqref{eq:Ptderivative}, \eqref{eq:Qtderivative}, and \eqref{eq:Rtderivative} results in linear equations for the response derivatives at $t=1\dots \Ntime$. We can now sequentially solve the following equations by marching forward in time to obtain the response sensitivity at all time steps. At each time step we first solve
\begin{equation}\label{eq:dutt}
	\Mone \prb{\udd_t}  = - \prb{\Mone} \udd_t - \prb{\Mzero}\udd_{t-1} - \Mzero \prb{\udd_{t-1}} - \prb{\Czero}\ud_{t-1} - \Czero \prb{\ud_{t-1}} - \prb{\K}\uu_{t-1} -\K\prb{\uu_{t-1}}
\end{equation}
to obtain $\prb{\udd_t}$. After this, we compute $\prb{\ud_t}$ and $\prb{\uu_t}$ by evaluating
\begin{align}
	\prb{\ud_t} &= \prb{\ud_{t-1}} + \dt \left[ \left(1-\gamma\right)\prb{\udd_{t-1}} + \gamma \prb{\udd_t} \right], \label{eq:dsa_nm_v} \\
	\prb{\uu_t} &= \prb{\uu_{t-1}} + \dt \prb{\ud_{t-1}}
	+ \dt^2 \left[ \left(\frac{1}{2}-\beta\right)\prb{\udd_{t-1}} + \beta \prb{\udd_t} \right]. \label{eq:dsa_nm_u}
\end{align}
This process is repeated for every $t=1\dots \Ntime$. Because the left-hand-side matrix in \eqref{eq:dutt} is the effective matrix $\Mone$ of the forward analysis, its factorization can be reused if a direct solver is used. The response sensitivities obtained in this manner are with respect to the projected densities. The sensitivity with respect to the design variables follows from the chain rule \eqref{eq:sens_chain_rule}, i.e., $\pdv{\uu_t}{\rhoo} = \pdv{\uu_t}{\rhoP}\,\pdv{\rhoP}{\rhoo}$.

\subsection{Cost of the direct sensitivity analysis}\label{sec:dsa_cost}
The procedure as described above is prohibitively expensive for two reasons. The first is the number of linear solves. At every time step, the system \eqref{eq:dutt} is solved once for every design variable. This involves solving $\Numelem \times \Ntime$ linear systems of size $\nfree \times \nfree$ (with $\nfree$ denoting the number of free DOFs). The second reason is the memory requirement. The (densely populated) tensor that stores the sensitivity of a response vector $\pdv{\uu_t}{\rhoo}$ is of size $\left[\nfree \times \Numelem \times \Ntime\right]$. In principle, due to the forward-in-time nature of the DSA march it does not have to be stored in memory in its entirety, and only the derivatives of the displacement, velocity and acceleration at the previous time step are necessary. However, in the standard FESL formulation the response derivatives must be stored at each time step for which an equivalent load is computed, resulting in a tensor of size $\left[\nfree \times \Numelem \times N_L\right]$ with $N_L\leq\Ntime$. These challenges motivate the need for an approximate direct sensitivity analysis discussed in Section~\ref{sec:approx_dsa}.

\section{Approximate direct sensitivity analysis}\label{sec:approx_dsa}
The computational and memory cost of the direct analysis scales with the number of sensitivity systems and with the size of each system. We now consider two strategies aimed at reducing the computational and memory cost. The first strategy is ``patch-averaged DSA'' (PADSA). This refers to the concept of computing the response sensitivity equations with respect to groups (patches) of densities. This reduces the \textit{number} of linear systems that must be solved in the direct analysis. The second strategy uses a Galerkin projection to solve the sensitivity equations in a ``coarse-grid subspace'' (CGS). The latter is spanned by the shape functions of a coarser grid of the same domain. For this, the restriction and prolongation operators of multigrid methods \cite{Trottenberg2001Multigrid} are used. This approach reduces the \textit{size} of the linear solves in the direct analysis. Both measures can be applied independently to reduce the cost of the DSA procedure. They are discussed in detail in the following sub-sections.

\subsection{Patch-averaged DSA (PADSA)}\label{sec:padsa}
The DSA procedure of Section~\ref{sec:direct_sensitivity} solves one linear system per element at every time step. With PADSA, we instead compute the average sensitivity of patches (groups) of elements. To this end, we group the elements of the reference mesh into $\Numpatch$ non-overlapping patches $\blockj$, $j = 1 \dots \Numpatch$, each containing $\lvert\blockj\rvert$ elements. For each patch, we sum the DSA equations of its elements, which results in a single equation (per patch) that we can solve for the sum of response sensitivities. This reduces the number of linear systems solved per time step from $\Numelem$ to $\Numpatch$. Dividing the summed sensitivity by the number of elements in the patch gives the average response sensitivity, which is assigned to every element in the patch. This last step is the approximation of PADSA. The approach is described mathematically below.

We start with the derivative of the initial residual, \eqref{eq:R0derivative}. Summing it over all elements in patch $\blockj$ gives
\begin{equation}\label{eq:padsa_R0derivative}
	\sumibj \pri{\bs{R}_0} = \sumibj \left[ \pri{\bs{M}}\udd_0 + \bs{M}\pri{\udd_0} + \pri{\C}\ud_0 + \pri{\K}\uu_0 \right] = \bs{0}.
\end{equation}
We can simplify \eqref{eq:padsa_R0derivative} by factoring out the mass matrix from the sum and rearranging the remaining terms. This results in
\begin{equation}\label{eq:padsa_init}
	\bs{M} \sumibj \pri{\udd_0} = \bs{M} \prp{\udd_0} = -\sumibj \left[ \pri{\bs{M}}\udd_0 + \pri{\C}\ud_0 + \pri{\K}\uu_0 \right].
\end{equation}
Here we use the notation $\sumibj \pri{(\,\cdot\,)} \equiv \prp{(\,\cdot\,)} $ for the \emph{patch sensitivity} vector. The right-hand side of \eqref{eq:padsa_init} is obtained by multiplying the response vectors by the derivatives of the system matrices, and assembling the result. After solving for $\prp{\udd_0}$, we continue forward in time. Summing the derivatives of the residuals \eqref{eq:Ptderivative}, \eqref{eq:Qtderivative}, and \eqref{eq:Rtderivative} at $t=1\dots\Ntime$ and rearranging the results gives
\begin{align}
	\Mone \prp{\udd_t} &= -\sumibj \left[ \pri{\Mone}\udd_t + \pri{\Mzero}\udd_{t-1} + \pri{\Czero}\ud_{t-1} + \pri{\K}\uu_{t-1} \right]  - \Mzero \prp{\udd_{t-1}} - \Czero \prp{\ud_{t-1}} - \K \prp{\uu_{t-1}}, \label{eq:padsa_recurrence} \\
	\prp{\ud_t} &= \prp{\ud_{t-1}} + \dt \left[ \left(1-\gamma\right)\prp{\udd_{t-1}} + \gamma \prp{\udd_t} \right], \label{eq:dsa_nm_v_padsa} \\
	\prp{\uu_t} &= \prp{\uu_{t-1}} + \dt \prp{\ud_{t-1}}
	+ \dt^2 \left[ \left(\frac{1}{2}-\beta\right)\prp{\udd_{t-1}} + \beta \prp{\udd_t} \right]. \label{eq:dsa_nm_u_padsa}
\end{align}
At each time step, we first solve \eqref{eq:padsa_recurrence} for $\prp{\udd_t}$, and then evaluate \eqref{eq:dsa_nm_v_padsa} and \eqref{eq:dsa_nm_u_padsa} for $\prp{\ud_t}$ and $\prp{\uu_t}$, respectively. If PADSA marches forward in time alongside the response analysis, the response vectors in \eqref{eq:padsa_recurrence} are available in memory at every time step and the response history does not need to be stored.

Because the residual derivatives are linear in the response sensitivities, no approximation has been made so far: the patch sensitivity vectors obtained from \eqref{eq:padsa_recurrence}--\eqref{eq:dsa_nm_u_padsa} are exactly the summed sensitivity vectors of all elements in each patch. The approximation of PADSA lies in the assumption that each element equally contributes to this sum. Under this assumption, the sensitivity of each element is obtained by dividing the patch sensitivity by the number of elements in the patch,\footnote{If passive elements with a fixed density are present in a patch, they are left out of the equations that are summed per patch, and they are not counted in $\lvert\blockj\rvert$.}
\begin{equation}\label{eq:patch_distribute}
	\pri{\uu_t} \approx \frac{1}{\lvert\blockj\rvert}\prp{\uu_t}, \qquad i \in \blockj .
\end{equation}
The approximation of \eqref{eq:patch_distribute} is accurate when the (signed) element sensitivities within a patch are similar. Its accuracy therefore depends on the uniformity of the sensitivity field within a patch. The error grows with patch size and concentrates where the sensitivity field has fine spatial structure, such as near concentrated loads or solid/void interfaces. The element-wise sensitivities obtained from \eqref{eq:patch_distribute} are with respect to the projected densities, and the chain rule (cf.~\eqref{eq:sens_chain_rule}) must be applied to obtain the sensitivities with respect to the design variables. Therefore, although \eqref{eq:patch_distribute} assigns the same sensitivity to all elements in a patch, the sensitivities with respect to the design variables can still differ.

In principle, the shape and size of the patches can be arbitrary. As a starting point, we choose to group elements in a recursive manner by combining squares of $2\times2$ elements, over $L_p$ levels. For $L_p=1, 2,3$ this results in  patches sized $2\times2$, $4\times4$ and $8\times8$, respectively. This approach results in $\lvert\blockj\rvert=4^{L_p}$ elements per patch in 2-D, and $\Numpatch=\Numelem/\lvert\blockj\rvert$. A geometric requirement is that the mesh dimensions are exactly divisible by $2^{L_p}$. We refer to this as the ``fixed-size patching'' approach. As an alternative, we also consider adapting the size of patches to the structural layout. This involves setting a coarsest level $L_p^{\max}$ and a finest level $L_p^{\min}$. Starting from patches of the largest level $L_p^{\max}$, a patch is split into four smaller patches of the next lower level if the range of projected densities within it exceeds a tolerance of 0.5. This is repeated until either the tolerance is met or level $L_p^{\min}$ is reached. We denote an adaptive layout by its coarsest and finest level in descending order, e.g., $L_p\in\{3,1\}$ for $L_p^{\max}=3$ and $L_p^{\min}=1$. This ``adaptive patching'' approach results in smaller patches at material interfaces, where the sensitivity field typically has fine spatial structure.

\begin{figure}
	\centering
	\input{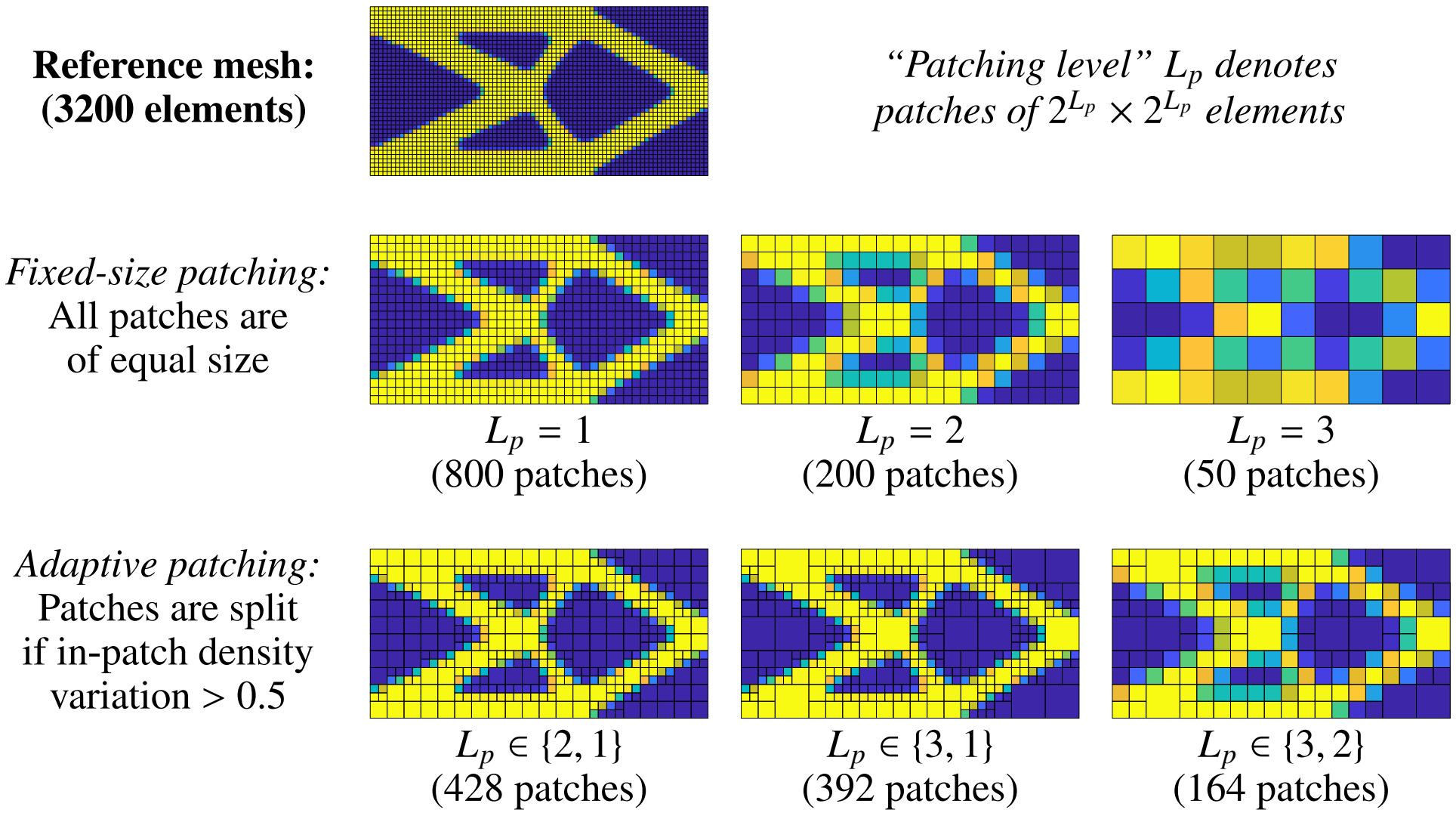}
	\caption{Visualization of how a 2-D reference mesh (top-left) of $\Numelem$ elements can be grouped into $\Numpatch$ patches. The patched layouts are colored based on the mean density per patch (yellow: solid, blue: void).}
	\label{fig:padsapatches}
\end{figure}

An illustration of both patching strategies is included in Figure~\ref{fig:padsapatches}, considering different values for $L_p$. The aforementioned patching procedures also work in 3-D, by using cubic patches instead of squares. For example, for $L_p=1$ we obtain patches of $2\times2\times2$ elements in 3-D, with the number of elements being $8^{L_p}$ per patch.

\subsection{Coarse-grid subspace (CGS)}\label{sec:cgs}
The second approximation reduces the size of the sensitivity equations. Although PADSA reduces the number of linear solves, each solve of \eqref{eq:padsa_recurrence} still involves a system of size $\nfree \times \nfree$, where $\nfree$ denotes the number of free DOFs in the reference mesh. To reduce the system size, we project the sensitivity equations onto a coarse-grid subspace with $\ncoarse \ll \nfree$ DOFs. The coarse grid is a mesh of the same domain with larger elements. The projection from the reference (fine) mesh onto the coarse grid is carried out by Galerkin projection, with the prolongation operators often used in geometric multigrid methods \cite{Trottenberg2001Multigrid}.

In the literature, it is more common to project the response equations (instead of the sensitivity equations) onto a lower-dimensional subspace. This is done in many ROM approaches, which use different bases for the Galerkin projection. Examples of these bases include free vibration modes \cite{Zhao2016, Hooijkamp2018}, second-order Krylov vectors \cite{BaiSu2005, Long2021, Kristiansen2022}, and snapshots of the response \cite{Xiao2024}. Here, we project the sensitivity equations only, as the goal is to reduce the cost of the DSA required for FESL. Unlike the bases typical for ROM approaches, the prolongation operators used here are design-independent, and only have to be assembled once. Additionally, for large-scale TO problems it is common to use multigrid preconditioned conjugate gradient (MGCG) solvers \cite{Amir2014mgcg}, which use the same operators.

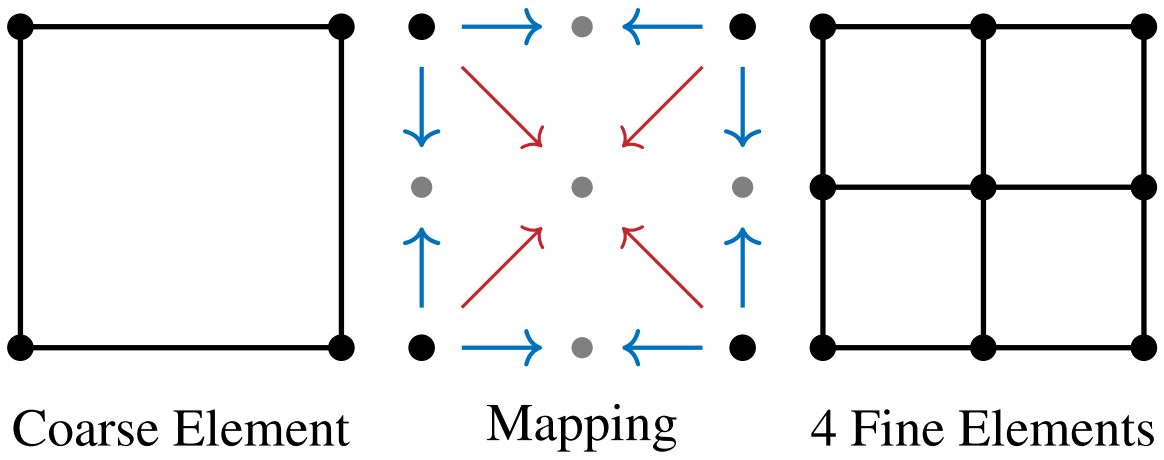
\begin{figure}
	\centering
			\ifstandalone
			\def\figwidthfrac{1.0}
			\def\figscale{1.0}
		\else
			\def\figwidthfrac{0.5}
			\pgfmathsetmacro{\figscale}{\figwidthfrac*\linewidth/442.5pt}
		\fi

		\pgfmathsetmacro{\dotsizeA}{max(4.0, 10*\figwidthfrac)}
		\pgfmathsetmacro{\dotsizeB}{max(3.2, 8*\figwidthfrac)}
		\pgfmathsetmacro{\labely}{-0.5/\figwidthfrac}

		\tikzset{
			mydot/.style={
				circle,
				fill=#1,
				minimum size=\dotsizeA pt,
				inner sep=0pt
			},
			mydot/.default=black
		}

		\tikzset{
			mydot2/.style={
				circle,
				fill=#1,
				minimum size=\dotsizeB pt,
				inner sep=0pt
			},
			mydot2/.default=gray
		}

		\definecolor{myred}{HTML}{c1272d}
		\definecolor{myblue}{HTML}{0071bc}

		\pgfmathsetmacro{\ttt}{max(1.0, 2*\figwidthfrac)}
		\pgfmathsetmacro{\arrowthickness}{max(0.6, 1*\figwidthfrac)}
		\newcommand{\arrowcolor}{myred}
		\pgfmathsetmacro{\arrowthicknessTWO}{max(0.8, 1.5*\figwidthfrac)}
		\newcommand{\arrowcolorTWO}{myblue}

		\begin{tikzpicture}[scale=\figscale]
				\node [] (0) at (2, \labely) {Coarse Element};
				\node [] (5) at (7, \labely) {Mapping};
				\node [mydot] (6) at (5, 0) {};
				\node [mydot] (7) at (9, 0) {};
				\node [mydot] (8) at (5, 4) {};
				\node [mydot] (9) at (9, 4) {};
				\node [] (10) at (12, \labely) {4 Fine Elements};
				\node [mydot] (11) at (10, 0) {};
				\node [mydot] (12) at (14, 0) {};
				\node [mydot] (13) at (10, 4) {};
				\node [mydot] (14) at (14, 4) {};
				\node [mydot2] (17) at (9, 2) {};
				\node [mydot2] (19) at (7, 0) {};
				\node [mydot] (20) at (12, 0) {};
				\node [mydot] (21) at (10, 2) {};
				\node [mydot] (22) at (12, 2) {};
				\node [mydot] (23) at (12, 4) {};
				\node [mydot] (24) at (14, 2) {};
				\node [] (25) at (5.5, 3.5) {};
				\node [] (26) at (6.5, 1.5) {};
				\node [] (27) at (5, 0.5) {};
				\node [] (28) at (5, 1.5) {};
				\node [] (29) at (5.5, 0) {};
				\node [] (30) at (6.5, 0) {};
				\node [] (31) at (7.5, 0) {};
				\node [] (32) at (9, 1.5) {};
				\node [] (33) at (9, 0.5) {};
				\node [] (34) at (8.5, 3.5) {};
				\node [] (36) at (7.5, 2.5) {};
				\node [] (38) at (5.5, 0.5) {};
				\node [] (39) at (6.5, 2.5) {};
				\node [] (40) at (7.5, 1.5) {};
				\node [] (41) at (8.5, 0.5) {};
				\node [] (42) at (8.5, 0) {};
				\node [] (43) at (9, 3.5) {};
				\node [] (44) at (8.5, 4) {};
				\node [] (45) at (7.5, 4) {};
				\node [] (46) at (9, 2.5) {};
				\node [] (47) at (5.5, 4) {};
				\node [] (48) at (6.5, 4) {};
				\node [] (49) at (5, 3.5) {};
				\node [mydot2] (50) at (5, 2) {};
				\node [] (51) at (5, 2.5) {};
				\node [mydot2] (52) at (7, 2) {};
				\node [mydot2] (53) at (7, 4) {};
				\node [mydot] (54) at (0, 4) {};
				\node [mydot] (55) at (4, 4) {};
				\node [mydot] (56) at (4, 0) {};
				\node [mydot] (57) at (0, 0) {};
				\draw [line width = \ttt pt] (11.center) to (12.center);
				\draw [line width = \ttt pt](12.center) to (14.center);
				\draw [line width = \ttt pt](14.center) to (13.center);
				\draw [line width = \ttt pt](13.center) to (11.center);
				\draw [line width = \ttt pt](21.center) to (22.center);
				\draw [line width = \ttt pt](22.center) to (20.center);
				\draw [line width = \ttt pt](22.center) to (24.center);
				\draw [line width = \ttt pt](22.center) to (23.center);
				\draw [line width = \arrowthickness pt, \arrowcolor, ->](25.center) to (39.center);
				\draw [line width = \arrowthicknessTWO pt, \arrowcolorTWO, ->](29.center) to (30.center);
				\draw [line width = \arrowthickness pt, \arrowcolor, ->](38.center) to (26.center);
				\draw [line width = \arrowthicknessTWO pt, \arrowcolorTWO, ->](42.center) to (31.center);
				\draw [line width = \arrowthickness pt, \arrowcolor, ->](41.center) to (40.center);
				\draw [line width = \arrowthicknessTWO pt, \arrowcolorTWO, ->] (33.center) to (32.center);
				\draw [line width = \arrowthickness pt, \arrowcolor, ->](34.center) to (36.center);
				\draw [line width = \arrowthicknessTWO pt, \arrowcolorTWO, ->](49.center) to (51.center);
				\draw [line width = \arrowthicknessTWO pt, \arrowcolorTWO, ->] (47.center) to (48.center);
				\draw [line width = \arrowthicknessTWO pt, \arrowcolorTWO, ->] (44.center) to (45.center);
				\draw [line width = \arrowthicknessTWO pt, \arrowcolorTWO, ->](43.center) to (46.center);
				\draw [line width = \arrowthicknessTWO pt, \arrowcolorTWO, ->](27.center) to (28.center);
				\draw [line width = \ttt pt](57.center) to (56.center);
				\draw [line width = \ttt pt](56.center) to (55.center);
				\draw [line width = \ttt pt](55.center) to (54.center);
				\draw [line width = \ttt pt](54.center) to (57.center);
		\end{tikzpicture}
	\vspace{0.05cm}
	\caption{Illustration of the mapping procedure from a single coarse element to a $2\times 2$ grid of fine elements. The \textcolor{myblue}{blue arrows} are associated with a weight of 0.5. The \textcolor{myred}{red arrows} are associated with a weight of 0.25.}
	\label{fig:Pp}
\end{figure}

The coarse grid is obtained from the reference mesh by recursively merging $2\times2$ elements ($2\times2\times2$ in 3-D) into larger elements, over $L_c$ levels. For $L_c=1,2,3$, this results in $2\times2$, $4\times4$ or $8\times8$ fine-grid elements being merged into a single coarse element (in 2-D). This requires the mesh dimensions to be divisible by $2^{L_c}$. The prolongation operator $\Pp \in \mathbb{R}^{\nfree \times \ncoarse}$ interpolates nodal values from the coarse grid to the fine grid. It is assembled from the bilinear (2-D) or trilinear (3-D) shape functions of the coarse elements, evaluated at the nodes of the reference mesh. Figure~\ref{fig:Pp} illustrates this mapping from a single coarse element to four fine elements. The columns of $\Pp$ span the subspace onto which the sensitivity equations are projected, and its transpose $\Pp^\intercal \in \mathbb{R}^{\ncoarse \times \nfree}$ restricts quantities from the fine grid to the coarse grid.

The assumption underlying the CGS approximation is that the response sensitivities can be represented well in the subspace of the coarse grid. Mathematically, this is expressed as
\begin{equation}\label{eq:cgs_prolong}
	\prb{\udd_t} \approx \Pp\, \prb{\udd_t^c} \ , \quad \prb{\ud_t} \approx \Pp\, \prb{\ud_t^c} \ , \quad \prb{\uu_t} \approx \Pp\, \prb{\uu_t^c},
\end{equation}
where the superscript $c$ denotes a quantity with nodal values on the coarse grid. We now derive the coarse-grid sensitivity equations, starting with the derivative of the initial residual \eqref{eq:R0derivative}. Substituting \eqref{eq:cgs_prolong} into this equation and pre-multiplying the result with $\Pp^\intercal$ gives the Galerkin projection
\begin{equation}\label{eq:cgs_R0derivative}
 \Pp^\intercal \left[ \prb{\M}\udd_0 + \M \Pp \prb{\udd_0^c} + \prb{\C}\ud_0 + \prb{\K}\uu_0 \right] = \bs{0}.
\end{equation}
Rearranging \eqref{eq:cgs_R0derivative} gives
\begin{equation}\label{eq:cgs_init}
	\Mc\,\prb{\udd^c_0} = -\Pp^\intercal\!\left(\prb{\M}\udd_0 + \prb{\C}\ud_0 + \prb{\K}\uu_0\right),
\end{equation}
where $\Mc = \Pp^\intercal \M \Pp$ is the coarse-grid mass matrix. After solving for $\prb{\udd^c_0}$, we continue forward in time. Substituting \eqref{eq:cgs_prolong} into the derivatives of the residuals \eqref{eq:Ptderivative}, \eqref{eq:Qtderivative}, and \eqref{eq:Rtderivative} at $t=1\dots\Ntime$, pre-multiplying the results with $\Pp^\intercal$, and rearranging gives
\begin{align}
	\Monec \prb{\udd_t^c} &= -\Pp^\intercal \left[ \prb{\Mone}\udd_t + \prb{\Mzero}\udd_{t-1} + \prb{\Czero}\ud_{t-1} + \prb{\K}\uu_{t-1} \right] - \Mzeroc \prb{\udd_{t-1}^c} - \Czeroc \prb{\ud_{t-1}^c} - \Kc \prb{\uu_{t-1}^c}, \label{eq:cgs} \\
	\prb{\ud_t^c} &= \prb{\ud_{t-1}^c} + \dt \left[ \left(1-\gamma\right)\prb{\udd_{t-1}^c} + \gamma \prb{\udd_t^c} \right], \label{eq:dsa_nm_v_cgs} \\
	\prb{\uu_t^c} &= \prb{\uu_{t-1}^c} + \dt \prb{\ud_{t-1}^c}
	+ \dt^2 \left[ \left(\frac{1}{2}-\beta\right)\prb{\udd_{t-1}^c} + \beta \prb{\udd_t^c} \right], \label{eq:dsa_nm_u_cgs}
\end{align}
where the coarse-grid matrices $\Monec$, $\Mzeroc$, $\Czeroc$, and $\Kc$ are defined in the same way as $\Mc$, i.e., $\bs{A}^c = \Pp^\intercal \bs{A} \Pp$. Note that in \eqref{eq:dsa_nm_v_cgs} and \eqref{eq:dsa_nm_u_cgs} the pre-multiplication with $\Pp^\intercal$ results in $\Pp^\intercal\Pp$, which cancels out as it is invertible.

As in DSA and PADSA, we first solve \eqref{eq:cgs} for $\prb{\udd_t^c}$ at each time step, and then evaluate \eqref{eq:dsa_nm_v_cgs} and \eqref{eq:dsa_nm_u_cgs} for $\prb{\ud_t^c}$ and $\prb{\uu_t^c}$. The first term on the right-hand side of \eqref{eq:cgs} contains the response vectors. It is computed on the reference mesh and then restricted to the coarse grid. The remaining terms contain only the coarse-grid sensitivities of the previous time step. If CGS marches forward in time alongside the response analysis, the response vectors in \eqref{eq:cgs} are available in memory at every time step and the response history does not need to be stored.

The fine-grid response sensitivities are approximated by mapping the result from the coarse grid back to the reference mesh via \eqref{eq:cgs_prolong}. These approximate sensitivities lie in the span of $\Pp$, and any part of the exact sensitivity field outside this subspace is lost. Additionally, this error is carried forward in time, as every solve of \eqref{eq:cgs} relies on coarse-grid sensitivities at $t-1$.

The computational saving of CGS is that each solve of \eqref{eq:cgs} involves $\ncoarse$ instead of $\nfree$ unknowns. Another benefit is in terms of memory, as the response sensitivities can be stored on the coarse grid and prolongated only when they are needed in the FESL sub-problem. Finally, TO problems of larger scale typically require an iterative solver for the response analysis. With CGS, the size of the sensitivity system can become small enough such that a direct solver can be used. In that case, $\Monec$ is factorized once per design iteration, and the factorization is reused at every time step.

When CGS and PADSA are combined, $\prb{(\,\cdot\,)}$ in \eqref{eq:cgs_init}--\eqref{eq:dsa_nm_u_cgs} is replaced by the patch sensitivity $\prp{(\,\cdot\,)}$ of Section~\ref{sec:padsa}. The first term on the right-hand side of \eqref{eq:cgs_init} and \eqref{eq:cgs} is then summed over the elements of each patch before it is restricted by $\Pp^\intercal$. As a result, $\Numpatch$ systems of size $\ncoarse \times \ncoarse$ are solved at each time step.

\subsection{Effect of PADSA and CGS on the sensitivity field}\label{sec:sens_study}
In the previous sections we introduced PADSA (Section~\ref{sec:padsa}) to reduce the number of sensitivity equations, and CGS (Section~\ref{sec:cgs}) to reduce the size of each system solve. We emphasize that the two measures can be applied independently, by choosing different values for $L_p$ and $L_c$.

To study the individual and combined effect of both approximations, we now consider a small-scale problem in which we first compute the objective sensitivity vector using the adjoint method. We then reconstruct the same vector from the response sensitivities, which we compute via DSA with varying levels of PADSA and CGS. For $L_p=L_c=0$, the full DSA procedure is carried out, which recovers the adjoint sensitivity exactly. As objective, we consider the mean strain energy \eqref{eq:mse}. Its direct differentiation with respect to $\bar{\rho}_e$ results in
\begin{equation}\label{eq:mse_direct_sens}
    \prb{g_0^{\text{MSE}}} = \frac{1}{N_T} \sum_{t=1}^{N_T} \left[ \frac{1}{2} \uu_t^\intercal \prb{\K}\uu_t + \uu_t^\intercal\K \prb{\uu_t} \right].
\end{equation}
This objective was specifically chosen because it has positive and negative sensitivities: adding material to a structure under load reduces $\uu_t$ but increases $\K$.

The test problem is a coarser version of the cantilever of the first example in Section~\ref{sec:examples}, which is clamped at one end and loaded at its free end by a half-sine pulse (see Figure~\ref{fig:domain1}). The material properties are those of steel, listed in Section~\ref{sec:example1}, and 100 time steps ($\Delta t = 0.1$\,ms) are used for the time-history analysis. The domain is discretized with $80\times40$ elements, such that the reference mesh corresponds to the one displayed in the top row of Figure~\ref{fig:padsapatches}. This gives an element size of $h=0.1$\,m, against $h=0.025$\,m in the first example, and the filter radius is $r_f=0.3$\,m instead of $0.25$\,m.

\begin{figure}[]
	\centering
	\makebox[\linewidth][c]{\input{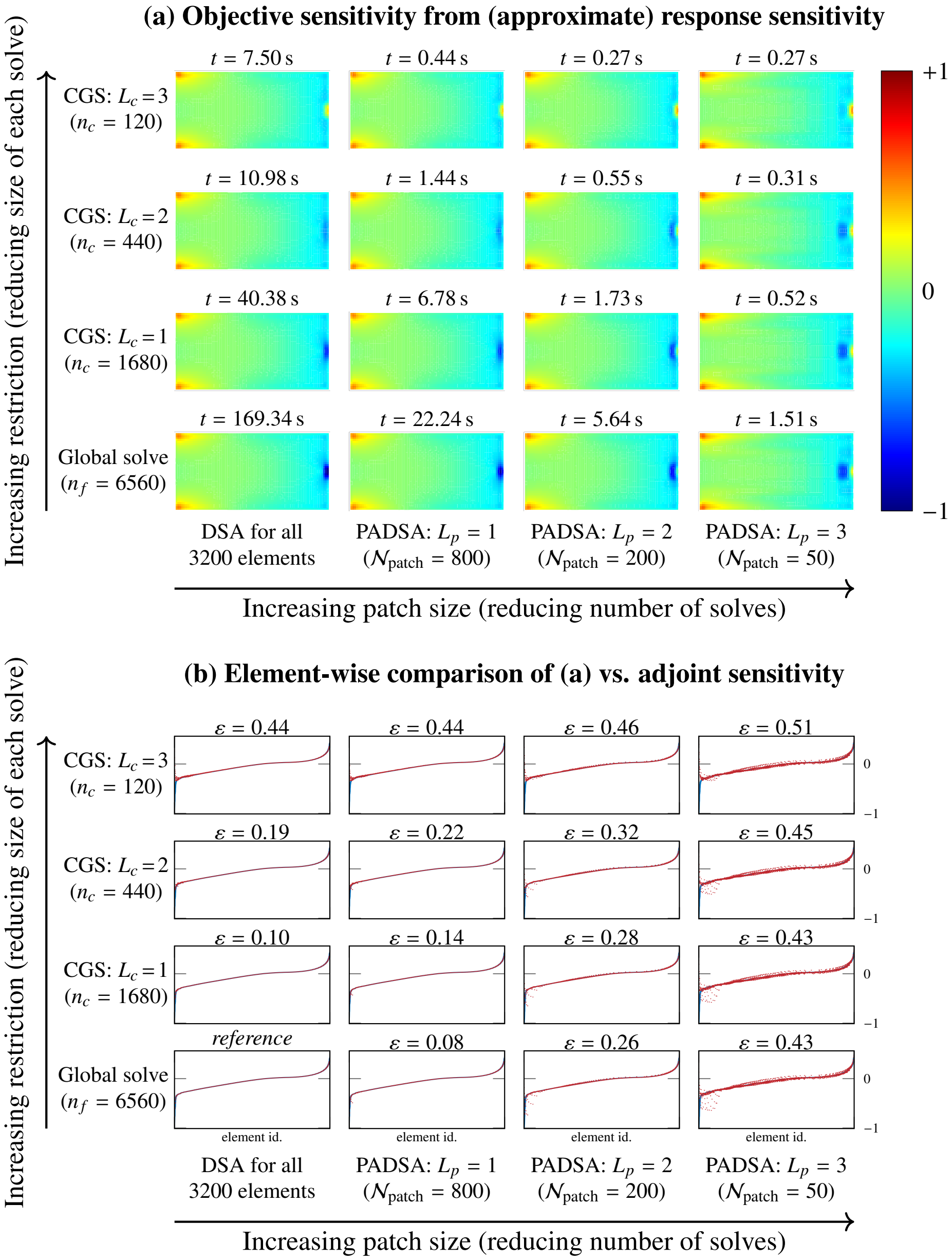}}
	\caption{Visualization of the mean strain energy sensitivity \eqref{eq:mse_direct_sens}, when $\prb{\uu_t}$ is computed with varying levels of approximation. Here, we use a homogeneous density layout of $\rho_e=0.5$ (perturbed randomly by at most $10^{-3}$), as well as $q=1$ and $\beta_p=1$. The top schematic (a) compares the element-wise sensitivities by heat maps, with the plot titles showing the total computation time. The sensitivities are normalized by the largest magnitude of the adjoint sensitivity, and the color scale is clipped at $[-1,1]$. The bottom schematic (b) plots the adjoint sensitivity vector of the objective as a \textcolor{myblue}{blue} continuous line, ordered from negative to positive. The sensitivity field of (a) is scattered as \textcolor{myred}{red} dots for each corresponding element in (b). The title of each plot in (b) shows the normalized error \eqref{eq:sens_error}.}
	\label{fig:padsa_cgs_homogeneous}
\end{figure}

We consider three cases, which differ in their density layout and patching strategy:
\begin{itemize}
	\item Figure~\ref{fig:padsa_cgs_homogeneous} shows the result for a homogeneous\footnote{In our implementation we perturbed this layout by at most $10^{-3}$. An exactly homogeneous layout results in a different sparsity pattern compared to a non-homogeneous layout and can lead to different solve times.} density layout with $\rho_e=0.5$, and patches of equal size. Here, we set the RAMP penalty $q=1$ and the projection slope $\beta_p=1$. The patched layouts correspond to those in the second row of Figure~\ref{fig:padsapatches}, although the underlying density field is homogeneous in this case.

	\item Figure~\ref{fig:padsa_cgs_design} shows the result when a black-and-white design (as obtained at the end of an optimization run) is used for the density vector. Here, we set the RAMP penalty $q=3$ and the projection slope $\beta_p=8$. Again, patches of equal size are used, such that the reference design and patched layouts correspond to the topmost and center rows of Figure~\ref{fig:padsapatches}, respectively.

	\item Figure~\ref{fig:padsa_cgs_design_adaptive} uses the same design and settings as Figure~\ref{fig:padsa_cgs_design}, but with the adaptive patching approach. Here, the patched layouts are identical to those in the bottom row of Figure~\ref{fig:padsapatches}.
\end{itemize}
To quantify the accuracy of each approximation, we use the normalized error
\begin{equation}\label{eq:sens_error}
	\varepsilon = \frac{\lVert \tilde{\bs{s}} - \bs{s} \rVert_2}{\lVert \bs{s} \rVert_2} ,
\end{equation}
where $\bs{s}$ is the adjoint sensitivity of the objective with respect to the design variables, and $\tilde{\bs{s}}$ the sensitivity reconstructed from the approximate response sensitivities. An exact reconstruction gives $\varepsilon=0$, and $\varepsilon=1$ means that the error is as large as the sensitivity itself. For comparison purposes all sensitivities shown in Figures~\ref{fig:padsa_cgs_homogeneous}--\ref{fig:padsa_cgs_design_adaptive} are divided by the largest magnitude of the respective adjoint sensitivity, $\max_e \lvert s_e \rvert$. The heat maps in all three figures share the color scale $[-1,1]$, with zero at its center. The approximated values beyond $\pm 1$ are shown in the end colors of the scale.

In all three cases, the exact DSA procedure takes around 180 seconds of runtime. When using CGS without PADSA, this is reduced consistently to around 40, 10, and 8 seconds for $L_c=1,2,3$ (roughly $4.5\times$, $18\times$ and $22\times$). This corresponds to the first column of all three figures. In this case, the sensitivity equations for all 3200 elements are still solved---but with increasingly smaller system matrices. When PADSA is used without CGS, the computation time is roughly proportional to the number of patches, and drops to around 22, 6 and 1.6 seconds for $L_p=1,2,3$ (800, 200 and 50 patches). In this case, the sensitivity equations are solved using the fine-mesh system matrices, but the number of solves is reduced. When PADSA and CGS are combined, we observe a more significant reduction in the overall computation time. In all cases, this is at the cost of an error in the sensitivity field, which grows with increasing $L_p$ and $L_c$. We note that the computation times reported here are the average of three back-to-back runs, and that absolute times depend on the implementation and the hardware.

A factor of interest is the relation between the filter diameter and the patch size of PADSA. In all three cases, we used $r_f=0.3$\,m, i.e., a filter diameter of $2r_f=0.6$\,m. The element length is $0.1$\,m, so the columns with $L_p=3$ have patches of side $0.8$\,m that are larger than the filter diameter. The effect on the sensitivity field is especially apparent in Figure~\ref{fig:padsa_cgs_homogeneous}, as all elements share the same density. There, all elements in each patch are assigned the same sensitivity with respect to the projected density from PADSA. Since all elements also share the same projection derivative due to the homogeneous density, the application of the chain rule results in the same sensitivity for elements in the center of patches. This is demonstrated by the square-like formations in the rightmost column of Figure~\ref{fig:padsa_cgs_homogeneous}. However, we observe that even for designs that are nearly black-and-white---i.e., Figures~\ref{fig:padsa_cgs_design} and~\ref{fig:padsa_cgs_design_adaptive}---the obtained sensitivity field still shows the main features of the adjoint ground truth.
\begin{figure}[]
	\centering
	\makebox[\linewidth][c]{\input{figures/padsa_mse_run.tex}}
	\caption{Visualization of the mean strain energy sensitivity \eqref{eq:mse_direct_sens}, when $\prb{\uu_t}$ is computed with varying levels of approximation. Here, we use a black-and-white density layout, as well as $q=3$ and $\beta_p=8$. The top schematic (a) compares the element-wise sensitivities by heat maps, with the plot titles showing the total computation time. The sensitivities are normalized by the largest magnitude of the adjoint sensitivity, and the color scale is clipped at $[-1,1]$. The bottom schematic (b) plots the adjoint sensitivity vector of the objective as a \textcolor{myblue}{blue} continuous line, ordered from negative to positive. The sensitivity field of (a) is scattered as \textcolor{myred}{red} dots for each corresponding element in (b). The title of each plot in (b) shows the normalized error \eqref{eq:sens_error}.}
	\label{fig:padsa_cgs_design}
\end{figure}
\begin{figure}[]
	\centering
	\makebox[\linewidth][c]{\input{figures/padsa_mse_run_adaptive.tex}}
	\caption{Visualization of the mean strain energy sensitivity \eqref{eq:mse_direct_sens}, when $\prb{\uu_t}$ is computed with varying levels of approximation. Here, we use a black-and-white density layout, as well as $q=3$ and $\beta_p=8$. In addition to this, the adaptive patching strategy of Figure~\ref{fig:padsapatches} is used. The top schematic (a) compares the element-wise sensitivities by heat maps, with the plot titles showing the total computation time. The sensitivities are normalized by the largest magnitude of the adjoint sensitivity, and the color scale is clipped at $[-1,1]$. The bottom schematic (b) plots the adjoint sensitivity vector of the objective as a \textcolor{myblue}{blue} continuous line, ordered from negative to positive. The sensitivity field of (a) is scattered as \textcolor{myred}{red} dots for each corresponding element in (b). The title of each plot in (b) shows the normalized error \eqref{eq:sens_error}.}
	\label{fig:padsa_cgs_design_adaptive}
\end{figure}

\subsection{Using PADSA and CGS for FESL}\label{sec:fesl_approx}
In Section~\ref{sec:sens_study}, the approximate response sensitivities were used to reconstruct the objective sensitivity. This was done only to compare PADSA and CGS with the adjoint result. In the FESL method, the objective sensitivity is never computed from the approximate response sensitivities---they only enter the first-order term of the equivalent loads \eqref{eq:fesl}. Since PADSA and CGS approximate the response sensitivity with respect to the projected densities, the chain rule \eqref{eq:sens_chain_rule} is applied explicitly, and the equivalent load at time step $\tau$ reads
\begin{equation}\label{eq:fesl_PADSA}
	\bs{f}^{FESL}_\tau(\rhoin) = \bs{K}\left(\rhok \right) \uu_\tau + \bigg[\pdv{\K(\rhok)}{\rhoP}\uu_\tau+ \K(\rhok)
	\!\!\!\!\!\!\!
	 \underbrace{\pdv{\uu_\tau}{\rhoP}}_{
			\textit{approximated}
	}
	\!\!\!\!\!\!\!
	  \bigg]\left(\Delta\rhoP\right)
	, \qquad \text{with  } \Delta\rhoP = \pdv{\rhoP}{\rhoo}\left(\rhoin -\rhok\right).
\end{equation}
Only the marked term of \eqref{eq:fesl_PADSA} is approximated. The response sensitivities are computed during the forward transient analysis, and are stored only at the $N_L$ time steps at which the equivalent loads are computed. By \eqref{eq:patch_distribute}, all elements of a patch share the same sensitivity with respect to the projected density. The product of the sensitivity and the design change therefore needs only the mean of $\Delta\rhoP$ over each patch. In our implementation, each patch sensitivity is multiplied by this mean on the coarse grid, and the sum over the patches is prolongated to the reference mesh with $\Pp$. The full sensitivity tensor of size $\left[\nfree \times \Numelem \times N_L\right]$ is thus never assembled. Instead, the response sensitivities are stored as an array of size $\left[\ncoarse \times \Numpatch \times N_L\right]$, with $\ncoarse \ll \nfree$ and $\Numpatch \ll \Numelem$.

Within a sub-problem, the equivalent loads are fixed functions of $\rhoin$, and \eqref{eq:fesl_sub_sens} gives the exact gradient of each sub-problem function. PADSA and CGS therefore do not approximate the sensitivities that are passed to the optimizer within the sub-problem. Instead, they approximate the sub-problem itself through the implicit term $\K(\rhok)\,\pdv{\uu_\tau}{\rhoP}$ in the equivalent loads---while the explicit term $\pdv{\K(\rhok)}{\rhoP}\uu_\tau$ remains exact. The zeroth-order term of \eqref{eq:fesl_PADSA} is not approximated, so the equivalent loads still reproduce the transient response at $\rhok$. However, the first-order consistency of \eqref{eq:fesl_proof} no longer holds exactly: the gradients of the sub-problem functions at $\rhok$ differ from those of \eqref{p:reference}. Nevertheless, in the numerical examples of Section~\ref{sec:examples}, the sequence of sub-problems leads to final designs that are similar in layout to those obtained with the adjoint-in-time approach, and have similar objective values.

\section{Numerical examples}\label{sec:examples}
In this section we study several dynamic optimization problems. The problem to be solved is formulated in \eqref{p:reference}. We use two approaches to solve this problem:

\begin{itemize}
	\item The adjoint-in-time approach solves \eqref{p:reference} directly by computing the adjoint sensitivity of the objective. The sensitivity is computed adjoint-in-time (i.e., without checkpointing or other cost-reduction methods) and then passed to the MMA optimizer, which updates the design.

	\item The FESL approach uses the formulation proposed in this work, which solves \eqref{p:reference} indirectly by sequentially solving \eqref{p:Fesl}. For this approach the approximate DSA procedure (using PADSA and CGS) as outlined in Section~\ref{sec:approx_dsa} is used to compute the response sensitivity.
\end{itemize}
The workflow of each approach is described in Figure~\ref{fig:workflows}. The numerical implementation shared by all examples is summarized in Section~\ref{sec:comp_con}. It is followed by three 2-D examples in Sections~\ref{sec:example1}, \ref{sec:example2} and \ref{sec:example4}, and a 3-D example in Section~\ref{sec:3dex1}. Further details of the implementation can be found in Appendix~\ref{app:implementation}.

\subsection{Numerical implementation}\label{sec:comp_con}
The initial design in all simulations is a homogeneous density field, with every design density equal to $V_f$. The robust formulation of Wang et al.~\cite{WangLazarovSigmund2011} is used, with the volume constraint imposed as described in Section~\ref{sec:robust} and Appendix~\ref{app:implementation}. Both approaches change each design variable by at most 0.1 per design update. In the adjoint-in-time approach this is the external move limit of MMA, and in FESL the bounds $\rhoin_{\text{min}}$ and $\rhoin_{\text{max}}$ of the inner problem are set 0.1 below and above the incumbent design $\rhok$.

A continuation scheme is applied to the RAMP penalization parameter $q$ and the projection slope $\beta_p$, starting from $q=0$ and $\beta_p=1$. Both approaches reach $q=3$ but end at different projection slopes. The adjoint-in-time approach ends at $\beta_p=32$ and FESL at $\beta_p=8$. This is further discussed in Section~\ref{sec:discussion}. For a fair comparison and a near black-and-white result, the intermediate realization of every final design is evaluated at $q=3$ and $\beta_p=64$. The reported objective values are scaled by a constant factor such that the initial design's objective equals 10 at $q=0$ and $\beta_p=1$. The adjoint-in-time approach may advance to the next level of the continuation scheme if the maximum absolute design update is below $10^{-3}$ (after at least three iterations at the current level). This criterion was never met. The FESL sub-problems are solved with MMA, with an inner iteration limit of 30. Two early stopping criteria were added to the sub-problems: a sub-problem stops if the maximum absolute design update is below $10^{-3}$ or if the relative change of the sub-problem objective is below $10^{-5}$.

The transient equations are integrated with the HHT-$\alpha$ scheme with $\alpha = 0.05$. In 2-D, all systems are solved with a sparse Cholesky factorization. In the transient, adjoint and approximate direct sensitivity analyses, the matrix is factorized once per design realization and reused at every time step. In 3-D, the transient response and adjoint analyses, the PDE filter, as well as the static solves of the FESL sub-problems, use the MGCG iterative solver, cf.~\cite{Amir2014mgcg}. For the FESL approach, the approximate DSA marches forward simultaneously with the transient response analysis. The equivalent loads and their gradients are sampled with a stride $s$, i.e., at time steps $1$, $1+s$, $1+2s$, etc., where $s$ is given per example. The objectives of the sub-problems are averaged over these sampled time steps, cf.~footnote~\ref{fn:sampling}.

\subsection{Cantilever with tip load}\label{sec:example1}
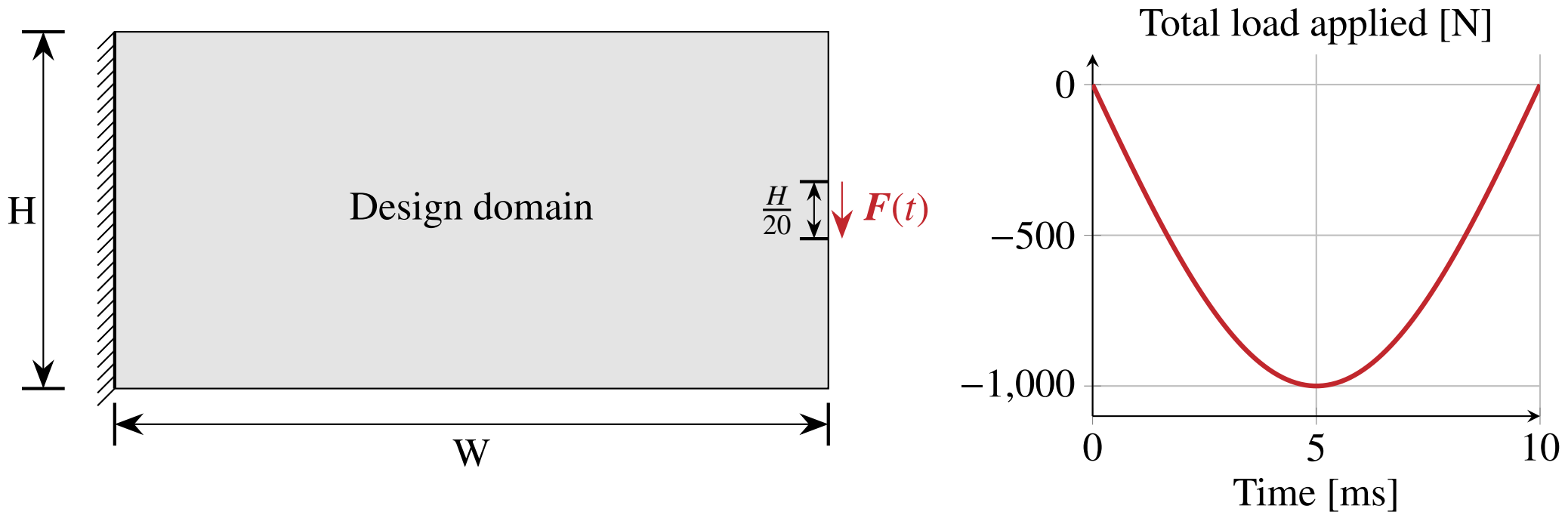
\begin{figure}[]
	\centering
		\begin{tikzpicture}[
		>=Stealth,
		scale=0.5,
		every node/.style={inner sep=2pt}
		]
		\draw[fill={rgb,255:red,228; green,228; blue,228}] (7.5,13.75) rectangle (20,20);
		\node at (13.75,16.875) {Design domain};
		\draw[line width=0.8pt] (7.5,13.75) -- (7.5,20);
		\foreach \i in {0,...,28} { \draw (7.5,{13.75+\i*0.22321}) -- ++(-0.3,-0.3); }
		\draw [{Stealth[scale=1.5]}-{Stealth[scale=1.5]}] (7.5,13.125) -- (20,13.125);
		\draw[line width=0.8pt] (7.5,12.75) -- (7.5,13.5);
		\draw[line width=0.8pt] (20,12.75) -- (20,13.5);
		\draw[line width=0.8pt] (6.625,20) -- (5.875,20);
		\draw[line width=0.8pt] (6.625,13.75) -- (5.875,13.75);
		\draw [{Stealth[scale=1.5]}-{Stealth[scale=1.5]}] (6.25,20) -- (6.25,13.75);
		\node[fill=none, rounded corners=0.020cm] at (5.875,16.875) {H};
		\node[fill=none, rounded corners=0.020cm] at (13.75,12.625) {W};
		\draw[color=myred, -{Stealth[scale=1.5]}] (20.24,17.375) -- (20.24,16.375);
		\node[color=myred, fill=none, rounded corners=0.020cm] at (21.2,16.875) {$\bs{F}(t)$};
		\draw[line width=0.8pt] (19.5,17.375) -- (20,17.375);
		\draw[line width=0.8pt] (19.5,16.375) -- (20,16.375);
		\draw[<->] (19.75,17.375) -- (19.75,16.375);
		\node at (19.1,16.875) {$\frac{H}{20}$};
		\node[anchor=west, transform shape=false] at (22, 16.) {
			\begin{tikzpicture}
				\begin{axis}[
					width=5.5cm, height=4.75cm,
					xlabel={Time [ms]},
					title={Total load applied [N]},
					title style={yshift=-0.2cm},
					xtick = {0, 5, 10},
					grid=major,
					xmin=0, xmax=10, ymin=-1100, ymax=100,
					axis lines=left,
					]
					\addplot[color=myred, very thick, domain=0:10, samples=100] {-1000*sin(deg(pi*x/10))};
				\end{axis}
			\end{tikzpicture}
		};
	\end{tikzpicture}
	\caption{Illustration of the domain and loading conditions used for the first example. On the left, a cantilever-like structure is drawn. The leftmost edge is clamped, and a vertical load is applied along the center of the rightmost edge. The total load applied to the structure is plotted as a function of the analysis time on the right. In this study we consider $H=4$\,m and $W=8$\,m. }
	\label{fig:domain1}
\end{figure}

The first problem considers a cantilever-like structure that is fully constrained at one end, with a half-sine load applied to the middle of the opposite end. The objective to be minimized in this example is the mean strain energy, i.e., \eqref{eq:mse}. This problem is inspired by the literature, cf.~\cite{Zhao2016, GiraldoLondonoPaulino2021, Cao2025}. A depiction of the domain and the applied load can be found in Figure~\ref{fig:domain1}. For the geometry we choose $W=8$\,m and $H=4$\,m, with an element size of $h=0.025$\,m. This results in a mesh of $320\times160=\num{51200}$ elements. The out-of-plane thickness is $0.01$\,m. The solid material has Young's modulus $E = 200$\,GPa, Poisson's ratio $\nu = 0.3$, and mass density $\rho_s = 7800$\,kg/m\textsuperscript{3}, corresponding to steel, with a void stiffness floor of $10^{-6}E$ and a void density floor of $10^{-7}\rho_s$. The Rayleigh damping coefficients of \eqref{eq:rayleigh} are $a_R = 10$\,s\textsuperscript{-1} and $b_R = 10^{-5}$\,s. The load has a peak value of $1000$\,N and acts for $10$\,ms, and the time-history analysis is solved with $\Ntime=100$ time steps over an analysis time of 10\,ms, i.e., $\Delta t = 0.1$\,ms. We use the weighted-distance filter of Section~\ref{sec:dens_model} with a radius $r_f=10h=0.25$\,m, i.e., 10 elements. For the robust approach, we use $\eta_p = 0.6,\,0.5,\,0.4$ for the eroded, intermediate, and dilated realizations, respectively. The prescribed volume fraction is $V_f = 0.5$.

For the FESL method, we use adaptive patching with $L_p\in \left\{3,2\right\}$ and $L_c=2$ for the approximate DSA procedure. A patch is split if the projected density of the elements in the patch varies by more than 0.5. The equivalent static loads are sampled every 5 time steps ($s=5$), which gives $N_L=20$ loads in total.

The continuation scheme raises the RAMP penalization parameter $q$ in \eqref{eq:ramp} as $q\in\left\{0,\,0.5,\,1,\,1.5,\,2,\,2.5,\,3\right\}$, together with the projection slope $\beta_p$ in \eqref{eq:projection}. For $\beta_p$ a different continuation is used depending on the approach. With FESL $\beta_p$ is updated as $\beta_p \in \left\{1,\,2.25,\,3.5,\,4.75,\,6,\,7.25,\,8\right\}$, and the scheme advances every 3 outer iterations. For the adjoint-in-time approach we use $\beta_p \in \left\{1,\,2,\,4,\,8,\,12,\,24,\,32\right\}$, and the scheme advances every 30 iterations. This results in 21 outer iterations for FESL, and 210 iterations for the adjoint-in-time approach.

The resulting designs and responses of both approaches are shown in Figure~\ref{fig:ex1results}, and the optimization statistics of all four examples are collected in Table~\ref{tab:stats2d}. A strong resemblance between the designs resulting from both methods can be seen. We observe that the adjoint-in-time approach converges to a design with relatively thin members, which differs slightly from those in the literature \cite{GiraldoLondonoPaulino2021,Cao2025}. A possible cause is the use of a different optimizer and continuation scheme. The design obtained via FESL has thicker members, which is closer to the literature. The (scaled) objective of the FESL design is about 13.5\% higher than that of the adjoint-in-time design (0.472 versus 0.416). In both final designs, the volume constraint is inactive: the intermediate realizations have volume fractions of 0.273 (adjoint-in-time) and 0.402 (FESL), below the prescribed $V_f=0.5$. This is caused by the trade-off between stiffness and displacement in the mean strain energy \eqref{eq:mse}. Adding material reduces the displacements $\uu_t$, but it also increases the stiffness $\K$ (cf.~the positive and negative sensitivities in \eqref{eq:mse_direct_sens}). FESL requires ten times fewer outer iterations (21 versus 210), and the total optimization time is comparable (1\,h\,31\,min versus 1\,h\,50\,min). We note that each outer iteration of FESL is more expensive than a single iteration of the adjoint-in-time approach, as it includes the approximate direct sensitivity analysis and the solution of a sub-problem.
\begin{figure}
	\centering
	\makebox[\linewidth][c]{\input{figures/example1_results}}
	\caption{Optimization results for the cantilever with a half-sine tip
		load, with the mean strain energy \eqref{eq:mse} as the objective. Top row: final designs of the
		intermediate realization $\rhooI$ obtained with
		FESL (left) and with the adjoint-in-time approach (right). Middle row: history of
		the scaled objective (see Section~\ref{sec:comp_con}) and of
		the volume fraction for the eroded, intermediate and dilated
		realizations of each method; the dashed line indicates the prescribed
		volume fraction $V_f$. Bottom row: strain energy, compliance and vertical
		displacement at the loaded point of both final designs (intermediate
		realization). The statistics accompanying these results are included in Table~\ref{tab:stats2d}. }
\label{fig:ex1results}
\end{figure}
\begin{table}
	\centering
	\caption{Optimization statistics of the numerical examples. The final objective and the final volume fraction are those of the intermediate realization at the common evaluation state $q=3$, $\beta_p=64$.}
	\label{tab:stats2d}
	\input{figures/stats_2d_table}
\end{table}

\subsection{Cantilever with moving load}\label{sec:example2}
For our second example we consider a clamped cantilever with a transverse moving load along the top. The load has a raised-cosine spatial profile of width 1\,m, and moves along the top edge of the domain from left to right at constant speed, crossing the domain in 40\,ms. The total load magnitude is $1000$\,N (when the profile lies fully on the domain). A depiction of this structure and the applied load can be found in Figure~\ref{fig:moving_load_domain}. This problem is solved with $\Ntime=400$, resulting in the same time step as the first example. The material and damping are those of the first example. The objective to be minimized in this example is the mean dynamic compliance, i.e., \eqref{eq:mdc}.

For this objective, we analyze only the eroded design's response during the optimization (cf.~Section~\ref{sec:robust}), as it is the worst-performing design. This reduces the number of response and sensitivity analyses per iteration by a factor of three for both approaches. The volume constraint remains on the dilated realization, and MMA is given the eroded objective and the volume constraint only. For the FESL method, we use uniform patches with $L_p=3$ and $L_c=3$. The equivalent static loads are sampled every 10 time steps ($s=10$), resulting in $N_L=40$ loads in total. The prescribed volume fraction is $V_f=0.5$, and the continuation scheme is that of the first example (Section~\ref{sec:example1}).

The results are summarized in Figure~\ref{fig:ex2results} and Table~\ref{tab:stats2d}. Again, both approaches arrive at similar final designs. At the common evaluation state, the FESL design reaches a slightly lower objective than the adjoint-in-time design (9.301 versus 9.438, i.e., 1.5\% lower). FESL also slightly violates the volume constraint, which can be attributed to its simulation ending at a projection of $\beta_p=8$, with the ``final'' volume fraction evaluated at the comparison value of $\beta_p=64$.

In this example, the wall time used by FESL is significantly shorter, with 27\,min for FESL and 1\,h\,24\,min for the adjoint-in-time approach. This can mainly be attributed to the levels $L_p=3$ and $L_c=3$ used for the approximate DSA, as a result of which the linear solves of the DSA march are smaller and fewer than in the example of Section~\ref{sec:example1}. After the optimization completed we computed the response and objective associated with the intermediate and dilated realizations (these are included in the graphs of Figure~\ref{fig:ex2results}), and observed that indeed the eroded design performs worst at every iteration.
\begin{figure}
	\centering
		\begin{tikzpicture}[
		>=Stealth,
		scale=0.5,
		every node/.style={inner sep=2pt}
		]
		\tikzset{short/.style={line width=0.8pt}}
		\draw[fill={rgb,255:red,228; green,228; blue,228}, fill opacity=1] (7.5,13.75) rectangle (20,20);
		\node at (13.75,16.875) {Design domain};
		\draw [short] (7.5,13.75) -- (7.5,20);
		\foreach \i in {0,...,28} { \draw (7.5,{13.75+\i*0.22321}) -- ++(-0.3,-0.3); }
		\draw [{Stealth[scale=1.5]}-{Stealth[scale=1.5]}] (7.5,13.125) -- (20,13.125);
		\draw [short] (7.5,12.75) -- (7.5,13.5);
		\draw [short] (20,12.75) -- (20,13.5);
		\draw [short] (6.625,20) -- (5.875,20);
		\draw [short] (6.625,13.75) -- (5.875,13.75);
		\draw [{Stealth[scale=1.5]}-{Stealth[scale=1.5]}] (6.25,20) -- (6.25,13.75);
		\draw [color=myred, -{Stealth[scale=1.]}] (8,21.375) -- (8,20.125);
		\draw [color=myred, -{Stealth[scale=1.]}] (7.75,21.375) -- (7.75,20.375);
		\draw [color=myred, -{Stealth[scale=1.]}] (8.25,21.375) -- (8.25,20.375);
		\draw [color=myred, -{Stealth[scale=1.]}] (7.5,21.375) -- (7.5,20.875);
		\draw [color=myred, -{Stealth[scale=1.]}] (8.5,21.375) -- (8.5,20.875);
		\node [color=myred] at (8.125,21.875) {$\bs{F}(t_1)$};
		\node [fill=none] at (5.875,16.875) {H};
		\node [fill=none] at (13.75,12.625) {W};
		\draw [color=myred, -{Stealth[scale=1.]}] (19.5,21.375) -- (19.5,20.125);
		\draw [color=myred, -{Stealth[scale=1.]}] (19.25,21.375) -- (19.25,20.375);
		\draw [color=myred, -{Stealth[scale=1.]}] (19.75,21.375) -- (19.75,20.375);
		\draw [color=myred, -{Stealth[scale=1.]}] (19,21.375) -- (19,20.875);
		\draw [color=myred, -{Stealth[scale=1.]}] (20,21.375) -- (20,20.875);
		\node [color=myred, fill=none] at (19.625,21.875) {$\bs{F}(t_2)$};
		\draw [color=myred, -{Stealth[scale=1.5]}, dashed] (9,21.875) -- (18.75,21.875);
		\node[anchor=west, transform shape=false] at (22, 16.) {
			\begin{tikzpicture}
				\begin{axis}[
					width=5.5cm, height=4.75cm,
					xlabel={Time [ms]},
					title={Total load applied [N]},
					title style={yshift=-0.2cm},
					grid=major,
					xmin=0, xmax=40,
					ymin=-1100, ymax=100,
					xtick = {0, 20, 40},
					axis lines=left,
					]
					\addplot[
					color=myred,
					very thick,
					domain=0:70,
					samples=350
					] {
						x < 4 ? -1000 * sin(deg(pi * x / (2 * 4)))^2 : (
						x < 36 ? -1000 : (
						x < 40 ? -1000 * cos(deg(pi * (x - 36) / (2 * 4)))^2 : 0
						))
					};
				\end{axis}
			\end{tikzpicture}
		};
	\end{tikzpicture}
	\caption{Illustration of the domain and loading conditions used for the second example. On the left, a cantilever-like structure is loaded from above by a moving load with a raised-cosine spatial profile. The total load applied to the structure is plotted as a function of the analysis time on the right.}
	\label{fig:moving_load_domain}
\end{figure}
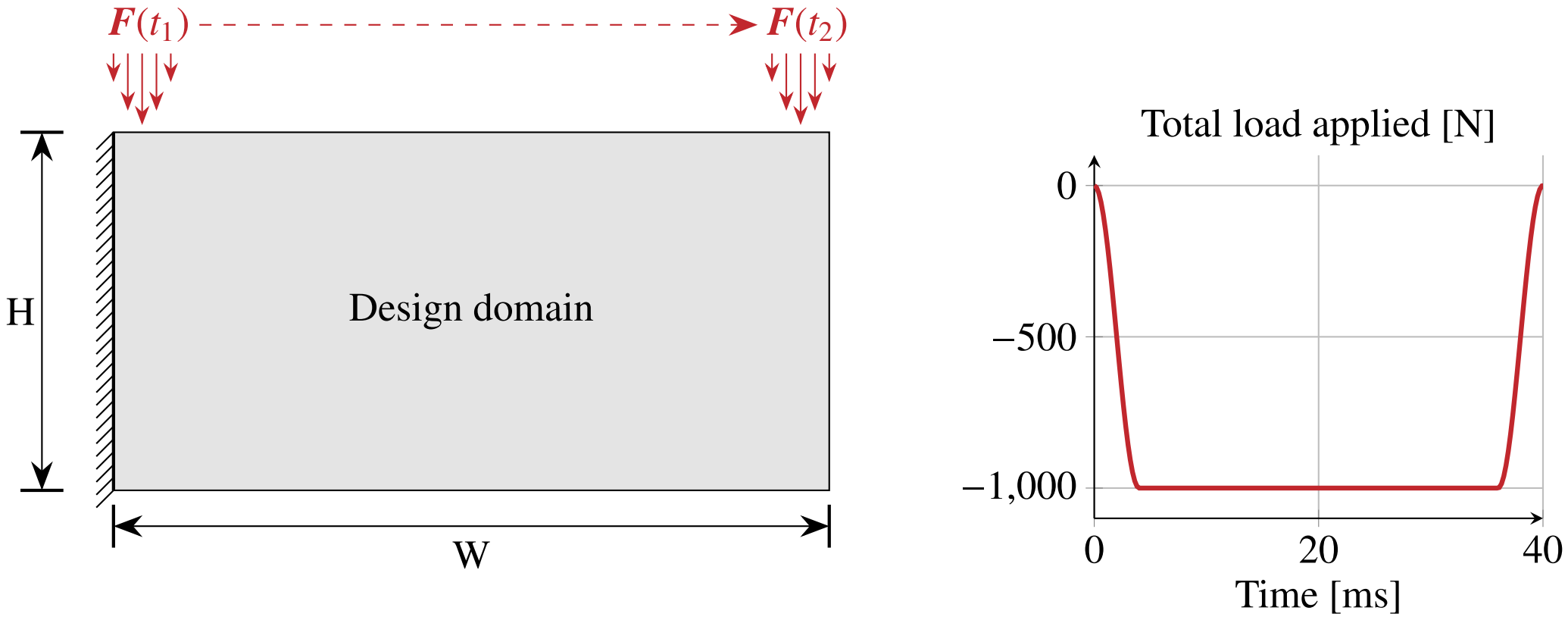
\begin{figure}
	\centering
	\makebox[\linewidth][c]{\input{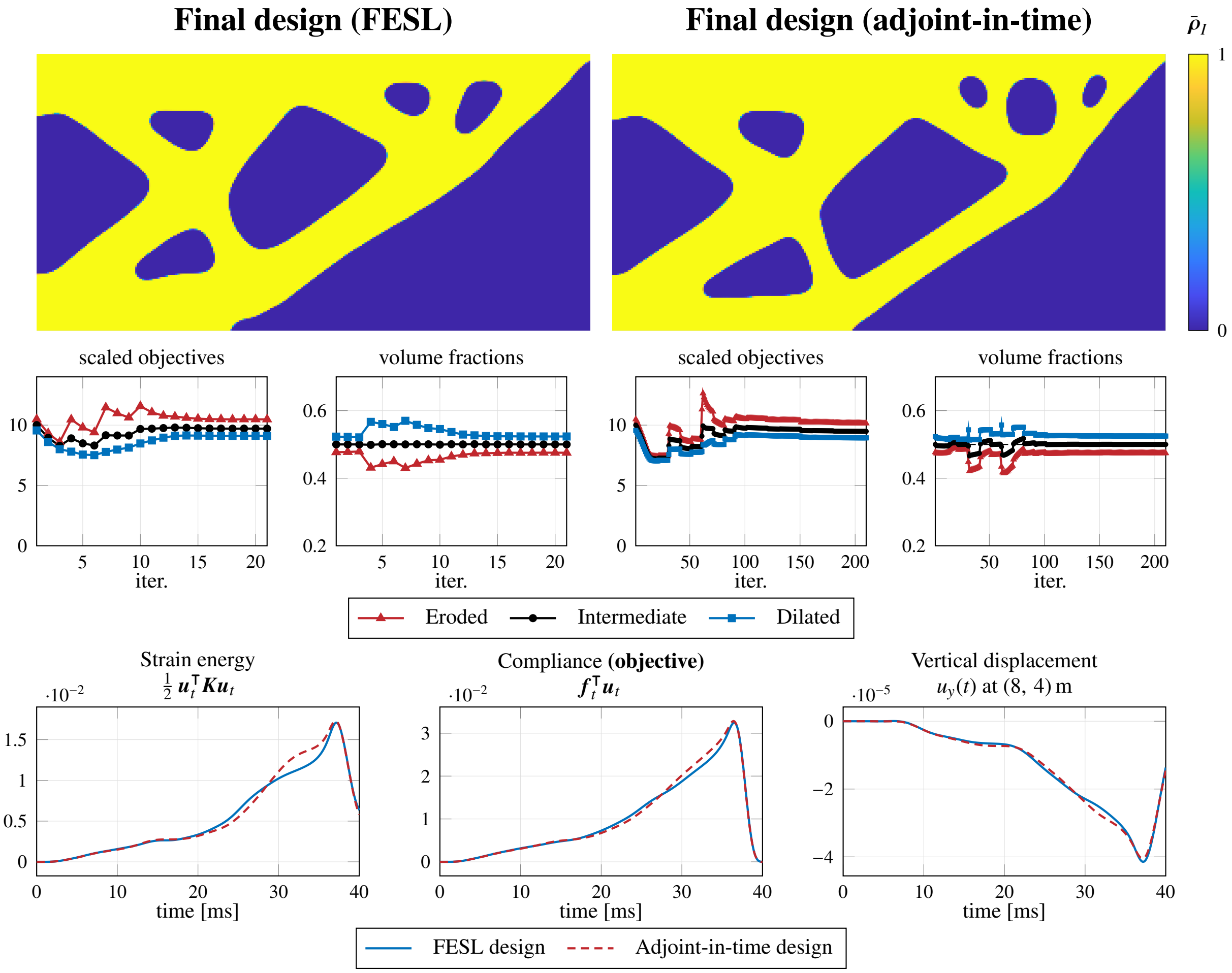}}
	\caption{Optimization results for the cantilever with a moving load, with the mean dynamic compliance \eqref{eq:mdc} as the objective. Top row: final designs of the
		intermediate realization $\rhooI$ obtained with
		FESL (left) and with the adjoint-in-time approach (right). Middle row: history of
		the scaled objective (see Section~\ref{sec:comp_con}) and of
		the volume fraction for the eroded, intermediate and dilated
		realizations of each method; the dashed line indicates the prescribed
		volume fraction $V_f$. Bottom row: strain energy, compliance and vertical
		displacement at the top right corner of both final designs (intermediate
		realization). The statistics accompanying these results are included in Table~\ref{tab:stats2d}.}
	\label{fig:ex2results}
\end{figure}

\subsection{Force-inverting mechanism}\label{sec:example4}
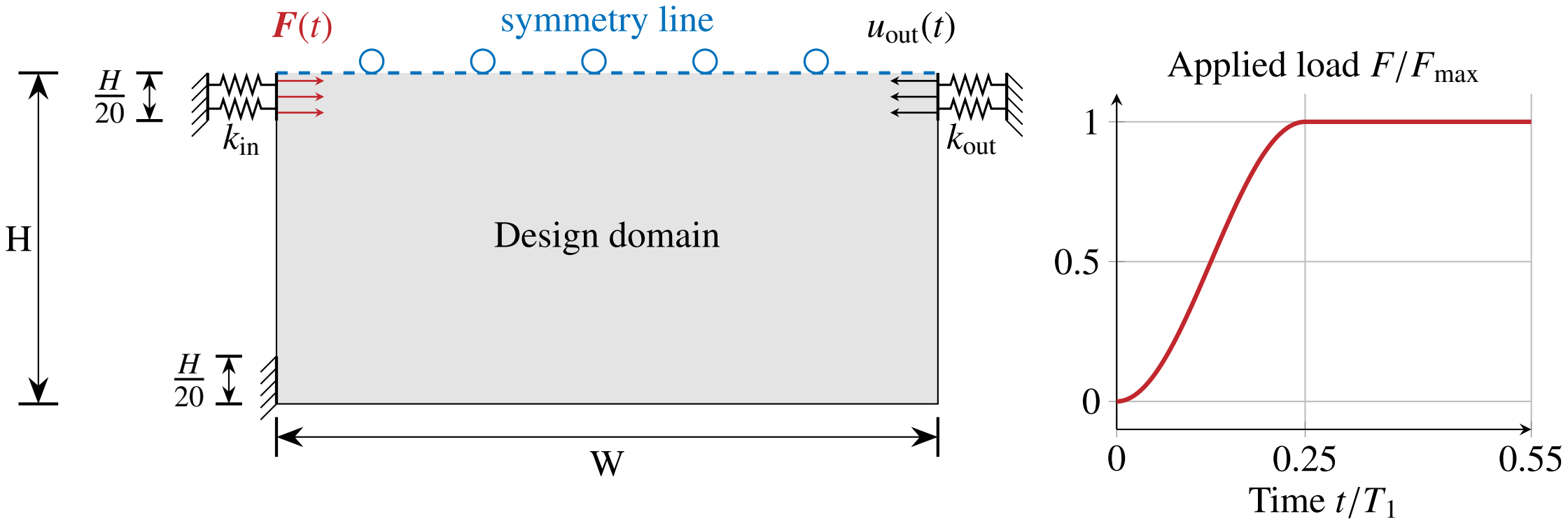
\begin{figure}[]
	\centering
		\begin{tikzpicture}[
		>=Stealth,
		scale=0.5,
		every node/.style={inner sep=2pt}
		]
		\tikzset{
			short/.style={line width=0.8pt},
			spring/.style={line width=0.6pt, decorate,
				decoration={zigzag, pre length=0.12cm, post length=0.12cm,
					segment length=0.11cm, amplitude=0.085cm}},
			portbar/.style={short},
			nodearrow/.style={-{Stealth[length=2.4pt, width=2.4pt]}, line width=0.5pt}
		}
		\draw[fill={rgb,255:red,228; green,228; blue,228}, draw=none]
		(7.5,13.75) rectangle (20,20);
		\draw (7.5,20) -- (7.5,13.75) -- (20,13.75) -- (20,20);
		\node at (13.75,16.875) {Design domain};
		\draw [short] (7.5,13.75) -- (7.5,14.65);
		\foreach \y in {13.75,13.975,14.2,14.425,14.65} { \draw (7.5,\y) -- ++(-0.3,-0.3); }
		\draw [short] (6.35,14.65) -- (6.85,14.65);
		\draw [short] (6.35,13.75) -- (6.85,13.75);
		\draw [<->] (6.6,14.65) -- (6.6,13.75);
		\node at (5.85,14.2) {\large$\frac{H}{20}$};
		\draw[color=myblue, dashed, line width=0.9pt] (7.5,20) -- (20,20);
		\foreach \x in {9.3,11.4,...,17.8} {
			\draw[color=myblue, line width=0.6pt, fill=white] (\x,20.22) circle (0.22);
		}
		\node[color=myblue] at (13.75,20.95) {symmetry line};
		\draw [{Stealth[scale=1.5]}-{Stealth[scale=1.5]}] (7.5,13.125) -- (20,13.125);
		\draw [short] (7.5,12.75) -- (7.5,13.5);
		\draw [short] (20,12.75) -- (20,13.5);
		\draw [short] (3.375,20) -- (2.625,20);
		\draw [short] (3.375,13.75) -- (2.625,13.75);
		\draw [{Stealth[scale=1.5]}-{Stealth[scale=1.5]}] (3.0,20) -- (3.0,13.75);
		\node[fill=none, rounded corners=0.020cm] at (2.625,16.875) {H};
		\node[fill=none, rounded corners=0.020cm] at (13.75,12.625) {W};
		\foreach \y in {19.25,19.55,19.85} { \draw[color=myred, nodearrow] (7.5,\y) -- (8.4,\y); }
		\draw [portbar] (7.5,19.1) -- (7.5,20);
		\draw [short] (6.2,19.1) -- (6.2,20);
		\foreach \y in {19.1,19.325,19.55,19.775,20} { \draw (6.2,\y) -- ++(-0.3,-0.3); }
		\foreach \y in {19.325,19.775} { \draw[spring] (6.2,\y) -- (7.5,\y); }
		\node at (6.85,18.75) {$k_{\mathrm{in}}$};
		\node[color=myred, fill=none, rounded corners=0.020cm, anchor=south]
		at (8.0,20.4) {$\bs{F}(t)$};
		\draw [short] (4.85,20) -- (5.35,20);
		\draw [short] (4.85,19.1) -- (5.35,19.1);
		\draw [<->] (5.1,20) -- (5.1,19.1);
		\node at (4.35,19.55) {\large$\frac{H}{20}$};
		\foreach \y in {19.25,19.55,19.85} { \draw[nodearrow] (20,\y) -- (19.1,\y); }
		\draw [portbar] (20,19.1) -- (20,20);
		\draw [short] (21.3,19.1) -- (21.3,20);
		\foreach \y in {19.1,19.325,19.55,19.775,20} { \draw (21.3,\y) -- ++(0.3,-0.3); }
		\foreach \y in {19.325,19.775} { \draw[spring] (20,\y) -- (21.3,\y); }
		\node at (20.65,18.75) {$k_{\mathrm{out}}$};
		\node[fill=none, rounded corners=0.020cm, anchor=south]
		at (19.5,20.4) {$u_{\mathrm{out}}(t)$};
		\node[anchor=west, transform shape=false] at (21.9, 16.) {
			\begin{tikzpicture}
				\begin{axis}[
					width=5.5cm, height=4.75cm,
					xlabel={Time $t/T_1$},
					title={Applied load $F/F_{\mathrm{max}}$},
					title style={yshift=-0.2cm},
					xtick = {0, 0.25, 0.55},
					ytick = {0, 0.5, 1},
					grid=major,
					xmin=0, xmax=0.55, ymin=-0.1, ymax=1.1,
					axis lines=left,
					]
					\addplot[color=myred, very thick, domain=0:0.55, samples=300]
					{x < 0.25 ? 0.5*(1-cos(deg(pi*x/0.25))) : 1};
				\end{axis}
			\end{tikzpicture}
		};
	\end{tikzpicture}
	\caption{Illustration of the force-inverter half model used in the third example. The top edge is the symmetry line of the full mechanism, the lowest $H/20$ of the left edge is clamped, and the input and output ports sit at the left and right ends of the symmetry line, supported by the actuator spring $k_{\mathrm{in}}$ and the workpiece spring $k_{\mathrm{out}}$, respectively. The load applied at the input port is plotted on the right, against a time normalized by the fundamental period $T_1$ of a reference design: it rises as a half cosine over $T_1/4$ and is then held constant until the analysis ends at $0.55\,T_1$.}
	\label{fig:forceinv_domain}
\end{figure}

Our third example is inspired by the classic force-inverting compliant mechanism \cite{Sigmund1997,WangLazarovSigmund2011}, which continues to receive interest in recent studies \cite{Sigmund2026}. In the current work, we study a similar problem that considers a transient response instead of a static one. The domain considered in this work is depicted in Figure~\ref{fig:forceinv_domain}. The input load and the springs $k_{\mathrm{in}}$ and $k_{\mathrm{out}}$ are each distributed equally over the horizontal DOFs of a band of height $H/20$ along the symmetry line, at the input and output ports, respectively.

The objective to be minimized is the mean displacement of the output port, i.e., \eqref{eq:dof}. The desired structure has an inward displacement there (following the direction of arrows in Figure~\ref{fig:forceinv_domain}), corresponding to a negative objective. The initial (homogeneous) structure has a positive outward displacement, so its sign must be flipped during the optimization.

The material properties are inspired by the dimensionless values used in the literature, cf.~\cite{WangLazarovSigmund2011}. We use $E = 1$, $\nu = 0.3$, $\rho_s = 1$, unit out-of-plane thickness, port springs $k_{\mathrm{in}} = 1$ and $k_{\mathrm{out}} = 10^{-3}$, volume fraction $V_f = 0.3$, and projection mid-points $\eta_p \in \left\{0.75,\,0.5,\,0.25\right\}$ for the eroded, intermediate and dilated realizations. We use a load amplitude $F_{\max} = 0.05$. A difference between this study and the static reference from the literature is that void floors are kept at $\eta_{\min} = 10^{-6}$ and $\mu_{\min} = 10^{-7}$ rather than at the $10^{-9}$ stiffness floor used in the static example. Another difference is that we use RAMP instead of SIMP interpolation. The load applied to the structure has the ramp profile shown in Figure~\ref{fig:forceinv_domain}. It rises over $T_1/4 = 25.67$ and is held until the analysis ends at $0.55\,T_1 = 56.47$, where $T_1$ is the fundamental period of a design obtained under quasi-static conditions. The Rayleigh damping coefficients are $a_R = 1.224\cdot10^{-3}$ and $b_R = 0.3268$, which gives a damping ratio of 2\% at $\omega_1 = 2\pi/T_1$.

The mesh and filter are the same as in Section~\ref{sec:example1} with $W=8$, $H=4$, $h=0.025$ and $r_f=0.25$. The time-history analysis is solved with $\Ntime=300$ time steps. For the FESL method we use adaptive patching with $L_p\in \left\{3,2\right\}$ and $L_c=2$, with the same split threshold of 0.5 as in the first example. The loads are sampled at a stride of $s=5$, which gives $N_L=60$ equivalent loads in total. The continuation scheme is that of the first example (Section~\ref{sec:example1}), with the number of iterations per level doubled. The adjoint-in-time approach advances every 60 design iterations (420 in total) and FESL every 6 outer iterations (42 in total). This was done because it may take several iterations for the sign of the objective to flip (i.e., go from a positive to a negative output displacement).

\begin{figure}[]
	\centering
	\makebox[\linewidth][c]{\input{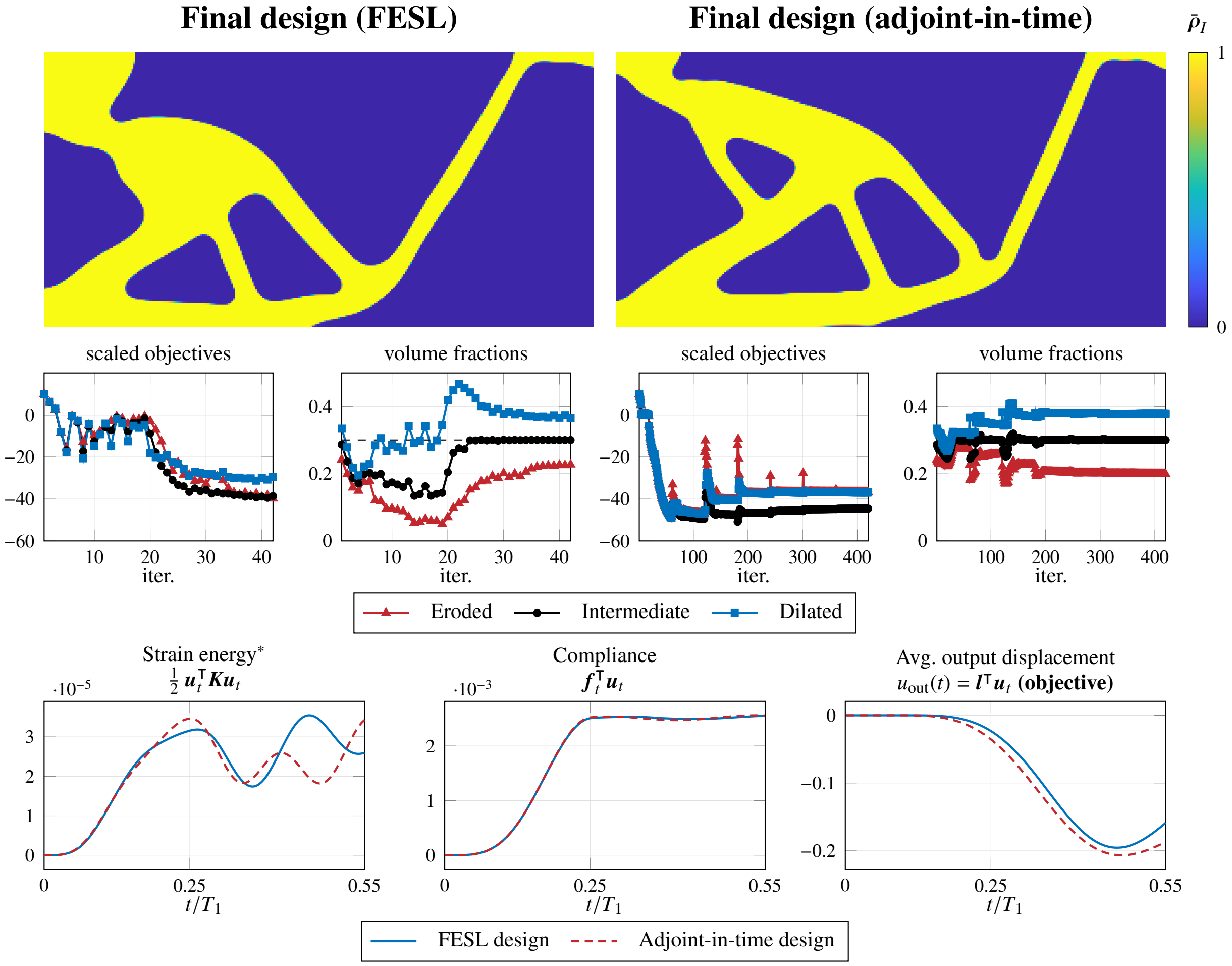}}
	\caption{Optimization results for the force inverter under a ramp-and-hold input load, with the mean displacement of the output port \eqref{eq:dof} as the objective. Top row: final designs of the
		intermediate realization $\rhooI$ obtained with
		FESL (left) and with the adjoint-in-time approach (right). Middle row: history of
		the scaled objective (see Section~\ref{sec:comp_con}; a
		more negative value is a better inverter) and of
		the volume fraction for the eroded, intermediate and dilated
		realizations of each method; the dashed line indicates the prescribed
		volume fraction $V_f$. Bottom row: strain energy$^*$, compliance and
		output-port displacement of both final designs (intermediate realization). The statistics accompanying these results are included in Table~\ref{tab:stats2d}. $^*$The port springs are excluded
		from $\K$ in this computation. }
	\label{fig:ex4results}
\end{figure}

The results are summarized in Figure~\ref{fig:ex4results} and Table~\ref{tab:stats2d}. Both approaches yield a mechanism that differs from the static reference from the literature. The intermediate realization of the FESL design reaches an objective that is about 11\% smaller in magnitude than that of the adjoint-in-time design ($-39.595$ versus $-44.655$), and the volume fractions are exactly at the prescribed value of 0.3. The total optimization times are comparable, with 6\,h\,23\,min for FESL and 6\,h\,08\,min for the adjoint-in-time approach.

\subsection{3-D example}\label{sec:3dex1}
Our fourth example demonstrates the approach in 3-D. For this, the implementation was ported to C++ with PETSc~\cite{petsc}, following~\cite{Aage2015,Kristiansen2022}, and the simulations were performed on a high-performance computing cluster (cf.~Appendix~\ref{app:implementation}). The main changes are that elements are 8-node hexahedra (H8) instead of 4-node quadrilaterals (Q4), and the weighted-distance filter is replaced by the PDE filter~\cite{LazarovSigmund2011}. Additionally, a single level of PADSA or CGS now considers a block of $2\times2\times2$ elements (instead of a $2\times2$ patch in 2-D).

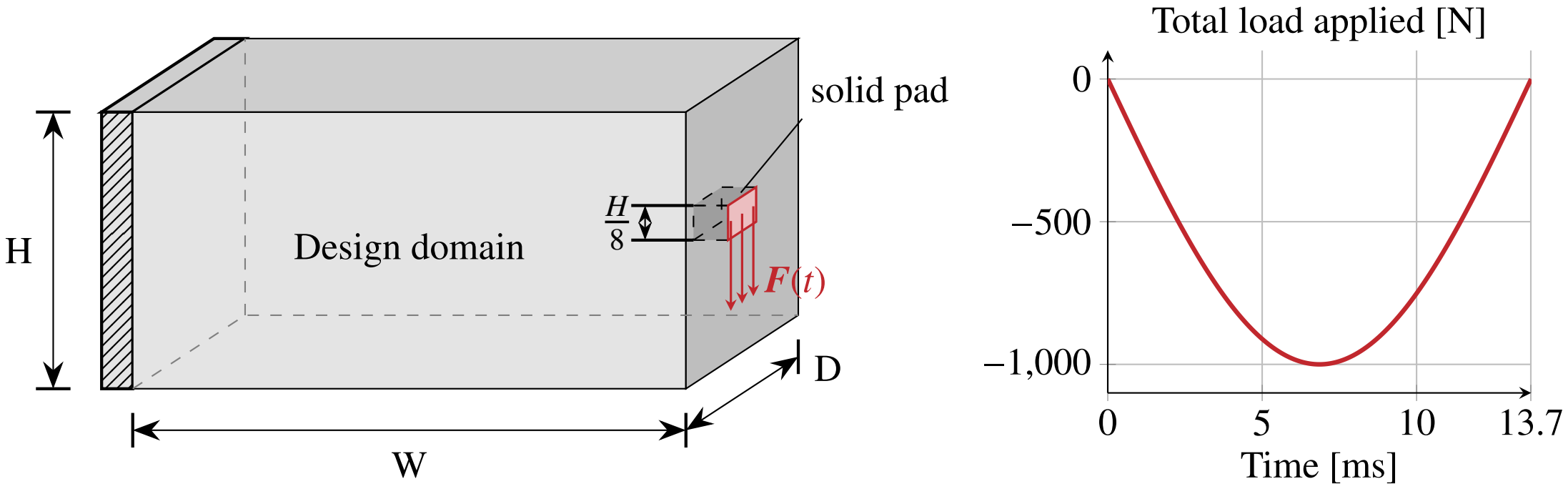
\begin{figure}[]
	\centering
	\makebox[\linewidth][c]{	\begin{tikzpicture}[
		>=Stealth,
		x={(0.64cm,0cm)}, y={(0cm,0.64cm)}, z={(0.52cm,0.34cm)},
		every node/.style={inner sep=2pt}
		]
		\tikzset{
			short/.style={line width=0.8pt},
			domfill/.style={fill={rgb,255:red,228; green,228; blue,228}},
			topfill/.style={fill={rgb,255:red,206; green,206; blue,206}},
			tipfill/.style={fill={rgb,255:red,190; green,190; blue,190}},
			padfill/.style={fill={rgb,255:red,120; green,120; blue,120}}
		}
		\draw[domfill, draw=none] (-0.45,0,0) rectangle (0,4,0);
		\fill[pattern=north east lines, pattern color=black] (-0.45,0,0) rectangle (0,4,0);
		\draw[short] (-0.45,0,0) rectangle (0,4,0);
		\draw[short, topfill] (-0.45,4,0) -- (0,4,0) -- (0,4,2) -- (-0.45,4,2) -- cycle;
		\draw[domfill] (0,0,0) rectangle (8,4,0);
		\draw[topfill] (0,4,0) -- (8,4,0) -- (8,4,2) -- (0,4,2) -- cycle;
		\draw[tipfill] (8,0,0) -- (8,4,0) -- (8,4,2) -- (8,0,2) -- cycle;
		\draw[dashed, line width=0.4pt, gray] (0,0,0) -- (0,0,2) -- (8,0,2);
		\draw[dashed, line width=0.4pt, gray] (0,0,2) -- (0,4,2);
		\node at (4,2,0) {Design domain};
		\draw[padfill, fill opacity=0.45, dashed, line width=0.4pt]
			(7.5,1.75,0.75) -- (8,1.75,0.75) -- (8,2.25,0.75) -- (7.5,2.25,0.75) -- cycle;
		\draw[padfill, fill opacity=0.45, dashed, line width=0.4pt]
			(7.5,2.25,0.75) -- (8,2.25,0.75) -- (8,2.25,1.25) -- (7.5,2.25,1.25) -- cycle;
		\draw[dashed, line width=0.4pt] (7.5,1.75,0.75) -- (7.5,1.75,1.25) -- (7.5,2.25,1.25);
		\draw[myred, fill=myred!30, line width=0.6pt]
			(8,1.75,0.75) -- (8,2.25,0.75) -- (8,2.25,1.25) -- (8,1.75,1.25) -- cycle;
		\foreach \zz in {0.8,1.0,1.2} {
			\draw[myred, line width=0.6pt, -{Stealth[length=3pt, width=3pt]}]
				(8,2.0,\zz) -- (8,0.7,\zz);
		}
		\node[myred, anchor=west, inner sep=3pt] at (8.15,1.0,1.0) {$\bs{F}(t)$};
		\node[anchor=south west, inner sep=2pt] (padlab) at (8.3,3.0,1.7) {solid pad};
		\draw[line width=0.4pt] (padlab.south west) -- (7.9,2.25,1.1);
		\draw [short] (7.5,1.75,0.75) -- (6.6,1.75,0.75);
		\draw [short] (7.5,2.25,0.75) -- (6.6,2.25,0.75);
		\draw [<->] (6.8,1.75,0.75) -- (6.8,2.25,0.75);
		\node[anchor=east, inner sep=1pt] at (6.7,2.0,0.75) {\large$\frac{H}{8}$};
		\draw [{Stealth[scale=1.5]}-{Stealth[scale=1.5]}] (0,-0.6,0) -- (8,-0.6,0);
		\draw [short] (0,-0.35,0) -- (0,-0.85,0);
		\draw [short] (8,-0.35,0) -- (8,-0.85,0);
		\node (Wlab) at (4,-1.1,0) {W};
		\draw [{Stealth[scale=1.5]}-{Stealth[scale=1.5]}] (-1.15,0,0) -- (-1.15,4,0);
		\draw [short] (-0.9,0,0) -- (-1.4,0,0);
		\draw [short] (-0.9,4,0) -- (-1.4,4,0);
		\node at (-1.65,2,0) {H};
		\draw [{Stealth[scale=1.5]}-{Stealth[scale=1.5]}] (8,-0.6,0) -- (8,-0.6,2);
		\draw [short] (8,-0.35,2) -- (8,-0.85,2);
		\node at (8,-0.6,2) [anchor=west, xshift=2pt, yshift=-3pt] {D};
		\coordinate (plotx) at ([xshift=1.55cm]8,2,2);
		\node[anchor=base west, transform shape=false] at (plotx |- Wlab.base) {
			\begin{tikzpicture}[baseline=(xlab.base)]
				\begin{axis}[
					width=5.5cm, height=4.75cm,
					xlabel={Time [ms]},
					xlabel style={name=xlab},
					title={Total load applied [N]},
					title style={yshift=-0.2cm},
					xtick = {0, 5, 10, 13.7},
					grid=major,
					xmin=0, xmax=13.71, ymin=-1100, ymax=100,
					axis lines=left,
					]
					\addplot[color=myred, very thick, domain=0:13.71, samples=300]
					{-1000*sin(deg(pi*x/13.71))};
				\end{axis}
			\end{tikzpicture}
		};
	\end{tikzpicture}}
	\caption{Illustration of the domain and loading conditions used for the 3-D example. On the left, a cantilever box is drawn. The face $x=0$ is fully clamped, and a vertical load is applied to a square patch of size $H/8\times D/4$ at the center of the opposite face. A solid pad of fixed density is placed behind the patch. The total load applied to the structure is plotted as a function of the analysis time on the right. In this study we consider $W=8$\,m, $H=4$\,m and $D=2$\,m.}
	\label{fig:domain3d}
\end{figure}

The problem that we investigate here is essentially a 3-D version of the 2-D cantilever problem discussed in Section~\ref{sec:example1}. The schematic setup can be found in Figure~\ref{fig:domain3d}, where we use $W=8$\,m, $H=4$\,m and $D=2$\,m. The objective is the mean strain energy \eqref{eq:mse}. The element size is $h=0.03125$\,m, which gives a mesh of $256\times128\times64=\num{2097152}$ elements. The load is a half-sine pulse of peak value $1000$\,N. It is applied to a small square patch of $0.5\times0.5$\,m at the center of the tip face. A passive (solid) region shaped as a cube with side lengths $0.5$\,m sits where the load is applied. The volume fraction is set as $V_f=0.3$.

The load duration is $13.7$\,ms. This value is based on the fundamental period of the initial design of the 2-D cantilever in Section~\ref{sec:example1}. The analysis time equals the load duration. The analysis uses $\Ntime=200$ time steps. The PDE filter has a radius of $r_f=0.6125$\,m. For the robust approach, we use $\eta_p = 0.6,\,0.5,\,0.4$ for the eroded, intermediate, and dilated realizations, respectively. For FESL, the equivalent loads are sampled every 10 time steps, which gives $N_L=20$ loads. We use the adaptive patching approach, with $L_p\in\left\{4,2\right\}$ and $L_c=3$. The material and damping are those of the first two examples. The continuation levels are those of the first example (Section~\ref{sec:example1}). The adjoint-in-time approach runs 30 iterations on each of the 7 levels, ending at $q=3$ and $\beta_p=32$ after 210 iterations. The FESL method is allowed 6 iterations per level, ending at $q=3$ and $\beta_p=8$ after 42 outer iterations.

\begin{figure}[]
	\centering
	\makebox[\linewidth][c]{\input{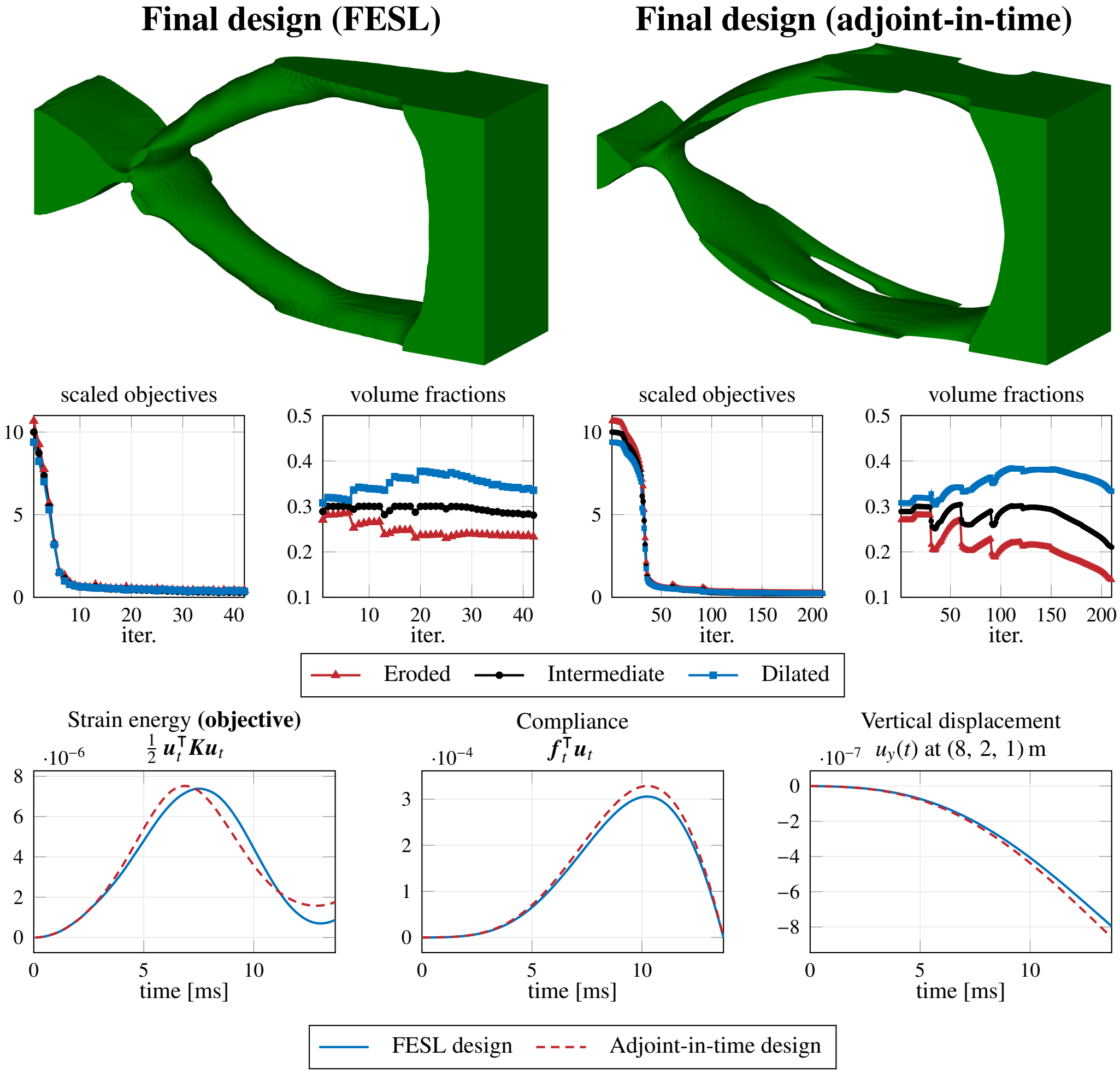}}
	\caption{Optimization results for the 3-D cantilever, with the mean strain energy \eqref{eq:mse} as the objective. Top row: final designs of the intermediate realization $\rhooI$ obtained with FESL (left) and with the adjoint-in-time approach (right), shown as isosurfaces at $\bar{\rho}=0.5$. The left side is clamped, and the load is applied to the central region of the right side. Middle row: history of the scaled objective and of the volume fraction for the eroded, intermediate and dilated realizations of each method. Bottom row: strain energy, compliance and vertical displacement at the center of the tip face of both final designs (intermediate realization, evaluated at $q=3$, $\beta_p=64$). The statistics accompanying these results are included in Table~\ref{tab:stats2d}.}
	\label{fig:ex3dresults}
\end{figure}

The results are summarized in Figure~\ref{fig:ex3dresults} and Table~\ref{tab:stats2d}. Both approaches result in a frame of two bars from the clamp to the loaded pad. The adjoint-in-time design has thinner bars, and its lower bar splits into thin plates over the depth. At the common evaluation state, the intermediate realizations of the two designs have nearly the same objective (0.220 for FESL versus 0.224 for the adjoint-in-time approach). Again, the volume constraint is inactive, with volume fractions of 0.277 (FESL) and 0.206 (adjoint-in-time) against $V_f=0.3$, for the reason explained in Section~\ref{sec:example1}. We also observe that with this setup the optimization time is lower with FESL (25\,h\,38\,min versus 43\,h\,11\,min).

\section{Discussion}\label{sec:discussion}
This work proposes a novel formulation of the first-order equivalent static loads (FESL) method for transient TO problems. Previous works on FESL considered the sizing of truss and frame structures \cite{stolpe23, BuzagloPollini2026, algra26}, which involved relatively few design variables. The main obstacle in the extension to TO is the DSA procedure required to compute the first-order response sensitivity term in FESL. DSA solves one linear system per design variable at every time step, which is infeasible for TO problems. We therefore propose an approximate DSA procedure with two components, namely PADSA and CGS. Both proposed measures can be applied independently to reduce the computation time and the memory requirements of DSA. This comes at the cost of accuracy, as the response sensitivity becomes inexact. As a consequence, the sub-problems are no longer exact first-order approximations of the reference problem (cf.~Section~\ref{sec:approx_dsa}).

The trade-off between accuracy and computation time is studied by comparing the approximate DSA procedure to the exact adjoint analysis. The error grows with the PADSA patch size and CGS coarsening factor. The error is more prevalent when the sensitivity field shows strong spatial variation. We observe that PADSA and CGS are best used in balance. A high level of one combined with a low level of the other is not effective. In the examples we therefore use similar levels for both. Adapting the size of the patches to the density layout improves the accuracy, but comes with a higher computational cost. Of the two patching approaches used in this work (fixed and adaptive), we recommend the adaptive variant. An interesting path for future work is to explore other ways of distributing the patches.

In the numerical examples, the proposed FESL approach is demonstrated on 2-D and 3-D TO problems, with the largest example having more than 2 million elements. In all cases, the FESL continuation ends at $\beta_p=8$, at which the designs are already close to black-and-white.
The adjoint-in-time approach uses the exact objective sensitivity to update its design at every iteration. We therefore let its continuation scheme end at $\beta_p=32$, as this is more representative of values used in the literature. Although all final designs are evaluated at $\beta_p=64$, we note that the designs at $\beta_p=8$ and $\beta_p=64$ look quite similar, as almost all elements were already pushed towards 0 or 1 by the optimizer.

The goal of this work is not to judge which approach (FESL or adjoint-in-time) is better. Rather, we wish to formulate, develop, and assess how FESL can be applied to solve transient TO problems and we use the adjoint-in-time approach as the established baseline. In all our examples, the final designs obtained with both approaches show similar objective values at the common evaluation state. FESL requires five to ten times fewer transient analyses, and its computation times are similar to or shorter than those of the adjoint-in-time approach. The computation times are not reduced by the same factor, because each outer iteration of FESL also includes the approximate DSA and the solution of a sub-problem. Both of these solve many right-hand sides with the same system matrix, which are processed together with multithreaded and parallel solvers (cf.~Appendix~\ref{app:implementation}). This demonstrates that the FESL method can be applied to transient TO problems, at problem scales far greater than in previous works.

The two approaches differ in how their memory use scales. The adjoint-in-time approach stores the displacement, velocity and acceleration at all time steps, as these are needed in the backward-in-time sensitivity evaluation. Its memory is therefore set by the size of the mesh and the number of time steps. Checkpointing (which was not used) reduces this storage, but then the transient response is solved twice (cf.~Section~\ref{sec:introduction}). In FESL, only the response and its approximate sensitivity are stored, at the time steps at which the equivalent loads are computed. The memory usage of FESL is therefore controlled by the number of equivalent loads and the approximation levels of PADSA and CGS, rather than directly by the number of time steps. In our examples, we use different numbers of time steps, equivalent loads and levels of PADSA and CGS, which results in a wide range of memory usage for FESL (cf.~Appendix~\ref{app:memory}). Depending on these settings, FESL used either less or more memory than the adjoint-in-time approach. The comparison shows that the memory of FESL can be adjusted through its approximation settings, while that of the adjoint-in-time approach follows from the discretization of the problem.

An interesting path for future work is a more deliberate selection of time steps at which the equivalent loads are computed. Reducing the number of loads directly reduces the memory usage, as well as the time required to solve the FESL sub-problems. In the current work the loads are computed at fixed intervals in the transient response window. It would be interesting to compute loads at only a sub-interval, e.g., at time steps in which peak displacements or stresses occur. Another possible extension is the addition of an adaptive trust region approach. This involves adjusting the variable bounds of the sub-problems as the optimization progresses (cf.~\cite{stolpe23,BuzagloPollini2026}). In the current work we used a fixed trust radius of 0.1 and did not investigate other values.

\section*{Acknowledgements}
N.P. acknowledges the funding from the Israel Science Foundation (ISF), grant number 304/24. H.J.A. and N.P. acknowledge fruitful discussions with members of the Multidisciplinary Design Optimization (MDO) group at the Faculty of Civil and Environmental Engineering at Technion -- Israel Institute of Technology.

\appendix
\counterwithin{equation}{section}
\counterwithin{figure}{section}
\counterwithin{table}{section}
\makeatletter
\def\appsecfmt@section{Appendix~\thesection.\quad}
\renewcommand{\@seccntformat}[1]{%
	\ifcsname appsecfmt@#1\endcsname\csname appsecfmt@#1\endcsname
	\else\csname the#1\endcsname\quad\fi}
\makeatother
\section{Adjoint sensitivity derivation}\label{app:adjoint}
\allowdisplaybreaks
This appendix derives the adjoint equations of Section~\ref{sec:adjoint}. We start from the augmented functional \eqref{eq:augment_func} and differentiate it with respect to a projected density $\bar{\rho}_e$, which results in
\begin{align}\label{eq:augment_functional_sens}
	\begin{split}
		\frac{d\hat{g}_0}{d\rbe} = &\prb{g_0} + \sum_{t=1}^{\Ntime} \pdv{g_0}{\uu_t}\prb{\uu_t}  + \xii_0^\intercal\left(\prb{\bs{R}_0} + \pdv{\bs{R}_0}{\udd_0}\prb{\udd_0}\right)
		\\
		&+ \sum_{t=1}^{\Ntime} \xii_t^\intercal
		\left( \prb{\bs{R}_t} +  \pdv{\bs{R}_t}{\udd_t}\prb{\udd_t} +  \pdv{\bs{R}_t}{\udd_{t-1}}\prb{\udd_{t-1}}  + \pdv{\bs{R}_t}{\ud_{t-1}}\prb{\ud_{t-1}} + \pdv{\bs{R}_t}{\uu_{t-1}}\prb{\uu_{t-1}}\right)
		\\
		&+ \sum_{t=1}^{\Ntime} \muu_t^\intercal
		\left(
		 \pdv{\bs{P}_t}{\udd_t}\prb{\udd_t}
		+\pdv{\bs{P}_t}{\udd_{t-1}}\prb{\udd_{t-1}} +\pdv{\bs{P}_t}{\ud_{t-1}}\prb{\ud_{t-1}} +\pdv{\bs{P}_t}{\uu_t}\prb{\uu_t} +\pdv{\bs{P}_t}{\uu_{t-1}}\prb{\uu_{t-1}} \right)
		\\
		&+ \sum_{t=1}^{\Ntime} \nuu_t^\intercal
		\left(
		\pdv{\bs{Q}_t}{\udd_t}\prb{\udd_t}
		+\pdv{\bs{Q}_t}{\udd_{t-1}}\prb{\udd_{t-1}} +\pdv{\bs{Q}_t}{\ud_{t}}\prb{\ud_{t}} +\pdv{\bs{Q}_t}{\ud_{t-1}}\prb{\ud_{t-1}}
		 \right)
	\end{split}
\end{align}
We remove all terms at $t=\Ntime$ from the sums and group terms multiplied by the derivatives of the response at the final time step:
\begin{align}\label{eq:atN}
	\begin{split}
		\frac{d\hat{g}_0}{d\rbe} = &\prb{g_0} + \sum_{t=1}^{\Ntime-1} \pdv{g_0}{\uu_t}\prb{\uu_t} + \xii_{\Ntime}^\intercal \prb{\bs{R}_{\Ntime}} + \xii_0^\intercal\left(\prb{\bs{R}_0} + \pdv{\bs{R}_0}{\udd_0}\prb{\udd_0}\right)
		\\ &+
		 \sum_{t=1}^{\Ntime-1} \xii_t^\intercal
		\left( \prb{\bs{R}_t} +  \pdv{\bs{R}_t}{\udd_t}\prb{\udd_t} +  \pdv{\bs{R}_t}{\udd_{t-1}}\prb{\udd_{t-1}}  + \pdv{\bs{R}_t}{\ud_{t-1}}\prb{\ud_{t-1}} + \pdv{\bs{R}_t}{\uu_{t-1}}\prb{\uu_{t-1}}\right)
		\\
		& +
		\xii_{\Ntime} ^\intercal\left(\pdv{\bs{R}_{\Ntime}}{\udd_{\Ntime-1}}\prb{\udd_{\Ntime-1}} + \pdv{\bs{R}_{\Ntime}}{\ud_{\Ntime-1}}\prb{\ud_{\Ntime-1}} + \pdv{\bs{R}_{\Ntime}}{\uu_{\Ntime-1}}\prb{\uu_{\Ntime-1}} \right)
		\\
		&+ \sum_{t=1}^{\Ntime-1} \muu_t^\intercal
		\left(
		\pdv{\bs{P}_t}{\udd_t}\prb{\udd_t}
		+\pdv{\bs{P}_t}{\udd_{t-1}}\prb{\udd_{t-1}} +\pdv{\bs{P}_t}{\ud_{t-1}}\prb{\ud_{t-1}} +\pdv{\bs{P}_t}{\uu_t}\prb{\uu_t} +\pdv{\bs{P}_t}{\uu_{t-1}}\prb{\uu_{t-1}} \right)
		\\
		&+
		\muu_{\Ntime}^\intercal \left( \pdv{\bs{P}_{\Ntime}}{\udd_{\Ntime-1}} \prb{\udd_{\Ntime-1}} + \pdv{\bs{P}_{\Ntime}}{\ud_{\Ntime-1}} \prb{\ud_{\Ntime-1}} + \pdv{\bs{P}_{\Ntime}}{\uu_{\Ntime-1}} \prb{\uu_{\Ntime-1}}\right)
		\\
		&+ \sum_{t=1}^{\Ntime-1} \nuu_t^\intercal
		\left(
		\pdv{\bs{Q}_t}{\udd_t}\prb{\udd_t}
		+\pdv{\bs{Q}_t}{\udd_{t-1}}\prb{\udd_{t-1}} +\pdv{\bs{Q}_t}{\ud_{t}}\prb{\ud_{t}} +\pdv{\bs{Q}_t}{\ud_{t-1}}\prb{\ud_{t-1}}
		\right)
		\\
		&+ \nuu_{\Ntime}^\intercal\left( \pdv{\bs{Q}_{\Ntime}}{\udd_{\Ntime-1}}\prb{\udd_{\Ntime-1}} + \pdv{\bs{Q}_{\Ntime}}{\ud_{\Ntime-1}}\prb{\ud_{\Ntime-1}} \right)
		+ \left(\nuu_{\Ntime}^\intercal\pdv{\bs{Q}_{\Ntime}}{\ud_{\Ntime}}\right)\prb{\ud_{\Ntime}}
		\\
		& + \left(\xii_{\Ntime}^\intercal\pdv{\bs{R}_{\Ntime}}{\udd_{\Ntime}} + \muu_{\Ntime}^\intercal \pdv{\bs{P}_{\Ntime}}{\udd_{\Ntime}} + \nuu_{\Ntime}^\intercal\pdv{\bs{Q}_{\Ntime}}{\udd_{\Ntime}}\right)\prb{\udd_{\Ntime}}
		+	\left(	\pdv{g_0}{\uu_{\Ntime}} +\muu_{\Ntime}^\intercal \pdv{\bs{P}_{\Ntime}}{\uu_{\Ntime}}
		\right)\prb{\uu_{\Ntime}}.
	\end{split}
\end{align}
We can cancel the response derivative terms at $t=\Ntime$ in \eqref{eq:atN} by solving the adjoint equations at the final time step:
\begin{align}\label{eq:adjointN}
	\begin{split}
		\nuu_{\Ntime} &= \bs{0}, \\
		\muu_{\Ntime} & = \left(\pdv{g_0}{\uu_{\Ntime}}\right)^\intercal,\\
		\left(\pdv{\bs{R}_{\Ntime}}{\udd_{\Ntime}} \right)^\intercal \xii_{\Ntime} &= -  \left(\pdv{\bs{P}_{\Ntime}}{\udd_{\Ntime}}\right)^\intercal \muu_{\Ntime}- \left(\pdv{\bs{Q}_{\Ntime}}{\udd_{\Ntime}}\right)^\intercal \nuu_{\Ntime}.
	\end{split}
\end{align}
We fill in the partial derivatives of $\bs{P}_{\Ntime}$ and $\bs{Q}_{\Ntime}$ into the equation for $\xii_{\Ntime}$, which results in
\begin{equation}
	\Mone^\intercal \xii_{\Ntime} = -\dt^2\beta \muu_{\Ntime}- \underbrace{ \dt\gamma \nuu_{\Ntime}}_{=\bs{0}}.
\end{equation}
After computing the adjoint vectors at $t=\Ntime$, we can simplify \eqref{eq:atN}. We now group all terms multiplied by implicit derivatives at $t=\Ntime-1$, resulting in
\begin{align}\label{eq:atN-1}
	\begin{split}
		\frac{d\hat{g}_0}{d\rbe} = &\prb{g_0} + \sum_{t=1}^{\Ntime-2} \pdv{g_0}{\uu_t}\prb{\uu_t} + \sum_{t=\Ntime-1}^{\Ntime}\xii_t^\intercal \prb{\bs{R}_t} + \xii_0^\intercal\left(\prb{\bs{R}_0} + \pdv{\bs{R}_0}{\udd_0}\prb{\udd_0}\right)
		\\
		&+ \sum_{t=1}^{\Ntime-2} \xii_t^\intercal
		\left( \prb{\bs{R}_t} +  \pdv{\bs{R}_t}{\udd_t}\prb{\udd_t} +  \pdv{\bs{R}_t}{\udd_{t-1}}\prb{\udd_{t-1}}  + \pdv{\bs{R}_t}{\ud_{t-1}}\prb{\ud_{t-1}} + \pdv{\bs{R}_t}{\uu_{t-1}}\prb{\uu_{t-1}}\right)
		\\
		& +
		\xii_{\Ntime-1}^\intercal\left(\pdv{\bs{R}_{\Ntime-1}}{\udd_{\Ntime-2}}\prb{\udd_{\Ntime-2}} + \pdv{\bs{R}_{\Ntime-1}}{\ud_{\Ntime-2}}\prb{\ud_{\Ntime-2}} + \pdv{\bs{R}_{\Ntime-1}}{\uu_{\Ntime-2}}\prb{\uu_{\Ntime-2}} \right)
		\\
		&+ \sum_{t=1}^{\Ntime-2} \muu_t^\intercal
		\left(
		\pdv{\bs{P}_t}{\udd_t}\prb{\udd_t}
		+\pdv{\bs{P}_t}{\udd_{t-1}}\prb{\udd_{t-1}} +\pdv{\bs{P}_t}{\ud_{t-1}}\prb{\ud_{t-1}} +\pdv{\bs{P}_t}{\uu_t}\prb{\uu_t} +\pdv{\bs{P}_t}{\uu_{t-1}}\prb{\uu_{t-1}} \right)
		\\
		&+
		\muu_{\Ntime-1}^\intercal \left( \pdv{\bs{P}_{\Ntime-1}}{\udd_{\Ntime-2}} \prb{\udd_{\Ntime-2}} + \pdv{\bs{P}_{\Ntime-1}}{\ud_{\Ntime-2}} \prb{\ud_{\Ntime-2}} + \pdv{\bs{P}_{\Ntime-1}}{\uu_{\Ntime-2}} \prb{\uu_{\Ntime-2}}\right)
		\\
		&+ \sum_{t=1}^{\Ntime-2} \nuu_t^\intercal
		\left(
		\pdv{\bs{Q}_t}{\udd_t}\prb{\udd_t}
		+\pdv{\bs{Q}_t}{\udd_{t-1}}\prb{\udd_{t-1}} +\pdv{\bs{Q}_t}{\ud_{t}}\prb{\ud_{t}} +\pdv{\bs{Q}_t}{\ud_{t-1}}\prb{\ud_{t-1}}
		\right)
		\\
		&+ \nuu_{\Ntime-1}^\intercal\left( \pdv{\bs{Q}_{\Ntime-1}}{\udd_{\Ntime-2}}\prb{\udd_{\Ntime-2}} + \pdv{\bs{Q}_{\Ntime-1}}{\ud_{\Ntime-2}}\prb{\ud_{\Ntime-2}} \right)
		\\ &
		+ \left(\xii_{\Ntime-1}^\intercal\pdv{\bs{R}_{\Ntime-1}}{\udd_{\Ntime-1}} + \muu_{\Ntime-1}^\intercal \pdv{\bs{P}_{\Ntime-1}}{\udd_{\Ntime-1}} + \nuu_{\Ntime-1}^\intercal\pdv{\bs{Q}_{\Ntime-1}}{\udd_{\Ntime-1}} +\xii_{\Ntime}^\intercal \pdv{\bs{R}_{\Ntime}}{\udd_{\Ntime-1}} +\muu_{\Ntime}^\intercal\pdv{\bs{P}_{\Ntime}}{\udd_{\Ntime-1}}+\nuu_{\Ntime}^\intercal\pdv{\bs{Q}_{\Ntime}}{\udd_{\Ntime-1}}\right)\prb{\udd_{\Ntime-1}}
		\\&+  \left(\nuu_{\Ntime-1}^\intercal\pdv{\bs{Q}_{\Ntime-1}}{\ud_{\Ntime-1}}
		+\xii_{\Ntime}^\intercal \pdv{\bs{R}_{\Ntime}}{\ud_{\Ntime-1}} +\muu_{\Ntime}^\intercal\pdv{\bs{P}_{\Ntime}}{\ud_{\Ntime-1}}+\nuu_{\Ntime}^\intercal\pdv{\bs{Q}_{\Ntime}}{\ud_{\Ntime-1}}
        \right)\prb{\ud_{\Ntime-1}}
		\\&+
		\left(
		\pdv{g_0}{\uu_{\Ntime-1}} +\muu_{\Ntime-1}^\intercal \pdv{\bs{P}_{\Ntime-1}}{\uu_{\Ntime-1}}
		+\xii_{\Ntime}^{\intercal}\pdv{\bs{R}_{\Ntime}}{\uu_{\Ntime-1}} +\muu_{\Ntime}^\intercal \pdv{\bs{P}_{\Ntime}}{\uu_{\Ntime-1}}
		\right)\prb{\uu_{\Ntime-1}}.
	\end{split}
\end{align}
We can cancel the response derivative terms at $t=\Ntime-1$ in \eqref{eq:atN-1} by solving for the adjoint variables at the second-to-last time step:
\begin{align}
	\begin{split}
		\left(\pdv{\bs{Q}_{\Ntime-1}}{\ud_{\Ntime-1}}\right)^\intercal\nuu_{\Ntime-1} &=
		-\left(\pdv{\bs{R}_{\Ntime}}{\ud_{\Ntime-1}}\right)^\intercal\xii_{\Ntime} - \left(\pdv{\bs{P}_{\Ntime}}{\ud_{\Ntime-1}}\right)^\intercal\muu_{\Ntime} - \left(\pdv{\bs{Q}_{\Ntime}}{\ud_{\Ntime-1}}\right)^\intercal\nuu_{\Ntime}, \\
		\left(\pdv{\bs{P}_{\Ntime-1}  }{\uu_{\Ntime-1}}\right)^\intercal\muu_{\Ntime-1} & = -\left(\pdv{g_0}{\uu_{\Ntime-1}}\right)^\intercal
		- \left(\pdv{\bs{R}_{\Ntime}}{\uu_{\Ntime-1}}\right)^\intercal \xii_{\Ntime}
		- \left(\pdv{\bs{P}_{\Ntime}}{\uu_{\Ntime-1}}\right)^\intercal\muu_{\Ntime},
		\\
		\left(\pdv{\bs{R}_{\Ntime-1}}{\udd_{\Ntime-1}} \right)^\intercal \xii_{\Ntime-1} &= -  \left(\pdv{\bs{P}_{\Ntime-1}}{\udd_{\Ntime-1}}\right)^\intercal \muu_{\Ntime-1}- \left(\pdv{\bs{Q}_{\Ntime-1}}{\udd_{\Ntime-1}}\right)^\intercal \nuu_{\Ntime-1}
		-\left(\pdv{\bs{R}_{\Ntime}}{\udd_{\Ntime-1}}\right)^\intercal\xii_{\Ntime}
		-\left(\pdv{\bs{P}_{\Ntime}}{\udd_{\Ntime-1}}\right)^\intercal\muu_{\Ntime}
		-\left(\pdv{\bs{Q}_{\Ntime}}{\udd_{\Ntime-1}}\right)^\intercal\nuu_{\Ntime}.
	\end{split}
\end{align}
We can fill in the partial derivatives of the residuals and rearrange terms, resulting in
\begin{align}\label{eq:adjointN-1}
	\begin{split}
		\nuu_{\Ntime-1} &=
		\Czero^\intercal\xii_{\Ntime} + \dt\muu_{\Ntime} + \nuu_{\Ntime}, \\
		\muu_{\Ntime-1} & = \left(\pdv{g_0}{\uu_{\Ntime-1}}\right)^\intercal
		+ \K^\intercal \xii_{\Ntime}
		+\muu_{\Ntime},
		\\
		\Mone^\intercal \xii_{\Ntime-1} &= -\Mzero^\intercal\xii_{\Ntime} - \dt\left[\gamma\nuu_{\Ntime-1} +(1-\gamma)\nuu_{\Ntime}\right]-\dt^2 \left[\beta \muu_{\Ntime-1} +\left(\frac{1}{2}-\beta\right)\muu_{\Ntime} \right].
	\end{split}
\end{align}
After computing the adjoint variables for $t=\Ntime-1$ by solving \eqref{eq:adjointN-1}, we can move backward in time and compute the adjoint variables at $t=\Ntime-2$. We repeat this process for all time steps down to $t=1$. Collecting these results with the analogous expressions at earlier time steps, we obtain the recurrence \eqref{eq:adjoint_t} of Section~\ref{sec:adjoint}. Finally, at $t=1$ the sensitivity expression \eqref{eq:augment_functional_sens} is reduced to
\begin{align}\label{eq:att1comp}
	\begin{split}
		\frac{d\hat{g}_0}{d\rbe} = &\prb{g_0} + \sum_{t=1}^{\Ntime}\xii_t^\intercal \prb{\bs{R}_t} + \xii_0^\intercal\left(\prb{\bs{R}_0} + \pdv{\bs{R}_0}{\udd_0}\prb{\udd_0}\right) + \nuu_1^\intercal
		\left(\pdv{\bs{Q}_1}{\udd_{0}}\prb{\udd_{0}} +\pdv{\bs{Q}_1}{\ud_{0}}\prb{\ud_{0}}
		\right)
		\\
		&+ \xii_1^\intercal
		\left(   \pdv{\bs{R}_1}{\udd_{0}}\prb{\udd_{0}}  + \pdv{\bs{R}_1}{\ud_{0}}\prb{\ud_{0}} + \pdv{\bs{R}_1}{\uu_{0}}\prb{\uu_{0}}\right)
		+ \muu_1^\intercal
		\left(
		\pdv{\bs{P}_1}{\udd_{0}}\prb{\udd_{0}} +\pdv{\bs{P}_1}{\ud_{0}}\prb{\ud_{0}} +\pdv{\bs{P}_1}{\uu_{0}}\prb{\uu_{0}} \right).
	\end{split}
\end{align}
We can omit all terms multiplying $\prb{\uu_0}$ and $\prb{\ud_0}$, as the initial conditions are assumed to be design-independent. Rearranging the remaining terms simplifies \eqref{eq:att1comp} to
\begin{equation}\label{eq:at1}
		\frac{d\hat{g}_0}{d\rbe} = \prb{g_0} + \sum_{t=0}^{\Ntime}\xii_t^\intercal \prb{\bs{R}_t} + \left(\xii_0^\intercal\pdv{\bs{R}_0}{\udd_0}  +\xii_1^\intercal \pdv{\bs{R}_1}{\udd_0} + \muu_1^\intercal \pdv{\bs{P}_1}{\udd_0} +\nuu_1^\intercal \pdv{\bs{Q}_1}{\udd_0}   \right) \prb{\udd_0}.
\end{equation}
We equate the term in parentheses to zero, resulting in a single adjoint equation for~$\xii_0$ which reads
\begin{equation}
	\left(\pdv{\bs{R}_0}{\udd_0} \right)^\intercal \xii_0 = - \left(\pdv{\bs{R}_1}{\udd_0}\right)^\intercal \xii_1  - \left(\pdv{\bs{P}_1}{\udd_0}\right)^\intercal \muu_1
	- \left(\pdv{\bs{Q}_1}{\udd_0}\right)^\intercal \nuu_1.
\end{equation}
Filling in the derivatives of the residuals results in \eqref{eq:adjoint_t0} of Section~\ref{sec:adjoint}, after which the remaining terms in \eqref{eq:at1} give the sensitivity expression \eqref{eq:final_sens}.

\section{Implementation details and verification}\label{app:implementation}
\setcounter{table}{0}
This appendix lists additional details related to the numerical computations in this work.

\subsection{MMA parameters and scaling}
The asymptote parameters are those of Svanberg's MATLAB implementation (version of 2007). This includes an initial asymptote distance of 0.5 times the width of the variable bounds, an increase factor of 1.2, and a decrease factor of 0.7. In the min-max formulation, the three objectives and their sensitivities enter MMA as constraint rows coupled to the min-max slack variable $z$ with $a_0 = 1$, $a_1=a_2=a_3 = 1$, $a_4 = 0$, $c_i = 10^3$, $d_i = 0$ (following the notation of \cite{svanberg87}). When only the eroded realization is analyzed (as is done in the example of Section~\ref{sec:example2}), MMA is given this objective and the volume constraint only with $a_0 = 1$, $a_1 = 0$, $c_1 = 10^3$, $d_1 = 1$. In the min-max formulation, each objective and its sensitivity vector are multiplied by $1/\max\left(|g_0^E|, |g_0^I|, |g_0^D|\right)$, where $g_0^E$, $g_0^I$ and $g_0^D$ are the objectives of the eroded, intermediate and dilated realizations of the current design. A constant of 10 is added to the scaled objective values (not to the sensitivities). Dividing by the largest of the three keeps the scaled objectives within $[-1,1]$, so that with the offset the constraint rows stay positive, as MMA requires for the slack variable $z$, also when the objective changes sign, as in the force inverter. The adjoint-in-time approach recomputes this factor at every design iteration, whereas the FESL sub-problems fix it at the first inner iterate of each sub-problem. When only the eroded realization is analyzed (Section~\ref{sec:example2}), the objective is scaled without offset, and its sensitivity by the same factor: by $10/|g_0^I|$ in the adjoint-in-time approach, where $g_0^I$ is the objective of the intermediate realization of the initial design at $q=0$ and $\beta_p=1$ and the factor is held fixed during the run, and by $1/|\tilde{g}_0^E(\rhok)|$ in FESL, i.e., the reciprocal of the sub-problem objective at the incumbent design, fixed at the first inner iterate of each sub-problem.

\subsection{Volume constraint}
Because the dilated realization has the most mass, the volume constraint is applied to it. To ensure that $V_f$ limits the intermediate realization, we replace $V_f$ in \eqref{eq:volume} by $V_d^*$, where $V_d^*\geq V_f$. The value of $V_d^*$ is updated as
\begin{equation}
	V^*_d \leftarrow \min\!\left( \mathcal{V}(\rhooD)\,\frac{V_f}{\mathcal{V}(\rhooI)},\; 1 \right),
\end{equation}
where $\mathcal{V}(\rhoP) = \sum_{e=1}^{\Numelem} v_e \bar{\rho}_e \big/ \sum_{e=1}^{\Numelem} v_e$ denotes the volume fraction of a realization, and $\rhooD$ and $\rhooI$ are the dilated and intermediate realizations. The update rule follows \cite{WangLazarovSigmund2011}. In the adjoint-in-time approach, $V^*_d$ starts at the dilated volume fraction of the initial design and is updated every 10 design iterations. The FESL sub-problems update it by the same rule every 5 inner iterations, and carry it over between outer iterations.

\subsection{Hardware and software}
All 2-D examples are implemented in MATLAB R2026a and run on a desktop computer with an Intel i7-14700 processor and 32\,GB of memory. The optimization times of the moving load and the force inverter were measured in a single run that optimized both examples back to back, with both approaches; those of the tip load are from its original optimization runs. For the 3-D example, we ported the implementation to C++ with PETSc 3.26.0 \cite{petsc}. The simulations are run with 72 MPI processes on a dedicated node of a high-performance cluster. The node has two 64-core AMD EPYC 7713 processors (128 cores in total) and 1\,TB of memory. The final designs of the 3-D simulation were visualized in MATLAB.

\subsection{Parallelization}\label{app:parallel}
The 2-D examples are meant as reference simulations on a desktop computer. In the MATLAB code, the three realizations (eroded, intermediate, and dilated) are analyzed one after another in a single MATLAB process, which uses the built-in multithreading of MATLAB for the sparse factorizations and matrix operations. In 3-D, the 72 MPI processes are split into three groups of 24, and each group analyzes one of the three realizations. Within a group, the mesh and all vectors are distributed over the 24 processes. In both 2-D and 3-D, the adjoint-in-time and the FESL approaches use the same setup.

The approximate DSA and the FESL sub-problems both involve many linear solves, in which the system matrix is the same and only the right-hand side differs. In our implementation we solve these as a batch. In the approximate DSA, the coarse-grid matrix of CGS is factorized once per design, and all $\Numpatch$ patch systems of a time step are solved with it at once. In the sub-problems, the batch consists of the $N_L$ static responses and their adjoints, which share the matrix $\K(\rhoin)$. In 2-D, they are solved with one factorization of $\K(\rhoin)$ per inner iteration. In 3-D, they are solved by MGCG with all right-hand sides advanced together. This means that each conjugate-gradient iteration applies one multigrid V-cycle to the whole block of residuals.

\subsection{Memory usage}\label{app:memory}
FESL stores the response and its approximate sensitivity at the time steps of the equivalent loads, so its memory is controlled by the number of loads and the levels of PADSA and CGS. The adjoint-in-time approach stores the displacement, velocity and acceleration at every time step, so its memory grows with the number of time steps. In the min-max formulation, FESL stores these quantities for all three realizations at once, since the sub-problem evaluates them together. In 2-D, the three realizations are analyzed one after another, and the adjoint-in-time approach stores only one response history at a time. In 3-D, both approaches analyze the three realizations simultaneously to reduce the wall time (cf.~Appendix~\ref{app:parallel}), so the adjoint-in-time approach stores three response histories at once. Table~\ref{tab:memory} compares the memory of both approaches in the numerical examples.
\begin{table}
	\centering
	\caption{Memory of the quantities stored for the sensitivity analysis in the numerical examples, at 8 bytes per value. The upper rows list the problem sizes, and the lower rows the memory of each approach in GB. Ranges correspond to the smallest and largest number of adaptive patches during the optimization. $^*$The three realizations are analyzed simultaneously in 3-D. $^\dagger$The response history includes the initial conditions at $t=0$.}
	\label{tab:memory}
	{\footnotesize
\begin{tabular}{@{}ll*{4}{c}@{}}
    \toprule
    & & Tip load & Moving load & Force inverter & 3-D \\
    & & (Sec.~\ref{sec:example1}) & (Sec.~\ref{sec:example2})
      & (Sec.~\ref{sec:example4}) & (Sec.~\ref{sec:3dex1}) \\
    \midrule
    Free DOFs                       & $\nfree$    & 103\,040    & 103\,040 & 103\,023    & 6\,439\,680 \\
    Coarse-grid DOFs                & $\ncoarse$  & 6\,560      & 1\,680   & 6\,555      & 14\,688 \\
    Elements                        & $\Numelem$  & 51\,200     & 51\,200  & 51\,200     & 2\,097\,152 \\
    Patches                         & $\Numpatch$ & 800--1\,214 & 800      & 800--1\,313 & 512--7\,400 \\
    Time steps                      & $\Ntime$    & 100         & 400      & 300         & 200 \\
    Equivalent loads                & $N_L$       & 20          & 40       & 60          & 20 \\
    Realizations, FESL              &             & 3           & 1        & 3           & 3 \\
    Realizations, adjoint-in-time   &             & 1           & 1        & 1           & 3$^*$ \\
    \midrule
    \multicolumn{6}{@{}l}{\textit{FESL} [GB]} \\
    \quad Response                  & $\nfree \times N_L$             & 0.05       & 0.03 & 0.15        & 3.09 \\    \quad Sensitivity               & $\ncoarse \times \Numpatch \times N_L$ & 2.52--3.82 & 0.43 & 7.55--12.39 & 3.61--52.17 \\
    \quad Total                     &                          & \textbf{2.57--3.87} & \textbf{0.46} & \textbf{7.70--12.54} & \textbf{6.70--55.26} \\
    \multicolumn{6}{@{}l}{\textit{Adjoint-in-time} [GB]} \\
    \quad Response history          & $3 \times \nfree \times (\Ntime+1)^\dagger$ & \textbf{0.25} & \textbf{0.99} & \textbf{0.74} & \textbf{93.20}$^*$ \\
    \bottomrule
\end{tabular}}

\end{table}

\subsection{Iterative solver settings}
The V-cycle of the 3-D MGCG solver uses Galerkin coarse-level operators, one damped Jacobi sweep before and after each coarse correction, and a direct solve on the coarsest level. The Jacobi damping factor is $\omega = 0.6$, reduced to $\omega = 0.5$ in the adjoint-in-time optimization and in the final evaluations for robustness of MGCG at high projection slopes. The iterations stop at a relative residual of $10^{-6}$, with at most 600 iterations per solve. Each solve is warm-started from the solution of the previous time step.

\subsection{Sensitivity verification}
The adjoint analysis of Section~\ref{sec:adjoint} is verified against central finite differences with a step of $5\cdot10^{-6}$ on the design variables, on a coarse model of the force inverter ($80\times40$ elements, 50 time steps, mean displacement objective). The relative error, taken over randomly chosen elements whose sensitivity exceeds $10^{-3}$ of the largest, is $3\cdot10^{-7}$ (median) and below $2\cdot10^{-6}$ (maximum). The direct analysis of Section~\ref{sec:direct_sensitivity} is verified by comparing it to the adjoint sensitivities, which it reproduces to a relative error below $10^{-14}$.

\bibliographystyle{elsarticle-num}
\bibliography{sn-bibliography}
\end{document}